\documentclass[12pt]{article}
\usepackage{amsmath}
\usepackage{mathrsfs}
\usepackage{bm}
\usepackage[a4paper,hmargin=2.25cm,vmargin=2.5cm]{geometry}
\allowdisplaybreaks[1]

\usepackage{amsthm}
\usepackage{amssymb}
\usepackage{graphicx}
\usepackage{xcolor}
\definecolor{citeblue}{HTML}{5053A0}
\usepackage{chngcntr}

\usepackage[
  colorlinks=true,
  linktoc=page,
  linkcolor=blue,
  citecolor=citeblue,
  filecolor=black,
  urlcolor=blue,
  breaklinks=true]{hyperref}

\usepackage[
    backend=biber, 
    style=numeric-comp, 
    giveninits=true,
  eprint=true,
    sorting=none, 
    maxbibnames=10,
    minbibnames=1,
]{biblatex}
\usepackage{ulem}

\counterwithin*{equation}{section}

\makeatletter
\renewcommand\section{\@startsection{section}{1}{\z@}%
  {-5.5ex \@plus -1ex \@minus -.2ex}
  {2.3ex \@plus.2ex}%
  {\normalfont\large\bfseries}}
\renewcommand\subsection{\@startsection{subsection}{2}{\z@}%
  {-3.25ex\@plus -1ex \@minus -.2ex}%
  {1.5ex \@plus .2ex}%
  {\normalfont\normalsize\bfseries}}
\renewcommand\thesection{\@arabic\c@section}
\renewcommand\thesubsection{\thesection.\@arabic\c@subsection}
\renewcommand{\@seccntformat}[1]{%
  \csname the#1\endcsname.\hspace{1.0em}}
\makeatother

\graphicspath{
  {./figures/}
}

\begin{document}

\flushbottom

\begin{titlepage}

\title{\vspace{-2cm}
\begin{flushright}

\end{flushright}
\vspace{1.5cm}
{\bf  False vacuum decay induced by \\ particle injection outside black holes}}

\author{Yanda Wu$^{a}$\footnote{yandawu@itp.ac.cn},\,
Shao-Jiang Wang$^{a,b}$\footnote{schwang@itp.ac.cn}\\[2mm]
{\small\it $^a$Institute of Theoretical Physics, Chinese Academy of Sciences (CAS), Beijing 100190, China} \\
{\small\it $^b$Asia Pacific Center for Theoretical Physics (APCTP), Pohang 37673, Korea}}

\date{}
\maketitle

\begin{abstract}
We study false vacuum decay outside black holes, where the black-hole outgoing sector retains Hawking radiation, while the incoming sector from the environment to the black hole is constrained to initial states with fixed total Killing energy $E$ and particle number $N$. We treat the background geometry as stationary and neglect backreaction in a two-dimensional dilaton black hole model with a potential barrier that mimics the four-dimensional graybody effects. Using the in-in formalism and the semiclassical treatment, we obtain analytic expressions for the leading suppression exponent of the decay probability in a controlled approximation. Our results show that, for a large number of injected particles, the vacuum decay rate is enhanced relative to that in the Hartle--Hawking state, but remains exponentially suppressed. Among the benchmarks considered, the minimum suppression exponents near the horizon and far from the black hole are about $50\%$ and $10\%$ of the flat-spacetime vacuum decay exponent, respectively. The minima at the two nucleation sites occur at different values of $E$ and $N$. At fixed $E$ and $N$, however, the suppression exponent is smaller near the horizon. For fewer injected particles, the suppression exponent is close to, but slightly below, its value in the Unruh state.
\end{abstract}

\thispagestyle{empty}
\end{titlepage}

\tableofcontents
\hypersetup{linkcolor=citeblue}

\section{Introduction}
\label{sec:introduction}

Computing the false vacuum decay rate via a first-order phase transition has important implications for understanding many non-perturbative effects in quantum fields in our Universe, such as early-Universe phase transitions and the stability of the electroweak vacuum. In the presence of black holes (BHs), this vacuum decay rate can be modified, and it is interesting to quantify how BHs and their surrounding environments affect it.

Early studies of black hole effects on phase transitions include Hawking~\cite{Hawking:1980ng} and Moss~\cite{Moss:1984zf}, who treat BHs primarily as thermal radiation sources and investigate whether symmetry is restored near BHs and whether false-vacuum bubbles can form around them. Later, a series of works~\cite{Hiscock:1987hn,Berezin:1987ea,Arnold:1989cq,Berezin:1990qs} considered $O(3)$ rotationally invariant bounce solutions for vacuum decay around BHs, accounting for curved-spacetime effects. These studies build on the gravitational treatment of vacuum decay developed in Refs.~\cite{Coleman:1980aw,Parke:1982pm}, which constructed the $O(4)$ Euclidean spacetime-symmetric bounce solution. In recent years, vacuum decay and phase transitions catalyzed by BHs have attracted considerable interest~\cite{Gregory:2013hja, Burda:2015isa, Burda:2015yfa,Burda:2016mou,Tetradis:2016vqb,Canko:2017ebb,Gorbunov:2017fhq,Mukaida:2017bgd,Kohri:2017ybt,Dai:2019eei,Oshita:2019jan,Hayashi:2020ocn,Miyachi:2021bwd,Shkerin:2021zbf,Shkerin:2021rhy,Briaud:2022few,Strumia:2022jil,Hamaide:2023ayu,He:2024wvt,Marsden:2024eef,Rossi:2025fix,Hu:2026udq,Geller:2026pup,Vanvlasselaer:2026vkh,Gazizov:2026zaf,Gorbunov:2026wrz}, where one strong motivation is to understand whether the BHs can have a large impact on the Standard Model Higgs vacuum decay rate~\cite{Isidori:2001bm,Elias-Miro:2011sqh,Buttazzo:2013uya,Bednyakov:2015sca,Burda:2016mou,Rajantie:2016hkj,Andreassen:2017rzq,Canko:2017ebb,Dai:2019eei,Steingasser:2023ugv,Hiller:2024zjp}. Computational methods have also advanced in recent years. Refs.~\cite{Kohri:2017ybt,Shkerin:2021zbf,Shkerin:2021rhy,Strumia:2022jil} note that the quantum fields outside an isolated evaporating BH are approximately described by the Unruh state~\cite{Unruh:1976db}, where the black-hole outgoing sector is Hawking radiation and the incoming sector from the environment is empty. An in-in formulation that explicitly incorporates the initial quantum state is motivated for such a non-equilibrium state, which has been systematically studied in Refs.~\cite{Shkerin:2021zbf,Shkerin:2021rhy}. This contrasts with the equilibrium Hartle-Hawking state~\cite{Hartle:1976tp}, where BHs are surrounded by a thermal bath at the Hawking temperature measured at infinity. Such equilibrium preparation permits the standard Euclidean thermal formulation~\cite{Ai:2018rnh,Shkerin:2021zbf}. In the two-dimensional dilaton black hole model, previous studies have computed vacuum decay for the Unruh state, the Hartle-Hawking state~\cite{Shkerin:2021zbf,Shkerin:2021rhy}, and the incoming sector, which remains thermal but at a temperature different from that of the Hawking radiations~\cite{Hu:2026udq}.

\begin{figure}[htbp]
  \centering
  \includegraphics[width=0.7\textwidth]{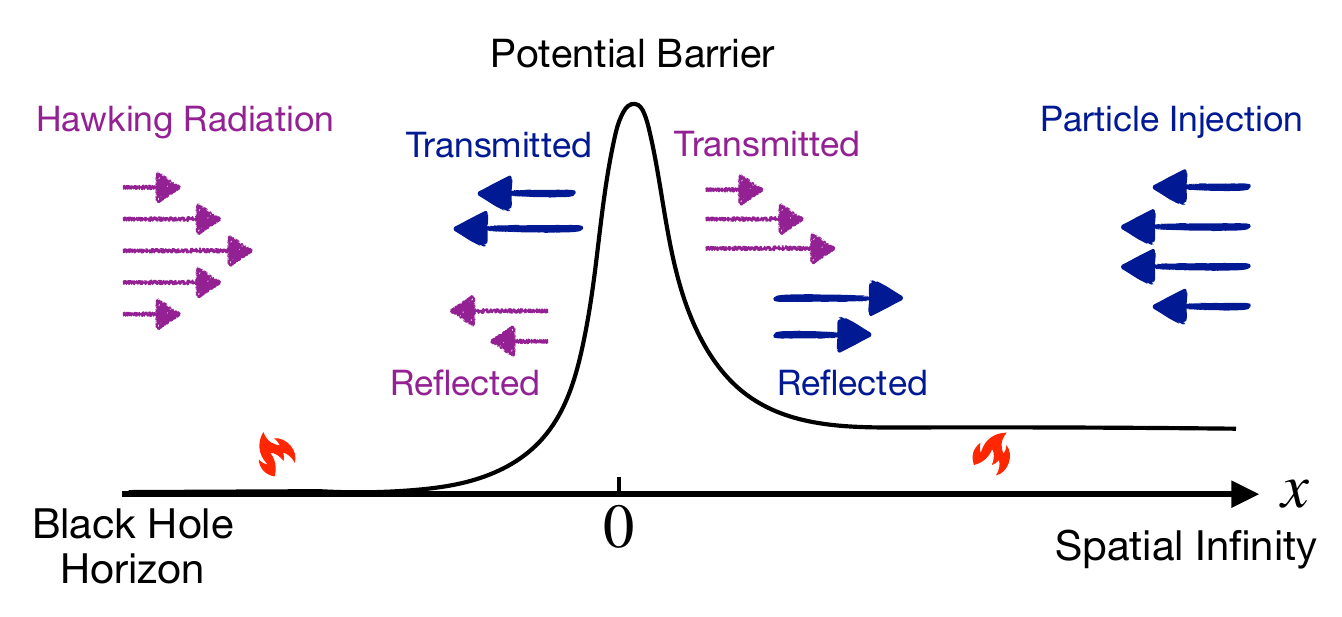}
  \caption{Illustration of Hawking radiation (outgoing sector) and particle injection (incoming sector) outside a black hole. In tortoise coordinates $x$, the black hole horizon and spatial infinity lie at $-\infty$ and $\infty$, respectively. The potential barrier around $x\sim 0$ mimics the graybody effect and is related to the term involving $Q$ in~\eqref{eq:matter-action-rewritten}. The arrows represent the unscaled particle fluxes of Hawking radiation and particle injection. The left- and right-tilted red fire symbols represent possible vacuum-decay nucleation sites in the near-horizon and far spatial regions, respectively.}
  \label{fig:barrier_flux}
\end{figure}

This work studies a novel non-equilibrium vacuum decay process outside BHs, where the black-hole outgoing sector remains thermal Hawking radiation, while the surrounding environment is a particle injection with fixed total Killing energy $E$ and particle number $N$. We want to quantify how particle injection modifies the vacuum decay rate relative to the Unruh-state and Hartle-Hawking state results. Fig.~\ref{fig:barrier_flux} illustrates our setup. 

One motivation for our setup is that realistic BHs in our Universe could be exposed to high-energy cosmic rays from their surroundings. It is particularly interesting to investigate how the vacuum decay rate outside a BH changes when a few energetic particles are injected, whether the BH is primordial or astrophysical. A related study, Ref.~\cite{Strumia:2023awj}, examined whether high-energy cosmic-ray collisions in flat spacetime can trigger electroweak vacuum decay.

However, the energy of the initially injected particles matters. We first review the instanton-induced baryon number violation (BNV) process for two-particle scattering in flat spacetime. For particles with a center-of-mass energy much less than $E_{\rm sph}$, the sphaleron energy characterizing the field energy barrier separating the two vacua \footnote{For example, the sphaleron energy in the Standard Model electroweak theory is around $10\ {\rm TeV}$~\cite{Manton:1983nd,Klinkhamer:1984di}.}, the perturbative computation of the BNV cross section was started in Refs.~\cite{Ringwald:1989ee,Espinosa:1989qn}. However, when the center-of-mass energy approaches or exceeds $E_{\rm sph}$, extrapolating the leading-order result can give a cross section that violates unitarity, indicating that quantum corrections become important~\cite{Mueller:1990qa,Mueller:1990ed,Mueller:1991fa,Arnold:1990va,Arnold:1991cx} \footnote{ATLAS has recently searched for QCD instanton-induced events in $pp$ collisions~\cite{ATLAS:2026oga}. The corresponding partonic calculations include quantum corrections from gluon interactions in the initial and final states~\cite{Khoze:2019jta,Khoze:2020tpp}. Their theoretical uncertainties are discussed in Ref.~\cite{Mangano:2021udl}.}. For reviews on this topic, see Ref.~\cite{Rubakov:1996vz}.

For high-energy initial particles, if one still wants to compute the leading-order result in a reliable semiclassical treatment, the setup of few-particle initial states should be modified. Refs.~\cite{Khlebnikov:1991th,Rubakov:1991fb,Tinyakov:1991fn,Rubakov:1992ec} propose that, instead of studying two-particle collisions, one can consider the scattering probability with {\it all} initial states with given energy $E$ and a large number of $N=\nu/{\rm g}^2$ particles, where $\nu$ is fixed in the limit of ${\rm g}^2\to 0$, where ${\rm g}$ is the coupling constant. In this setup, quantum corrections are small, and we can obtain the leading suppression exponent by solving a classical boundary-value problem. The leading-order cross section in this case is $\sigma_{\rm scattering}\sim \exp\left[-F(E/E_{\rm sph}, \nu)/{\rm g}^2\right]$, where $F$ is the leading-order suppression exponent. In flat space, the inclusive multiparticle probability is argued to provide an upper bound on the few-particle probability, corresponding to a lower bound on its suppression exponent. The Rubakov--Son--Tinyakov conjecture identifies the leading few-particle exponent with the limit $\nu\to0$ taken after the semiclassical limit, with perturbative support in the one-instanton sector~\cite{Mueller:1992sc}. This method has been widely used in later studies for Standard Model baryon number violation~\cite{Bezrukov:2003er,Bezrukov:2003qm}, instanton-like scattering and soliton production~\cite{Son:1993bz,Levkov:2004tf,Levkov:2004ij,Demidov:2015nea}, and collision-induced vacuum decay~\cite{Rubakov:1994hz,Kuznetsov:1997az,Levkov:2004ij,Demidov:2015bua}.

Inspired by the flat-spacetime instanton discussions above, we prepare our initial state for the incoming sector by summing over all states with fixed total Killing energy $E$ and large particle number $N$. To make the problem analytically tractable, we use the two-dimensional dilaton-black-hole model considered in Refs.~\cite{Shkerin:2021zbf,Shkerin:2021rhy}. This model permits analytic calculations in controlled regimes and incorporates a potential barrier that captures an important aspect of four-dimensional black-hole graybody effects. 

Key assumptions and clarifications that distinguish this from the instanton scattering process in flat spacetime are as follows. (i) We use a fixed dilaton-black-hole background with the Killing time normalized at infinity. This approximation requires the tunneling configuration's characteristic timescale to be much shorter than the timescale over which the black hole geometry changes appreciably~\cite{Shkerin:2021zbf}. (ii) The energy $E$ is the total asymptotic Killing energy of the incoming channel, defined with respect to the stationary Killing vector normalized at infinity. It should not be identified with the center-of-momentum energy used in flat-spacetime collision problems. (iii) We neglect the backreaction of injected particles, Hawking radiation, and the nucleating scalar configuration on the metric and dilaton. We work in a regime where the gravitational coupling is small compared to the scalar coupling~\cite{Shkerin:2021rhy} and where the energy $E$ is much smaller than the black hole mass.

Below we give a brief summary of our formalism result. The leading-order exponential result of the vacuum decay probability outside the BHs for our setup is given by
\begin{align}
  \label{eq:sigma_leading_into}
  \sigma_{\rm decay}(E,N) \sim \exp\left[- \left( \mathcal{B}(T,\theta) - E T - N \theta \right) \right] \ , 
\end{align}
where $\mathcal{B}(T,\theta)$ denotes the combined contribution of the contour action and the initial-state boundary term, as defined in Eq.~\eqref{eq:B_def}. Both terms are evaluated at the semiclassical saddle point corresponding to the tunneling process. Here, $T$ and $\theta$ are conjugate to the injected energy $E$ and particle number $N$, respectively. They satisfy the Legendre relations,
\begin{align}
  \label{eq:legendre_relation}
\frac{\partial \mathcal{B}(T,\theta)}{\partial T} = E \quad , \quad\frac{\partial \mathcal{B}(T,\theta)}{\partial \theta} = N \ .
\end{align}
For particle injection, we obtain the suppression exponent by Legendre transforming $\mathcal{B}(T,\theta)$ with respect to $T$ and $\theta$. For positive $T$ and $\theta$, the subtraction of $ET+N\theta$ further reduces the suppression exponent relative to $\mathcal{B}(T,\theta)$. For the large-number particle injection case, we present our leading suppression exponent results in Fig.~\ref{fig:near_horizon_small_theta_exponent} for nucleation near the horizon and in Fig.~\ref{fig:far_infinity_small_theta_exponent} for nucleation at far infinity.

The rest of this paper is organized as follows. In Sec.~\ref{sec:dilaton_bh_review}, we review the two-dimensional dilaton black hole model and the matter action in this background. In Sec.~\ref{sec:formalism}, we present the formalism for vacuum decay induced by particle injection, including the leading-order suppression exponent and the expressions for the Green function, particle energy, and particle number. Sec.~\ref{sec:vacuum_decay_results} contains our main results on vacuum decay near the horizon and at far infinity. Finally, we summarize our findings and discuss their implications in Sec.~\ref{sec:summary}.

\section{Review of the dilaton black hole model}
\label{sec:dilaton_bh_review}

We first review the key features of the two-dimensional dilaton black hole model considered in Refs.~\cite{Shkerin:2021zbf,Shkerin:2021rhy}, which we use in later sections.

\subsection{Matter action in the dilaton black hole background}

We consider a matter field $\varphi$ that couples to the dilaton field $\phi$. The dilaton field contributes to the background geometry where the matter field propagates. The dilaton action and equations of motion can be found in App.~\ref{app:dilaton_bh}. The vacuum decay process we study is driven by the matter field, whose action is given by
\begin{align}
  \label{eq:matter-action}
  S_{\rm matter} = \frac{1}{{\rm g}^2} \int \mathrm{d}t\mathrm{d}r \sqrt{-g} \left[ -\frac{1}{2} g^{\mu\nu} \partial_\mu \varphi \partial_\nu \varphi - \frac{1}{2}m^2 \varphi^2 - Qe^{2\phi} \varphi^2 - V_{\rm int}(\varphi) \right] \ ,
\end{align}
where ${\rm g}$ and $m$ are the matter field coupling constant and mass, respectively, and $Q$ is the coupling strength between the matter field and the dilaton field, and $V_{\rm int}(\varphi)$ represents the self-interaction potential of the matter field. In the tortoise coordinate $x=\int \mathrm{d}r/\Omega(r)$, the metric becomes 
\begin{align}
  \label{eq:conformal-metric}
  \mathrm{d}s^2 = \Omega(x) (-\mathrm{d}t^2 + \mathrm{d}x^2) \ .
\end{align}
The form of $\Omega(x)$ depends on the dilaton black hole model and is given in Eq.~\eqref{eq:Omega_x}. For sufficiently large positive $Q$, the coupling between the matter field and the dilaton produces the potential barrier shown in Fig.~\ref{fig:barrier_flux}. The Hawking temperature of this dilaton black hole is given by
\begin{align}
  \label{eq:Hawking-temperature}
  T_H = \frac{\lambda}{2\pi} \ ,
\end{align}
where $\lambda$ is a constant in the dilaton action given in Eq.~\eqref{eq:dilaton_action}.

Rewriting the metric as $g_{\mu\nu} = \Omega(x) \eta_{\mu\nu}$, with $\eta_{\mu\nu} = \text{diag}(-1,1) $, the matter action can be written as
\begin{align}
  \label{eq:matter-action-rewritten}
  S_\text{matter} &= \frac{1}{\rm g^2}\int \mathrm{d}^2x \left[ -\frac{1}{2}\eta^{\mu\nu} \partial_\mu \varphi \partial_\nu \varphi - \frac{1}{2}m^2 \Omega(x) \varphi^2 - Q\frac{\Omega^\prime(x)}{M}  \varphi^2 - \Omega(x) V_{\rm int}(\varphi) \right] \ ,
\end{align}
where $M$ is the black hole mass. Using the dilaton solution given in App.~\ref{app:dilaton_bh}, we have used the identity $\Omega(x)e^{2\phi(x)}=\Omega'(x)/M$, where $\Omega' = d\Omega/dx$. The equation of motion for $\varphi$ is
\begin{align}
  \label{eq:linear-eom}
  \left[-\partial_t^2 + \partial_x^2 - U_{\rm eff}(x) \right] \varphi - \Omega(x) V^\prime_{\rm int}(\varphi) = 0 \ , \ \ \  U_{\rm eff}(x) =  m^2 \frac{e^{2\lambda x}}{1+ e^{2\lambda x}}  +  \frac{2q \lambda^2 e^{2\lambda x}}{(1+ e^{2\lambda x})^2} \ , 
\end{align}
 Following Ref.~\cite{Shkerin:2021rhy}, we take the black hole mass to depend on the temperature through $M(\lambda)=M_0^2/\lambda$, so that the barrier $U_{\rm eff}$ resembles that of a four-dimensional black hole. The parameter $q$ is then defined as $q \equiv 2 Q/M_0^2$, which characterizes the height of the potential barrier in $U_{\rm eff}$. As we discussed in App.~\ref{app:dilaton_bh}, the two limits $x\to\pm\infty$ correspond to the following asymptotic regions:
\begin{align}
  \label{eq:U_eff_asymptotics}
  &x \to -\infty: \ U_{\rm eff} \to 0 \ , \ {\rm horizon\ location} \ , \nonumber \\
  &x \to +\infty: \ U_{\rm eff} \to m^2 \ , \ {\rm spatial\ infinity} \ .
\end{align}
These limiting values of $U_{\rm eff}$ are important for constructing the asymptotic solutions of the matter field $\varphi$. The horizon and spatial infinity are located at $x \to -\infty$ and $x \to +\infty$, respectively.

We decompose the matter field for a given frequency $\omega$ as
\begin{align}
  \varphi_\omega^+(t,x) = f_\omega(x) e^{-i \omega t}\ , \ \varphi_\omega^-(t,x) = f_\omega^*(x) e^{i \omega t} \ ,
\end{align}
where $f_\omega(x)$ is a mode function satisfying a Schr\"odinger-like equation:
\begin{align}
  \label{eq:schrodinger_like}
  \left[-\partial_x^2 + U_{\rm eff}(x) \right] f_\omega(x) = \omega^2 f_\omega(x) \ .
\end{align}
For $\omega>m$, there are two independent scattering channels, labeled as $R$ and $L$. For $0<\omega<m$, only the $R$ channel is open, and its mode decays exponentially at spatial infinity. Following Ref.~\cite{Shkerin:2021zbf}, we denote them as $f_{R,\omega}$ and $f_{L,\omega}$ and express the right-moving one as
\begin{align}
  \label{eq:fR_mode}
  f_{R, \omega}(x)  \sim 
  \begin{cases}
    \alpha_\omega e^{i\omega x} + \beta_\omega e^{-i\omega x} \ , & x \to -\infty \\
    \gamma_\omega e^{i k x} \ , & x \to +\infty
  \end{cases}  \ ,  \quad \omega>m \ ,
\end{align}
where $k = \sqrt{\omega^2 - m^2}$. $f_{R,\omega}$ describes the radiation arising from the black hole horizon and propagating to spatial infinity. The coefficients $\alpha_\omega$ correspond to the amplitudes of the right-moving waves, while $\beta_\omega$ and $\gamma_\omega$ are the amplitudes of the reflected and transmitted waves across the $U_{\rm eff}$ barrier near $x\sim 0$. On the other hand, the $f_{L,\omega}$ mode can be written as
\begin{align}
  \label{eq:fL_mode}
  f_{L, \omega}(x) \sim 
  \begin{cases}
    \widetilde{\beta}_\omega e^{-i\omega x} \ , & x \to -\infty \\
    \widetilde{\gamma}_\omega e^{i k x} +  \widetilde{\delta}_\omega e^{-i k x} \ , & x \to +\infty
  \end{cases} \  , \quad \omega>m \ .
\end{align}
This mode describes the matter wave arising from spatial infinity that is falling into the black hole. The coefficients $\widetilde{\delta}_\omega$, $\widetilde{\gamma}_\omega$, and $\widetilde{\beta}_\omega$ correspond to the amplitudes of the left-moving, the reflected, and the transmitted waves, respectively. 

The values of these coefficients are not totally independent. Through applying the normalization, orthogonality, and flux conservation conditions to $f_{R,\omega}$ and $f_{L,\omega}$, one can find that all other coefficients can be expressed in terms of $\beta_\omega$ and $\gamma_\omega$~\cite{Shkerin:2021zbf}:
\begin{align}
  \label{eq:coefficients-relations}
  \alpha_\omega = 1 \ , \quad
  \widetilde{\delta}_\omega = \sqrt{\frac{\omega}{k}} \ , \quad
  \widetilde{\beta}_\omega = \sqrt{\frac{k}{\omega}} \gamma_\omega \ , \quad \widetilde{\gamma}_\omega = -\sqrt{\frac{\omega}{k}} \gamma_\omega \frac{\beta_\omega^*}{\gamma_\omega^*} \ , \quad \omega > m \ .
\end{align} 
In the regime of small scalar mass and weak dilaton coupling, the low-frequency scattering coefficients can be obtained by replacing the potential $U_{\rm eff}(x)$ with a step plus a delta function~\cite{Shkerin:2021rhy} under the model parameter restrictions
\begin{align}
  \label{eq:parameter-restrictions-dilaton}
  m\ll\lambda,\qquad q\ll1,\qquad m<\omega\ll\lambda \ . 
\end{align}
In this regime, the scattering amplitudes $\beta_\omega$ and $\gamma_\omega$ are given by
\begin{align}
  \label{eq:beta-gamma}
  \beta_\omega & = \frac{\omega - k - iq \lambda}{\omega + k + iq \lambda} \ , \\
  \gamma_\omega & =\frac{2\omega}{\omega + k + iq \lambda} \ .
\end{align}
These coefficients will be used in later sections to compute the Green function and analyze vacuum decay.

\subsection{Matter field self-interaction }

\begin{figure}[htbp]
  \centering
  \includegraphics[width=0.5\textwidth]{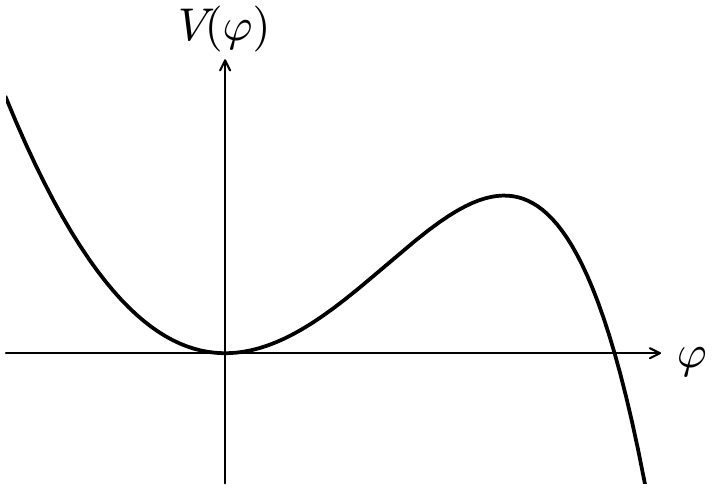}
  \caption{The scalar potential $V(\varphi)$ in Eq.~\eqref{eq:matter-potential} in the far infinity region. The false vacuum is located near $\varphi \sim 0$, while the true vacuum lies in the runaway direction at large positive field values.}
  \label{fig:matter-potential}
\end{figure}

For the matter action in Eq.~\eqref{eq:matter-action}, we choose the exponential interaction $V_{\rm int}=-2\kappa(e^\varphi-1)$ with $\kappa>0$. This choice allows us to solve the nonlinear field equation analytically under controlled approximations~\cite{Son:1993bz,Shkerin:2021zbf}. The total potential for the matter field in Eq.~\eqref{eq:matter-action-rewritten} then reads:
\begin{align}
  \label{eq:matter-potential}
  V(\varphi) = \frac{1}{2} U_{\rm eff}(x) \varphi^2 - 2 \kappa \Omega(x) (e^\varphi - 1) \ .
\end{align}
Under the approximations of Eq.~\eqref{eq:parameter-restrictions-dilaton}, we follow the strategy of~\cite{Shkerin:2021rhy} to approximate the effective potential $U_{\rm eff}(x)$ and the conformal factor $\Omega(x)$ for the regions far from and near the black hole horizon. Specifically, we will work in the following two distinct regions 
\begin{align}
  \label{eq:Ueff-Omega-approx}
  {\rm near\ horizon}: \quad & x \ll -\lambda^{-1} \ , \  U_{\rm eff}(x) \sim (m^2+2q\lambda^2)e^{2\lambda x} \nonumber \ ,  \Omega(x) \sim e^{2\lambda x} \ , \\
  {\rm far\ infinity}: \quad & x \gg \lambda^{-1} \ , \ \ \   U_{\rm eff}(x) \sim m^2 \ , \Omega(x) \sim 1 \ .
\end{align}
Here, $\lambda^{-1}$ characterizes the region where $U_{\rm eff}(x)$ changes rapidly. For the far-infinity case, we plot the potential in Eq.~\eqref{eq:matter-potential} in Fig.~\ref{fig:matter-potential}. This potential has a metastable minimum near the origin and is unbounded from below at large positive field values. In this context, vacuum decay corresponds to the field tunneling from the false vacuum near the origin into the positive runaway direction, where the true vacuum lies.

Under these assumptions, the non-linear equation of motion for the matter field in Eq.~\eqref{eq:linear-eom} thus becomes
\begin{align}
  \label{eq:eom_near_horizon}
  \left[-\partial_t^2 + \partial_x^2 -(m^2+2q\lambda^2)e^{2\lambda x}\right]\varphi + 2\kappa e^{2 \lambda x} e^\varphi &= 0 \ , \ x \ll -\lambda^{-1} \ , \\
  (-\partial_t^2 + \partial_x^2 -m^2)\varphi + 2\kappa e^\varphi &= 0 \ , \ x \gg \lambda^{-1} \ .
  \label{eq:eom_far_infinity}
\end{align}
To study vacuum decay, we need to solve the nonlinear equation of motion with appropriate boundary conditions corresponding to the false vacuum at initial times and the true vacuum in the runaway direction at late times. 

As demonstrated in~\cite{Shkerin:2021zbf}, in the large-field core with $m\gg \sqrt{\kappa}$, the inequality $2\kappa e^\varphi\gg m^2\varphi$ in the far region or $2\kappa e^\varphi\gg(m^2+2q\lambda^2)\varphi$ near the horizon can be satisfied. Therefore, we can neglect the linear term when analyzing the field equation of motion in the core region. Under this approximation, for $x \gg \lambda^{-1}$, the non-linear equation reduces to the Liouville equation, with the general solution
\begin{align}
  \label{eq:liouville_solution}
  \varphi = \ln \frac{4 F_R'(-u)F_L'(v)}{[1+\kappa F_R(-u)F_L(v)]^2} \ , 
\end{align}
where $u = t-x$ and $v = t+x$ and $F_R$ and $F_L$ are arbitrary functions. In the same massless limit, the solution at $x \ll -\lambda^{-1}$ can be obtained from the general Liouville solution by performing the field redefinition $\varphi = \psi - 2 \lambda x$, where $\psi$ satisfies the Liouville equation.

The bounce is constructed by matching its nonlinear core to a linear tail~\cite{Son:1993bz,Shkerin:2021zbf}. To illustrate the strategy of matching, it is easier to first consider a localized bounce in flat Euclidean space. We use $\rho$ to denote the distance from the bounce center and $r_c$ to denote the characteristic width of the nonlinear source $2\kappa e^\varphi$, which we assume satisfies $r_c \ll m^{-1}$. The bounce configuration can then be divided into the following three regions:
\begin{itemize}
  \item[(i)] $\rho \le r_c$, the mass term can be neglected, and we refer to the resulting solution as the ``core solution'' given by Eq.~\eqref{eq:liouville_solution};
  \item[(ii)] $r_c \ll \rho \ll m^{-1}$, matching region for solutions in (i) and (iii);
  \item[(iii)] $m^{-1} \le \rho$, the nonlinear term can be neglected, and we refer to the bounce solution as the linear ``tail solution'' given by Eq.~\eqref{eq:phi_b_tail}, whose properties and derivation will be discussed in detail later.
\end{itemize}
In the middle matching region, we equate the core solution and tail solution. For our setup, we aim to obtain the real-time bounce solution using a similar matching procedure between the nonlinear core and the linear tail, although real-time dynamics introduces additional subtleties compared to the Euclidean case.

\section{Formalism of vacuum decay induced by particle injection}
\label{sec:formalism}

The formalism of computing the false vacuum decay has a long history, from the early works on the semiclassical Euclidean approach~\cite{Coleman:1977py,Callan:1977pt,Linde:1981zj}, to numerous recent works on direct or real-time approaches~\cite{Witten:2010cx,Tanizaki:2014xba, Cherman:2014sba,Dunne:2015eaa, Andreassen:2016cff,Andreassen:2016cvx, Bramberger:2016yog,Michel:2019nwa,Ai:2019fri,Hertzberg:2019wgx,Mou:2019gyl,Hayashi:2021kro,Devoto:2022qen,Batini:2023zpi,Nishimura:2023dky,Steingasser:2024ikl,Pirvu:2024nbe,Gould:2026mtl}. Tunneling from excited or coherently oscillating states has also been studied using real- and Euclidean-time methods
\cite{Steingasser:2023gde,Steingasser:2024ikl,Garbrecht:2024end,Lin:2025wgc,Lin:2025bjn,Janssen:2026ybl,Janssen:2026qwq,Janssen:2026bsi}. We will adopt a real-time approach in this work, focusing on the dynamics induced by particle injection into the false vacuum outside the horizon of a black hole.

\subsection{Leading-order suppression exponent for vacuum decay}

The initial states in the false vacuum, denoted $|i_a\rangle$, contain right-moving Hawking radiation and left-moving particles with fixed total energy $E$ and particle number $N$. The Hawking statistical weights are incorporated into the initial-state vectors. We sum with unit weight over the left-moving states in the selected $(E,N)$ sector. The resulting $\sigma(E,N)$ is the inclusive decay probability summed over these initial states. The final states $|f_b\rangle$ are restricted to configurations in which the field has tunneled into the runaway direction corresponding to the true vacuum. The inclusive vacuum decay probability is
\begin{align}
  \sigma(E,N) = \sum_{a,b} \langle i_a | \hat{\mathscr{S}}^\dagger | f_b \rangle \langle f_b | \hat{\mathscr{S}}| i_a \rangle  \ ,
\end{align}
where we sum over all such initial and final states, and $\hat{\mathscr{S}}$ is the evolution operator. We define the final state projector as $\hat{Q}_{\rm true} = \sum_b |f_b\rangle \langle f_b|$, where the subscript “true” labels the true vacuum sector. The initial states can be described by the density matrix $\hat{\rho}_{\rm in}=\sum_a |i_a\rangle \langle i_a|$. Equivalently, we can write~\cite{Shkerin:2021zbf}
\begin{align}
  \label{eq:cross_section}
  \sigma(E,N) 
  & = {\rm Tr}\left( \hat{Q}_{\rm true} \hat{\mathscr{S}} \hat{\rho}_{\rm in}  \hat{\mathscr{S}}^\dagger \right) \nonumber \\
  & =  \int \mathcal{D}[\varphi_{+i}] \mathcal{D}[\varphi_{-i}] \langle \varphi_{+i},t_i | \hat{\rho}_{\rm in}  |\varphi_{-i},t_i \rangle \langle \varphi_{-i},t_i |\hat{\mathscr{S}}^\dagger \hat{Q}_{\rm true} \hat{\mathscr{S}}|\varphi_{+i},t_i \rangle \ ,
\end{align}
where in the second line we have inserted complete sets of field eigenstates at the initial time, 
\begin{align}
\hat{\varphi}(t_i,x) | \varphi_i,t_i \rangle = \varphi_i(x) | \varphi_i,t_i \rangle \ .
\end{align}
The $+$ and $-$ in the subscripts of the field eigenstates label forward evolution on the upper branch and backward evolution on the lower branch of the real-time contour, respectively. The approach we adopted appears in similar works on real-time vacuum decay, such as~\cite{Hertzberg:2019wgx,Steingasser:2023gde,Steingasser:2024ikl}.

We next construct the initial density matrix and express the inclusive decay probability as a path integral, from which we derive the semiclassical saddle-point equations. Throughout this work, we retain only the leading semiclassical suppression exponent and do not calculate the prefactor. The overall normalization factors are therefore left implicit. First, the initial density matrix can be written as
\begin{align}
  \label{eq:rho_in}
  \hat{\rho}_{{\rm in}} = \hat{\rho}_R^U \otimes \hat{\Pi}^{E,N}_{L} \ ,
\end{align}
where $\hat{\rho}_R^U$ denotes the right-moving Unruh state; it corresponds to the Hawking radiation outgoing from the black hole. The operator $\hat{\Pi}^{E,N}_{L}$ selects {\it all} left-moving states incident from spatial infinity with total Killing energy $E$ and particle number $N$. We implement the constraints using the projectors from the semiclassical treatment of collision-induced tunneling~\cite{Khlebnikov:1991th,Rubakov:1991fb,Rubakov:1992ec,Kuznetsov:1997az,Rubakov:1996vz,Levkov:2004tf,Levkov:2004ij,Demidov:2015bua}. We use a Dirac delta for the continuous energy spectrum and a Kronecker delta for the integer particle number. Their Fourier representations are
\begin{align}
  \delta(\hat{H}_L - E ) = \int_{-\infty}^{\infty} \frac{\mathrm{d}\xi}{2\pi} e^{i \xi (\hat{H}_L - E)} \ , \ \delta(\hat{N}_L - N ) = \int_{-\pi}^{\pi} \frac{\mathrm{d}\eta}{2\pi} e^{i \eta (\hat{N}_L - N)} \ ,
\end{align}
where $\hat{H}_L$ and $\hat{N}_L$ are the free Hamiltonian and number operator for the left-moving modes in the false-vacuum region, respectively. For this two-dimensional model, their definitions appear in Eqs.~\eqref{eq:H0_decomposition} and~\eqref{eq:N_L_definition}. A similar definition of the right-moving free Hamiltonian $\hat{H}_R$ appears in Eq.~\eqref{eq:H0_decomposition}. Since $\hat H_L$ and $\hat N_L$ commute, we can impose both constraints on their common eigenstates using the Fourier representations. The $\xi$ and $\eta$ are auxiliary variables. Note that our prepared left-moving states are initially in the false-vacuum region, where the non-linear interactions are negligible. We can therefore use the free-field Hamiltonian and number operator in the above expressions.
We thus write $\hat{\Pi}^{E,N}_{L}$ as
\begin{align}
  \label{eq:projector_EN}
  \hat{\Pi}^{E,N}_L & = \delta(\hat{H}_L - E) \delta(\hat{N}_L - N) \nonumber \\
  & = \int_{-\infty}^{\infty} \frac{\mathrm{d}\xi}{2\pi}\int_{-\pi}^{\pi} \frac{\mathrm{d}\eta}{2\pi}  e^{-i \xi E - i \eta N} e^{i \xi \hat{H}_L + i\eta \hat{N}_L} \ .
\end{align}
In the path integral for the inclusive probability in Eq.~\eqref{eq:cross_section}, we treat the $\xi$ and $\eta$ integrals using the saddle-point method. Following treatments in Refs.~\cite{Khlebnikov:1991th,Rubakov:1992ec}, we assume the saddle-point values for the auxiliary variables are purely imaginary, and the contours can be deformed through a real saddle $(T,\theta)$ without crossing singularities. In other words, we parametrize the auxiliary variables as
\begin{align}
  \label{eq:xi_eta}
  \xi = i T \ , \ \eta = i \theta \ .
\end{align}

For a single right-moving mode, we have
\begin{align}
  \label{eq:rho_R_U}
  \hat{\rho}_R^U & \sim e^{-\beta_H \hat{H}_R} = \sum_{n=0}^{\infty} \left( e^{-\beta_H \omega} \right)^n |n\rangle \langle n| \ , 
\end{align}
where $\beta_H = 1/T_H$ is the inverse Hawking temperature (Eq.~\eqref{eq:Hawking-temperature}), which should not be confused with the auxiliary variable $T$ in the projection operator. In the second equality, we have inserted a complete set of Fock states for this mode. As we mentioned earlier, proper normalization factors are left implicit, so we use the symbol $\sim$ to indicate that the expressions are understood up to such normalization factors. For $\hat{\Pi}^{E,N}_L$, the Gaussian operator part of Eq.~\eqref{eq:projector_EN} for a single mode can be written as
\begin{align}
  \hat{\Pi}^{E,N}_L & \supset e^{-T \hat{H}_L - \theta \hat{N}_L} = \sum_{n=0}^{\infty} \left( e^{-T \omega -\theta}\right)^n |n\rangle \langle n| \ .
  \label{eq:projector_EN_single_mode}
\end{align}
We are thus motivated to express the initial density matrix in this single-mode example as
\begin{align}
  \label{eq:rho_in_single_mode}
  \hat{\rho}_{\rm in} = \int \frac{\mathrm{d}T}{2\pi i} \int \frac{\mathrm{d}\theta}{2\pi i} e^{T E + \theta N} \hat{\rho}_{\rm in}^{G} \ , 
\end{align}
where $\hat{\rho}_{\rm in}^{G}$ denotes the Gaussian part of the initial density matrix
\begin{align}
  \label{eq:rho_in_G_single_mode}
  \hat{\rho}_{\rm in}^{G} = e^{-\beta_H \hat{H}_R} \otimes e^{-T \hat{H}_L - \theta \hat{N}_L} \ .
\end{align}
The generalization to multiple modes is straightforward. We give the explicit expression for $\hat{\rho}_{\rm in}^{G}$ in Eq.~\eqref{eq:rho_in_G}. At fixed $T$ and $\theta$, the multimode operator $\hat{\rho}_{\rm in}^{G}$ is Gaussian in the free-field variables. Integrating over $T$ and $\theta$ implements the exact $(E,N)$ projection, and we evaluate these integrals, together with the field integral, using the saddle-point method.

\begin{figure}[htbp]
  \centering
  \includegraphics[width=0.9\textwidth]{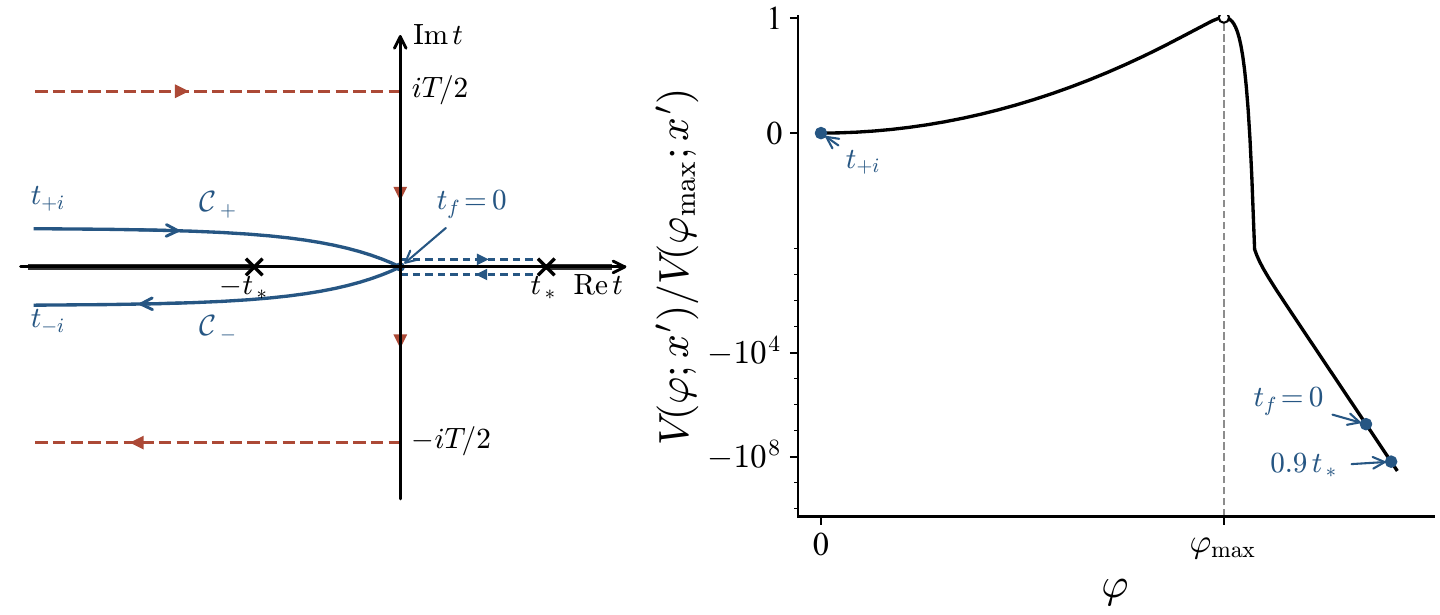}
  \caption{Left panel: The real-time contour $\mathcal{C}$ is shown in solid blue. The subscripts $+$ and $-$ label the upper and lower branches, respectively. The dashed blue lines along the positive real axis indicate the subsequent runaway evolution of the field (see Fig.~\ref{fig:matter-potential} and the right panel). The thick black lines indicate the branch cuts starting at $\pm t_*$. Right panel: The normalized matter field potential of Eq.~\eqref{eq:matter-potential} as a function of the scalar field $\varphi$, where $\varphi_{\rm max}$ denotes the field position of the local maximum of the potential. In the right panel, we mark the field values at $t_f$ and $0.9 t_*$ for the core bounce solution ($x=x'$) given in Eq.~\eqref{eq:phi_b_near_horizon_small_theta} with a chosen benchmark, where the core solution tends to infinity as $t$ approaches $t_*$.}
  \label{fig:contour}
\end{figure}

Using the coherent-state representation, evaluating $\sigma(E,N)$ reduces, at leading semiclassical order, to a classical boundary-value problem~\cite{Khlebnikov:1991th,Rubakov:1991fb,Tinyakov:1991fn,Rubakov:1992ec,Shkerin:2021zbf}. We present the derivation in App.~\ref{sec:leading_exponent}. The exponent entering the path integral is
\begin{align}
  \label{eq:leading_order_exponent_I}
  \mathcal I[\Psi,T,\theta;E,N]=-iS[\varphi_{\mathcal C}]-\mathcal W_i-ET-N\theta \ ,
\end{align}
where $S[\varphi_\mathcal{C}]$ is the matter action~\eqref{eq:matter-action-rewritten} evaluated along the time contour $\mathcal{C}$ shown in solid blue in Fig.~\ref{fig:contour}. The initial-state contribution $\mathcal{W}_i$ is given in Eq.~\eqref{eq:W_i_exponent}. The full path integral, including the integration measure, is presented in Eq.~\eqref{eq:sigma_EN_measure}.

At early times $t\to t_{\pm i}$, when the matter field is close to the false vacuum, the classical bounce solution can be expressed in terms of the mode functions as
\begin{align}
\label{eq:linear_region_field_configuration}
  \varphi_{\pm,b}(t,x) = {\rm g} \sum_{I= R,L} \int \frac{\mathrm{d}\omega}{\sqrt{4\pi \omega}} \left[ F_{\pm, I, \omega} f_{I,\omega}(x) e^{-i\omega t} + G_{\pm, I, \omega} f^*_{I,\omega}(x) e^{i\omega t} \right] \ ,
\end{align}
where $F_{\pm, I, \omega}$ and $G_{\pm, I, \omega}$ are the mode coefficients in the respective $I$-th mode at the initial times, and where $I=R,L$ denotes the right- and left-moving modes, respectively. The coefficients $F_{\pm, I, \omega}$ and $G_{\pm, I, \omega}$ are related by the saddle-point conditions at the initial times. The lower limit of the $\omega$ integral is $0$ for the $R$ channel and $m$ for the $L$ channel.

Let $\Psi$ denote the field and coherent-state integration variables in Eq.~\eqref{eq:sigma_EN_measure} and apply the following saddle point relations
\begin{align}
  \label{eq:saddle_point_condition}
  \frac{\delta\mathcal I}{\delta\Psi}=0,\qquad
  \frac{\partial\mathcal I}{\partial T}=0,\qquad
  \frac{\partial\mathcal I}{\partial\theta}=0 .
\end{align}
Evaluating the path integral at the saddle point, we obtain the leading semiclassical suppression exponent $\mathcal{P}(E,N)$ for the inclusive decay probability~\eqref{eq:cross_section} as
\begin{align}
  \label{eq:sigma_EN_leading_exponent}
  \sigma(E,N) &\sim \exp\left[-\mathcal P(E,N)\right] \ , \\
  \mathcal P(E,N)&= \left(-i S[\varphi_{\mathcal C}] - \mathcal W_i - E T - N \theta\right)_{\rm saddle} \ .
\end{align}

Variation of the initial fields and coherent-state variables gives the following relations among the mode coefficients, as derived in App.~\ref{sec:boundary}:
\begin{align}
  \label{eq:boundary_conditions_explicit}
  F_{+,R,\omega} &= e^{-\beta_H \omega} F_{-,R, \omega} \ , \ F_{+,L,\omega} = e^{-(T\omega+\theta)} F_{-,L, \omega} \ , \nonumber \\
G_{-,R,\omega} &= e^{-\beta_H \omega}G_{+,R, \omega} \ , \ G_{-,L,\omega} = e^{-(T\omega+\theta)} G_{+,L, \omega} \ .
\end{align}
We further assume that the fields on the upper and lower branches are complex conjugates of each other, i.e., $\varphi_-(t,x) = \varphi_+(t^*,x)^*$. The boundary conditions then simplify to
\begin{align}
  \label{eq:FG_relation}
  F_{+,R,\omega} = e^{-\beta_H \omega} G^*_{+,R,\omega} \ , \ F_{+,L,\omega} = e^{-(T\omega+\theta)} G^*_{+,L,\omega} \ .
\end{align}

The left panel of Fig.~\ref{fig:contour} shows the time contour $\mathcal{C}$ used in this work. The initial density matrix~\eqref{eq:rho_in} sets the boundary conditions at $t_{\pm i}$, incorporating both outgoing Hawking radiation and injected particles. At $t_f=0$, the two branches meet, and the field subsequently evolves along the runaway direction. The contributions to the action from the two coincident branches after $t_f$ cancel each other.

To illustrate the runaway behavior, the right panel shows the core field configuration at $x=x'$ evaluated at $t_f$ and $0.9t_*$ for a representative benchmark of Eq.~\eqref{eq:phi_b_near_horizon_small_theta}. Here, $t_*$ denotes the positive real-time singularity of the core solution at $x=x'$. Although the nonlinear core approximation captures this runaway behavior, it cannot describe the entire evolution along $\mathcal{C}$, particularly at early times when the field is close to the false vacuum. In this region, the linear tail describes the bounce solution. While the leading contribution to the bounce action comes from the nonlinear core~\cite{Shkerin:2021zbf}, we determine the core parameters by matching it to the linear tail, which we construct in Sec.~\ref{sec:green_function_energy}.

The red dashed contour illustrates the time path commonly adopted in flat-spacetime studies of collision-induced tunneling~\cite{Rubakov:1992ec,Son:1993bz,Levkov:2004ij,Levkov:2004tf,Demidov:2015bua}. Shifting the initial time on the upper branch by $iT/2$ absorbs the factor $e^{-T\omega}$ in the left-moving boundary condition of Eq.~\eqref{eq:FG_relation}. In our non-equilibrium setup, we retain the original contour and keep the boundary conditions in their original form.

Varying the exponent with respect to $T$ and $\theta$ gives expressions for $E$ and $N$ in terms of the coefficients $F$ and $G$:
\begin{align}
  \label{eq:E_N_relations}
  E & = \int \mathrm{d}\omega\ \omega  F_{+,L,\omega}  G_{+,L,\omega} \ , \\
  N & = \int \mathrm{d}\omega\ F_{+,L,\omega}  G_{+,L,\omega} \ .
  \label{eq:N_relation}
\end{align}
The detailed derivation appears in App.~\ref{sec:boundary}. Since we constrain only the left-moving modes, $E$ and $N$ are determined by the left mode coefficients.

The above boundary conditions simplify the complicated expression for $\mathcal{W}_i$ to the simple relation in Eq.~\eqref{eq:W_i_simplified}, which further cancels the boundary terms in $iS[\varphi_\mathcal{C}]$. We could therefore define part of the leading suppression exponent as
\begin{align}
  \label{eq:B_def}
  \mathcal{B}(T,\theta) & \equiv -i S[\varphi_\mathcal{C}] - \mathcal{W}_i \ , \nonumber \\
  & = -\frac{i}{{\rm g}^2} \int \mathrm{d}x\, \int_{\mathcal{C}} \mathrm{d}t\, \Omega(x) \left( \frac{1}{2} \varphi_b V_{\rm int}'(\varphi_b) - V_{\rm int}(\varphi_b) \right) \ .
\end{align}
The quantity $\mathcal{B}(T,\theta)$ serves as the generating function for the injected energy $E$ and particle number $N$ through the Legendre relations~\eqref{eq:legendre_relation}, which follow directly from the analysis of the boundary conditions discussed after Eq.~\eqref{eq:partial_P_theta}. 

The leading suppression exponent can then be expressed as
\begin{align}
  \label{eq:leading_exponent_P}
  \mathcal{P}(E,N) = \mathcal{B}(T,\theta) - E T - N \theta \ ,
\end{align}
where we have omitted the subscript indicating the specific saddle-point values of $T$ and $\theta$ for brevity.
We note that
\begin{align}
  d \mathcal{P}(E,N) = - T dE - \theta dN \ .
\end{align}
Thus, for positive $T$ and $\theta$, the leading suppression exponent $\mathcal{P}(E,N)$ decreases with increasing energy $E$ and particle number $N$.

\subsection{The Green function, injected energy and particle number}
\label{sec:green_function_energy}

At the end of Sec.~\ref{sec:dilaton_bh_review}, we discuss constructing the core solution in the region where non-linear effects are significant. As discussed there, the matching method also requires a tail solution in which the non-linear effects are negligible. We construct the tail solution via the Green function, discuss new features of the Green function in our setup, and derive explicit expressions for the injected total energy $E$ and particle number $N$.

We define the Green function $G(t,x;t',x')$ as 
\begin{align}
  \label{eq:green_function_def}
  G(t,x;t',x') = \frac{1}{{\rm g}^2} \langle \mathcal{T}\hat{\varphi}(t,x) \hat{\varphi}(t',x') \rangle \ , 
\end{align}
where $t',x'$ denote the core coordinates in spacetime where the non-linear effects are significant. At fixed $T$ and $\theta$, we evaluate the normalized expectation value with the Gaussian operator in Eq.~\eqref{eq:rho_in_G_single_mode}. The matter field operator $\hat{\varphi}$ is given in Eq.~\eqref{eq:field_operator_expansion}. Both field insertions in Eq.~\eqref{eq:green_function_def} lie on the forward upper branch $\mathcal{C}_+$, where contour ordering reduces to time ordering $\mathcal{T}$. Thus $G=G^{++}$ in the Schwinger--Keldysh notation~\cite{Schwinger:1960qe,Keldysh:1964ud,Chen:2017ryl}. At the real saddle-point values of $T$ and $\theta$, the Gaussian operator in Eq.~\eqref{eq:rho_in_G_single_mode} is Hermitian. Hence, for real $t$ and $t'$, $G^{--}(t,x;t',x')=[G^{++}(t,x;t',x')]^*$ in the backward lower branch $\mathcal{C}_-$. The Green function satisfies 
\begin{align}
  \left[ -\partial_t^2 + \partial_x^2 - U_{\rm eff}(x) \right] G(t,x;t',x') = i\delta(t-t')\delta(x-x') \ .
  \label{eq:green_function_eq}
\end{align}
Recalling the equation of motion for the bounce solution given in Eq.~\eqref{eq:linear-eom}, we could express it as
\begin{align}
  \label{eq:phi_b_contour}
  \varphi_b(t,x) = -i\int_{\mathcal{C}} \mathrm{d}t' \mathrm{d}x' G_{\mathcal{C}}(t,x;t',x') \Omega(x') V^\prime_{\rm int}(\varphi_b(t',x')) \ ,
\end{align}
where $\mathcal{C}=\mathcal{C}_+ \cup \mathcal{C}_-$ is the full time contour. In the two-dimensional model, we consider the regime in which the bounce core is much smaller than the inverse scalar mass. The analytic bounce solution can then be obtained by the matching procedure outlined at the end of Sec.~\ref{sec:dilaton_bh_review}. A more systematic discussion of matching appears in Ref.~\cite{Shkerin:2021zbf}. Outside the core, we approximate the bounce solution as being generated by a point-like source. The solution is therefore proportional to the Green function. As discussed at the end of Sec.~\ref{sec:dilaton_bh_review}, the tail solution takes the form
\begin{align}
  \label{eq:phi_b_tail}
  \varphi_{\rm b,tail}(t,x;t_1,x_1) = 8\pi G(t,x;t_1,x_1)  \ ,
\end{align}
where $t_1$ and $x_1$ denote the spacetime coordinates of the point-like core. Eq.~\eqref{eq:phi_b_contour} involves the contour-ordered Green’s function on the full contour. Eq.~\eqref{eq:phi_b_tail} gives the tail on the upper branch, where we use the time-ordered Green’s function. The coefficient $8\pi$ is fixed by matching the logarithmic term in the outer expansion of the core solution~\eqref{eq:liouville_solution} to the short-distance singularity of $G(t,x;t_1,x_1)$. 

We need analytic expressions for the tail bounce solution before the matching procedure. We therefore need an analytic expression for the Green function in the relevant spacetime regions. We now evaluate the Green function~\eqref{eq:green_function_def}. We first notice that the expectation value for the number operator of a given mode reads
\begin{align}
  \label{eq:number_operator_expectation}
  \langle \hat{a}^{\dagger}_{R, \omega} \hat{a}_{R, \omega'} \rangle = \delta(\omega - \omega') \frac{1}{e^{\beta_H \omega}-1} \ , \ \langle \hat{a}^{\dagger}_{L, \omega} \hat{a}_{L, \omega'} \rangle = \delta(\omega - \omega') \frac{1}{e^{T \omega + \theta}-1} \ ,
\end{align}
where the angle brackets denote the computation of the normalized expectation value. These results follow from a standard calculation for the Gaussian operators in Eq.~\eqref{eq:rho_in_G_single_mode}. The Green function can be further written as
\begin{align}
  G(t,x;t',x') &= \sum_{I=R,L} \int  \frac{\mathrm{d}\omega}{4\pi\omega} \left[ (\Theta(t-t^\prime) + n_I)e^{-i\omega(t-t^\prime)} f_{I,\omega}(x)f_{I,\omega}^*(x')  \right. \nonumber \\
  & \left. \qquad + (\Theta(t^\prime - t) + n_I) e^{i\omega(t-t^\prime)} f_{I,\omega}^*(x)f_{I,\omega}(x') \right] \ ,
\end{align}
where $\Theta(t)$ is the step function, $f_{I,\omega}(x)$ are the mode functions given in Eqs.~\eqref{eq:fR_mode} and~\eqref{eq:fL_mode}, and the expression for $n_I$ is given by
\begin{align}
  \label{eq:n_I_def}
    n_R(\omega) = \frac{1}{e^{\beta_H \omega} - 1} \ , \ n_L(\omega) = \frac{1}{e^{T\omega+\theta}-1} \ .
\end{align}

Using the symmetry of the mode sum, $\sum_I f_{I,\omega}(x)f_{I,\omega}^*(x')=\sum_I f_{I,\omega}^*(x)f_{I,\omega}(x')$, we can equivalently write the Green function as
\begin{align}
  \label{eq:Green_function_organized}
  G(t,x;t^\prime,x^\prime) &= \sum_{I=R,L} \int \frac{\mathrm{d}\omega}{4\pi \omega} \left[ f_{I,\omega}(x) f_{I,\omega}^*(x^\prime) e^{-i\omega|t-t^\prime|} \right. \nonumber \\
  &\left. \qquad + n_I(\omega) \left(f_{I,\omega}(x) f_{I,\omega}^*(x^\prime)e^{-i\omega(t-t^\prime)} + f_{I,\omega}^*(x) f_{I,\omega}(x^\prime)e^{i\omega(t-t^\prime)} \right) \right] \ ,
\end{align}
where the first line denotes the Green function in the Boulware vacuum~\cite{Shkerin:2021zbf}, where both the right-moving and left-moving modes are empty. As we discussed in Eq.~\eqref{eq:U_eff_asymptotics}, the effective potential has different asymptotic values at the two ends. The frequency ranges are therefore $[0,\infty)$ for right-moving modes and $[m,\infty)$ for left-moving modes.

Two limiting cases of Eq.~\eqref{eq:Green_function_organized} are worth noting. As $\theta\to\infty$ at fixed $T>0$, $n_L$ vanishes, and we recover the Unruh Green function. For $T=\beta_H$ and $\theta=0$, we recover the Hartle-Hawking Green function. These limits provide useful consistency checks for the analytic expressions obtained after performing the frequency integrals. Their application to the final vacuum decay probability requires additional care because of the Legendre transform associated with the fixed-$E$ and fixed-$N$ constraints.

For our purpose, it is convenient to further decompose the Green function as
\begin{align}
  \label{eq:Green_function_decomposition}
  G(t,x;t^\prime,x^\prime) &= G_U(t,x;t^\prime,x^\prime) + \Delta G_{L; T,\theta}(t,x;t^\prime,x^\prime) \ ,
\end{align}
where $G_U$ is the Unruh Green function~\cite{Shkerin:2021rhy} and $\Delta G_{L; T,\theta}$ is the additional contribution from the left-moving modes. Only the latter term requires a new calculation. This term can be organized as
\begin{align}
  \label{eq:Delta_G_L_expression}
  \Delta G_{L; T,\theta}(t,x;t^\prime,x^\prime) &= \int_{m}^{\infty} \frac{\mathrm{d}\omega}{4\pi \omega} n_L(\omega) \left(f_{L,\omega}(x) f_{L,\omega}^*(x^\prime)e^{-i\omega(t-t^\prime)} + f_{L,\omega}^*(x) f_{L,\omega}(x^\prime)e^{i\omega(t-t^\prime)} \right) \ , 
\end{align}
where $n_L(\omega)$ is given by Eq.~\eqref{eq:n_I_def}. Evaluating this integral requires care, so we defer the details to App.~\ref{sec:approximation_method} and present the final result in App.~\ref{sec:green_function}.

We now explicitly verify that the tail solution in Eq.~\eqref{eq:phi_b_tail} reproduces the expected behavior as $t_{+i} \to -\infty$ (the initial time). By time-translation invariance, we set $t_1=0$. We then match $\varphi_{\rm b,tail}(t_{+i}\to -\infty,x;0,x_1)$ with the initial mode expansion in Eq.~\eqref{eq:linear_region_field_configuration}. This leads to
\begin{align}
  \label{eq:FG_tail_solution}
  F_{+I,\omega} = \frac{4}{{\rm g}}\sqrt{\frac{\pi}{\omega}}n_I f_{I,\omega}^*(x_1) \ , \ G_{+I,\omega} = \frac{4}{{\rm g}}\sqrt{\frac{\pi}{\omega}} (1+n_I) f_{I,\omega}(x_1) \ , \ I = R,L \ ,
\end{align}
which satisfy the boundary condition of Eq.~\eqref{eq:FG_relation}, confirming that the Green function satisfies the required boundary conditions in the linear tail region. Substituting these coefficients into Eqs.~\eqref{eq:E_N_relations} and~\eqref{eq:N_relation}, we obtain
\begin{align}
  \label{eq:E_N_T_theta}
  E(T,\theta) & = \frac{16 \pi}{{\rm g}^2}\int_{m}^{\infty} \mathrm{d}\omega \, \frac{e^{-T\omega-\theta}}{(1-e^{-T\omega-\theta})^2} |f_{L,\omega}(x_1)|^2 \ , \\
  N(T,\theta) & =\frac{16 \pi}{{\rm g}^2}\int_{m}^{\infty} \frac{\mathrm{d}\omega}{\omega} \, \frac{e^{-T\omega-\theta}}{(1-e^{-T\omega-\theta})^2} |f_{L,\omega}(x_1)|^2 \ .
  \label{eq:N_T_theta}
\end{align}
We note that the above expressions contain the factor $|f_{L,\omega}(x_1)|^2$, which depends on the nucleation position $x_1$ and the potential-barrier quantities (the $q,\lambda$, etc. in Eq.~\eqref{eq:linear-eom}). We do not interpret this as meaning that the initial energy and particle number depend on those quantities. Instead, for given $E$ and $N$, the above relations implicitly determine the corresponding values of $T$ and $\theta$:
\begin{align}
  \label{eq:T_theta_dependence}
  T = T(E,N,x_1,q, \lambda, \cdots) \ , \ \theta = \theta(E,N,x_1,q, \lambda, \cdots) \ .
\end{align}
We note that the integration measure variables (see Eq.~\eqref{eq:sigma_EN_measure}) contain the auxiliary parameters $T$ and $\theta$. Their values are determined by the semiclassical saddle-point relations. Changing the barrier parameters or the nucleation site $x_1$ can change the mode functions at $x_1$ and, hence, the saddle-point values of $T$ and $\theta$. A similar interpretation appears in instanton-like scattering processes in flat spacetime~\cite{Son:1993bz} \footnote{See Eqs.~(34) and (35) of that reference and the discussion that follows.}.

\section{Vacuum decay results}
\label{sec:vacuum_decay_results}

To obtain an analytic result for the leading-order suppression exponent $\mathcal{P}(E,N)$, we need to make approximations that simplify the evaluation of the Green functions and the subsequent computation of the tunneling exponent. We relegate the systematic discussion of the approximation methods to App.~\ref{sec:approximation_method}.

Nevertheless, we still need to highlight a few key approximations that play a crucial role in our analysis. We work in the regime $mT\ll 1$ and consider two limits of the auxiliary parameter $\theta$. The cases $\theta\ll 1$ and $\theta\gg 1$ correspond to larger and smaller numbers of injected particles, respectively. Finally, we evaluate the Green function at small separations satisfying Eq.~\eqref{eq:close_separation_condition}. To match the core, we use this expansion at separations that are also large compared with the core size, so the point-source approximation in Eq.~\eqref{eq:phi_b_tail} applies.

We discuss the near-horizon and far regions separately, as the behavior of the bounce solution and the corresponding Green functions can differ significantly in these two regimes.

\subsection{Tunneling near the horizon}

\paragraph{Case with $\theta \ll 1$: }

In this regime, the left-moving sector contains many injected particles, as we will see below. The resulting Green function for this case is given in Eq.~\eqref{eq:green_function_left_small_theta}, which shows that the singularity structure contains the right-moving thermal sector with Hawking temperature $T_H = \lambda/2\pi$ and the left-moving ``thermal-like'' sector with an effective temperature $1/T$. We emphasize that this approximation is valid only in the limit of $\theta\ll 1$, $mT \ll 1$ and for closely separated spacetime points, so that the higher-order spacetime-dependent term in Eq.~\eqref{eq:DeltaG_left_explicit} can be neglected. 

This behavior follows from the occupation-number expectation value in Eq.~\eqref{eq:number_operator_expectation} in the limit $\theta \ll 1$. One can also infer this from the Gaussian part of the initial density matrix in Eq.~\eqref{eq:rho_in_single_mode}. However, as mentioned earlier, this does not mean our initial particle-injection setup is thermal, since the Green function is evaluated at fixed $T$ and $\theta$. The full suppression exponent at fixed $E$ and $N$ also contains the terms $-ET-N\theta$ in Eq.~\eqref{eq:leading_exponent_P}.

Motivated by the structure of the Green functions, for the non-linear core solution of Eq.~\eqref{eq:liouville_solution}, we propose the following ansatz
\begin{align}
  \label{eq:nonlinear_core_ansatz_horizon}
  F_R= \frac{C}{\lambda}\left( \exp\left[\lambda (x-x'-t)\right] - d\right) \ , \ F_L= \frac{C T}{2\pi }\left( \exp\left[\frac{2\pi}{T} (x-x'+t)\right] - d\right) \ ,
\end{align}
where $C$ and $d$ are constants to be determined. The functions $F_R$ and $F_L$ reflect the thermal and thermal-like terms in the Green function, with temperatures $T_H=\lambda/(2\pi)$ and $1/T$, respectively.  

As mentioned after Eq.~\eqref{eq:liouville_solution}, the near-horizon bounce solution reads
\begin{align}
  \varphi_{\rm b, near}^{\theta\ll 1} = \ln \frac{4 F_R'F_L'}{[1+\kappa F_RF_L]^2} - 2\lambda x \ .
\end{align}

With the parametrization
\begin{align}
  d = \sqrt{1-b} \ , \quad C^2 = \frac{2 \pi\lambda }{\kappa T b} \ ,
\end{align}
the near-horizon bounce solution can be expressed as~\cite{Hu:2026udq}
\begin{align}
  \label{eq:phi_b_near_horizon_small_theta}
  \varphi_{\rm b, near}^{\theta\ll 1} = \ln \frac{2\pi \lambda b}{\kappa T  \left(\cosh \left[ \frac{\lambda(x-x'-t)}{2} +  \frac{\pi(x-x'+t)}{T}\right] - \sqrt{1-b} \cosh \left[ \frac{\pi(x-x'+t)}{T}- \frac{\lambda(x-x'-t)}{2}\right] \right)^2} - 2 \lambda x \ .
\end{align}

We work in the small-core regime,
\begin{align}
  b \ll 1 \,.
  \label{eq:small_core_condition}
\end{align}
In the matching region outside the core, the term proportional to $b$ in the denominator of Eq.~\eqref{eq:phi_b_near_horizon_small_theta} is subleading. The core solution there takes the form
\begin{align}
  \label{eq:phi_b_horizon}
  \varphi_{\rm b, near}^{\theta\ll 1} \simeq  -2 \ln\left[ 4 \sinh \frac{\lambda }{2}(x-x'-t) \sinh \frac{ \pi }{ T}(x-x'+t)\right] + \ln \frac{8 \lambda \pi b}{\kappa T} - 2 \lambda x \ .
\end{align}
Using the Green function~\eqref{eq:green_function_left_small_theta} in the tail solution~\eqref{eq:phi_b_tail}, we match the tail to the core expansion~\eqref{eq:phi_b_horizon} in the overlap region and obtain
\begin{align}
  \label{eq:b_near_horizon_small_theta}
  b_{\rm near}^{\theta\ll 1} = \frac{\kappa T}{8 \lambda \pi} e^{8 \pi \mathcal{D}_{\rm near}^{\theta\ll 1}\left(T,\theta,\frac{q \lambda}{m}\right)} e^{-2 \lambda x'} \ , 
\end{align}
where $\mathcal{D}_{\rm near}^{\theta\ll 1}\left(T,\theta,\frac{q \lambda}{m}\right)$ denotes the spacetime-independent part of the Green function given in Eq.~\eqref{eq:D_function_near_small_theta}. Here $x'$ denotes the location of the nucleation center in the near-horizon region. We then substitute the core bounce solution~\eqref{eq:phi_b_near_horizon_small_theta} into the $\mathcal{B}(T,\theta)$~\eqref{eq:B_def}. Following the procedure outlined in~\cite{Shkerin:2021zbf,Shkerin:2021rhy,Hu:2026udq}, we can write $\mathcal{B}(T,\theta)$ for small values of the core parameter $b$ as
\begin{align}
\label{eq:B_near_horizon_small_theta_intermediate}
  \mathcal{B}(T,\theta) = \frac{4\pi}{{\rm g}^2} \left[ \ln \frac{8\pi \lambda }{\kappa b T} - 2 \lambda x' - 4 \right] \ ,
\end{align}
where substituting $b_{\rm near}^{\theta\ll 1}$ from Eq.~\eqref{eq:b_near_horizon_small_theta} cancels the dependence on $x'$ and gives
\begin{align}
\label{eq:B_near_horizon_result_small_theta}
  \mathcal{B}(T,\theta) & = \frac{16 \pi}{{\rm g}^2} \left[ \ln \sqrt{\frac{2 \pi \lambda }{\kappa T}} - 2 \pi \mathcal{D}_{\rm near}^{\theta\ll 1}\left(T,\theta,\frac{q \lambda}{m}\right) + \ln 2 - 1 \right] \ .
\end{align}
For $T=1/T_H$ and $\theta=0$, the above result reduces to the Hartle-Hawking state result reported in~\cite{Shkerin:2021rhy}. Our leading suppression exponent $\mathcal{P}(E,N)$ is the Legendre transform of $\mathcal{B}(T,\theta)$ with respect to the variables $T$ and $\theta$. To evaluate it, we obtain the total energy $E$ and particle number $N$ of the left-moving sector from Eq.~\eqref{eq:legendre_relation}. We have verified that the same results follow, to the order retained, from Eqs.~\eqref{eq:E_N_T_theta} and~\eqref{eq:N_T_theta}. The expressions for $E$ and $N$ are given in Eqs.~\eqref{eq:E_near_horizon_small_theta} and~\eqref{eq:N_near_horizon_small_theta}, respectively. After that, the evaluation of $\mathcal{P}(E,N)$ proceeds straightforwardly (see Eq.~\eqref{eq:leading_exponent_P}), leading to 
\begin{align}
  \label{eq:P_near_horizon_small_theta}
  \mathcal{P}(E,N) = \frac{16\pi}{{\rm g}^2} \left[ \ln \sqrt{\frac{2\pi \lambda}{\kappa T}} -\frac{2 }{m T}\mathcal{A}\left(\frac{\theta}{m T}, \frac{q \lambda}{m} \right) - \frac{\lambda}{\pi m }\mathcal{H}\left(\frac{q\lambda}{m} \right)- \frac{\theta}{12} +  \ln 2 -\frac{1}{2} \right] \ ,
\end{align}
where the functions $\mathcal{A}$ and $\mathcal{H}$ are defined in Eqs.~\eqref{eq:A_function} and~\eqref{eq:Hy_definition}, respectively.  In the above result, $T$ and $\theta$ are implicit functions of the energy $E$ and the particle number $N$, as discussed in Eq.~\eqref{eq:T_theta_dependence}.

We define two useful quantities related to the left-moving sector of the injected particles. The normalized particle number $n$ is related to $N$ by 
\begin{align}
  \label{eq:N_n_relation}
  N = \frac{16 \pi}{{\rm g}^2} \, n \ .
\end{align}
We define an average Lorentz factor $\bar{\gamma}$ as
\begin{align}
  \label{eq:gamma_bar}
  \bar{\gamma} = \frac{E}{N m}  \ .
\end{align}
At spatial infinity, the injected particles are asymptotically free. Thus, $\bar{\gamma}$ is their mean Lorentz factor for every initial state with the specified $E$ and $N$.

\begin{figure}[htb]
  \centering
    \makebox[\linewidth][c]{%
    \includegraphics[width=0.4925\linewidth]{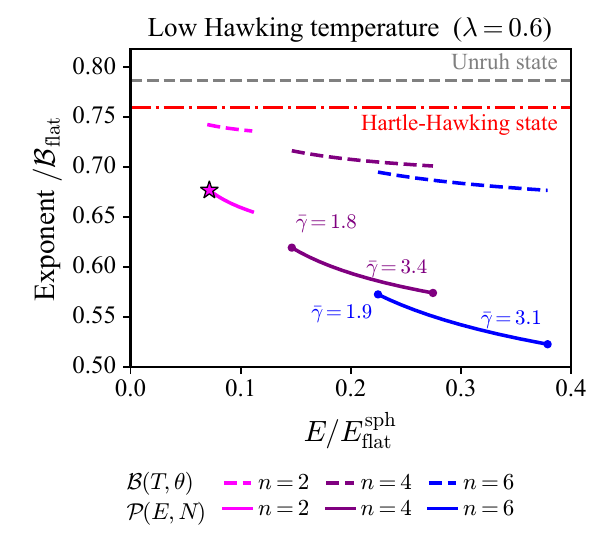}%
    \hspace{0.013\linewidth}%
    \includegraphics[width=0.4925\linewidth]{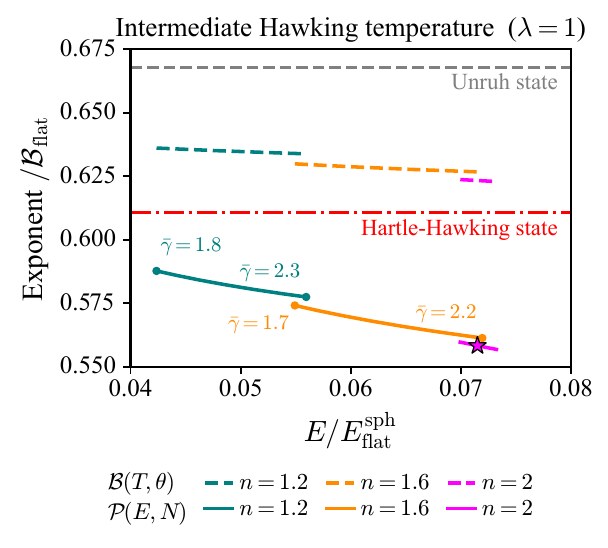}%
  }
  \caption{Leading-order vacuum decay results versus injection energy $E$ in the near-horizon, small-$\theta$ regime. Colored dashed and solid lines show $\mathcal{B}(T,\theta)$ and $\mathcal{P}(E,N)$, respectively, normalized by the flat-spacetime suppression exponent~\eqref{eq:B_Mink_flat}; the energy is normalized by the flat-spacetime sphaleron energy~\eqref{eq:E_sph_flat}. The normalized particle number $n$ and average Lorentz factor $\bar{\gamma}$ are defined in Eqs.~\eqref{eq:N_n_relation} and~\eqref{eq:gamma_bar}, respectively. The panels use different values of the Hawking temperature parameter in Eq.~\eqref{eq:Hawking-temperature}; stars mark the same $E$ and $N$ in both panels. Gray dashed and red dot-dashed lines show the Unruh and Hartle-Hawking state results, respectively~\cite{Shkerin:2021rhy}. The benchmarks are $m=0.06$, $q=0.02$, ${\rm g}=0.1$, and $\kappa=m^2 e^{-50}$, with $\lambda$ varied between panels and nucleation site $x'=-3/\lambda$.}
\label{fig:near_horizon_small_theta_exponent}
\end{figure}

We present the leading suppression exponent in Fig.~\ref{fig:near_horizon_small_theta_exponent}. We normalize the $y$-axis by the flat-spacetime vacuum decay suppression exponent in the same two-dimensional dilaton model~\cite{Shkerin:2021rhy}
\begin{align}
  \label{eq:B_Mink_flat}
  \mathcal{B}_{\rm flat} = \frac{16 \pi}{{\rm g}^2} \left[ \ln \frac{m}{\sqrt{\kappa}} + \gamma_E -1 \right] \ ,
\end{align}
where $\gamma_E \approx 0.5772$ is the Euler-Mascheroni constant. For every curve in Fig.~\ref{fig:near_horizon_small_theta_exponent}, the ratio of the plotted exponent to the flat-spacetime vacuum exponent $\mathcal{B}_{\rm flat}$ is less than unity. For the particle-injection curves, this reduction reflects the combined effects of the black-hole environment and the injected particles. The $x$-axis is normalized by the flat-spacetime sphaleron energy of the same model:
\begin{align}
  \label{eq:E_sph_flat}
  E_{\rm flat}^{\rm sph} = \frac{4m}{{\rm g}^2} \left( \ln \frac{m}{\sqrt{\kappa}} \right)^2 \ ,
\end{align}
which characterizes the height of the energy barrier separating the false vacuum from the true vacuum in the flat-spacetime limit. This quantity is relevant for high-temperature processes where thermal fluctuations can overcome the barrier.

Since the Hawking temperature of the dilaton black hole is proportional to $\lambda$, the left and right panels in Fig.~\ref{fig:near_horizon_small_theta_exponent} represent the low Hawking temperature and intermediate Hawking temperature cases according to the standard of~\cite{Shkerin:2021rhy} \footnote{\label{foot:lambda_HH_1} For the weak-barrier regime, Ref.~\cite{Shkerin:2021rhy} estimates $\lambda_{HH,1}=m\ln(m/\sqrt{\kappa})/[2-q\ln(m/\sqrt{\kappa})]$ as the upper scale at which the Hartle--Hawking core still fits inside the near-horizon region. For our benchmarks, $\lambda_{HH,1}=1$. We use this value to label the intermediate Hawking temperature. For the injected states, we implement the small-core condition~\eqref{eq:small_core_condition} by requiring $b<0.1$.}. The gray dashed and red dot-dashed lines in Fig.~\ref{fig:near_horizon_small_theta_exponent} represent the Unruh and Hartle-Hawking state results \footnote{For the Hartle-Hawking and Unruh results, Ref.~\cite{Shkerin:2021rhy} neglects constants such as $\ln 2-1$. We retain them for consistency with the accuracy of our calculation. The Hartle-Hawking result can also be obtained from Eq.~\eqref{eq:B_near_horizon_result_small_theta} by replacing $T\to 2\pi/\lambda$ and $\theta\to 0$. The Unruh result follows from Eq.~\eqref{eq:B_near_large_theta} with $\theta\to\infty$.}, respectively.
 
For each fixed particle number, the suppression exponent decreases with injection energy. On the other hand, for fixed injection energy, the suppression exponent decreases with particle number. In both panels, the suppression exponent $\mathcal{P}(E,N)$ lies below the Hartle-Hawking state result, which we will discuss in more detail shortly. The star symbol in Fig.~\ref{fig:near_horizon_small_theta_exponent} marks the case where $E$ and $N$ are the same in both panels, allowing a direct comparison of the suppression exponent under different Hawking temperatures. Increasing the Hawking temperature can further reduce the suppression exponent.

\begin{figure}[!htb]
  \centering
    \includegraphics[width=\linewidth]{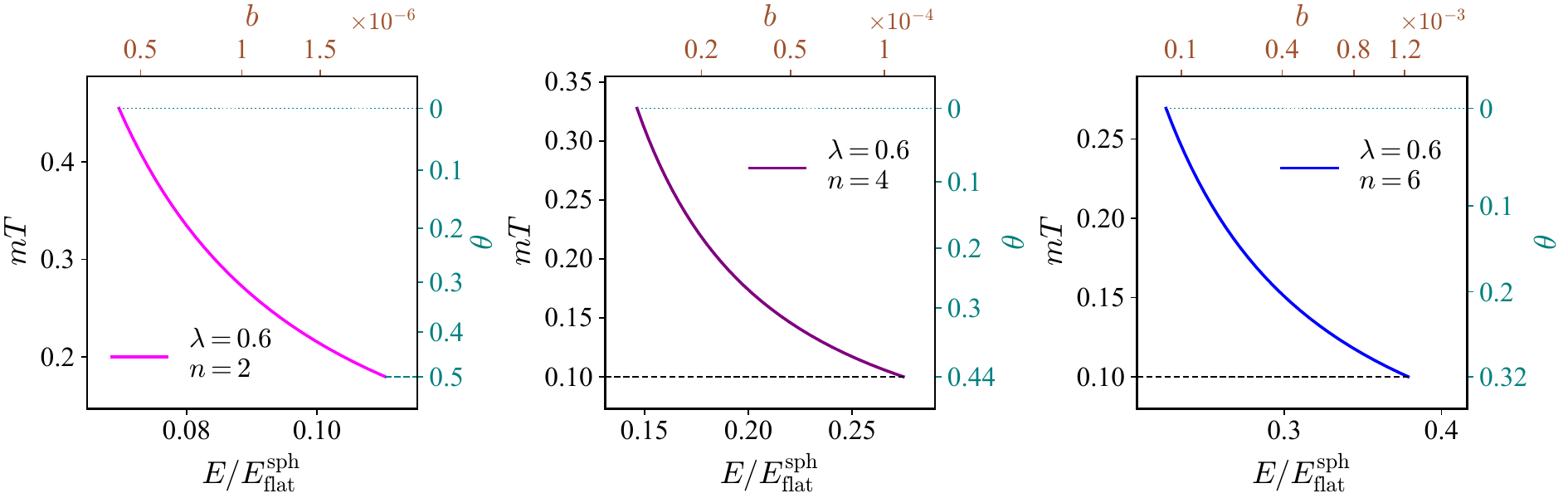}\par
  \smallskip
  \includegraphics[width=\linewidth]{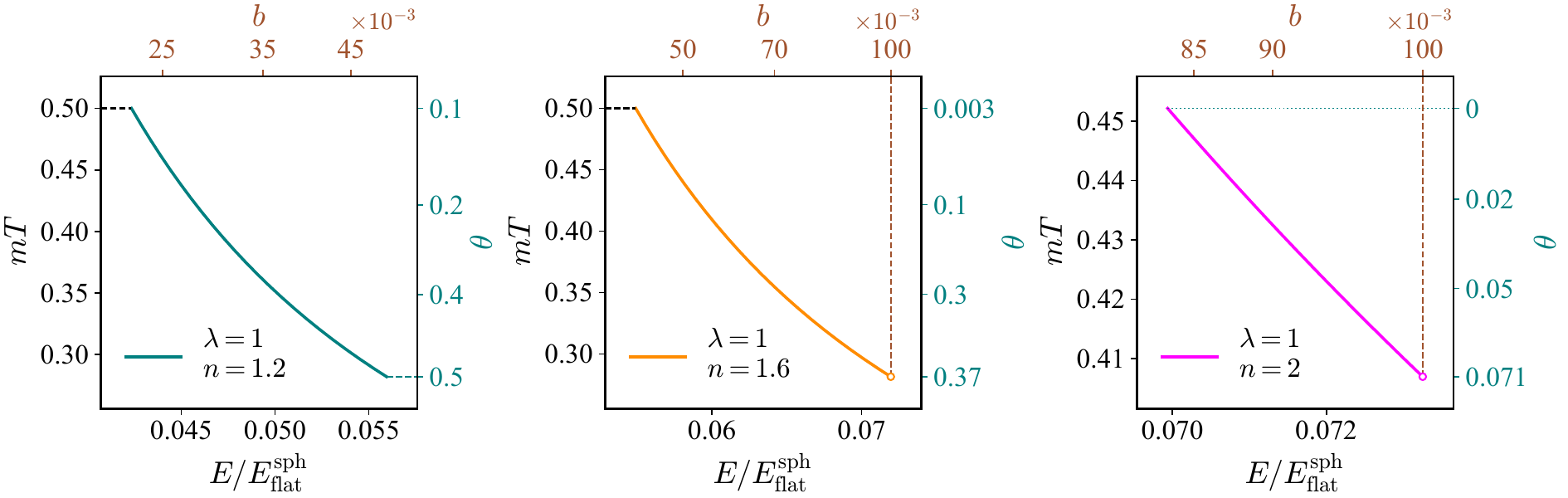}
  \caption{Values of $mT$, $\theta$, and small core parameter $b$ for different normalized particle numbers $n$ as a function of the normalized energy $E/E_{\rm flat}^{\rm sph}$ in the near-horizon, small-$\theta$ regime. Each panel shows the saddle-point parameters and the core parameter corresponding to one of the fixed-$n$ curves in Fig.~\ref{fig:near_horizon_small_theta_exponent}. The top row corresponds to $\lambda = 0.6$, while the bottom row corresponds to $\lambda = 1$. We impose the upper bound $b=0.1$ in both cases. }
\label{fig:near_horizon_small_theta_mT_theta}
\end{figure}

For each normalized particle number $n$, we show only a limited range of injection energies. Outside this range, one or more of the conditions in App.~\ref{sec:approximation_method} may fail, and the results may no longer be reliable. Different constraints determine the endpoints of the energy range for each $n$. To better illustrate this point, we show the values of $mT$, $\theta$, and the small core parameter $b$ for each $n$ in Fig.~\ref{fig:near_horizon_small_theta_mT_theta}. We impose $0\le\theta\le0.5$, $0.1\le mT\le0.5$, and $b<0.1$. The minimum and maximum values of $E/E_{\rm flat}^{\rm sph}$ are linked by dotted or dashed lines to the corresponding axis, indicating the parameter regime being probed. The lower bound on $mT$ is chosen to satisfy the condition $\lambda T\geq 1$, as discussed in App.~\ref{sec:approximation_method}. This keeps the characteristic frequency scale $1/T$ of the injected particles at or below $\lambda$ and bounds the average Lorentz factor $\bar{\gamma}$ for each fixed $n$.

The decrease of $\mathcal{P}(E,N)$ with increasing $E$ at fixed $N$ follows directly from Eq.~\eqref{eq:leading_exponent_P} and the Legendre relations~\eqref{eq:legendre_relation}, which give $\partial\mathcal{P}/\partial E=-T<0$. The corresponding decrease of $mT$ and increase of $\theta$ are illustrated in Fig.~\ref{fig:near_horizon_small_theta_mT_theta}.

For $mT\in[0.1,0.5]$, we have an effective temperature $1/T\in[0.12,0.6]$ (or equivalently, $\lambda'\in[0.75,3.77]$) in the left-moving sector. For each $n$, the corresponding value of $\lambda'$ can be read off from Fig.~\ref{fig:near_horizon_small_theta_mT_theta} via the relation $\lambda'=2\pi/T=2\pi\times0.06/(mT)$. For the left panel of Fig.~\ref{fig:near_horizon_small_theta_exponent}, the effective $\lambda'$ is always larger than the Hawking temperature parameter $\lambda=0.6$ in the right-moving sector, which helps explain why $\mathcal{B}(T,\theta)$, shown by the colored dashed lines, lies below the Hartle--Hawking result.

The small but nonzero value of $\theta$ also plays a role here, and its effect is more evident for $\lambda=1$ in the right panel. From Eq.~\eqref{eq:n_I_def}, we see that the left-moving occupation number exceeds its Hartle--Hawking value only when $(\beta_H-T)\omega>\theta$. Thus, even when $\lambda'>\lambda$, a positive $\theta$ can significantly suppress the occupation of low-frequency modes. For example, for $n=1.6$, the lower middle panel of Fig.~\ref{fig:near_horizon_small_theta_mT_theta} shows that the minimum value of $mT\simeq0.28$ corresponds to $\lambda'\simeq1.35>1$ and $\theta\simeq0.37$. Nevertheless, the corresponding dashed line for $\mathcal{B}(T,\theta)$ still lies above the Hartle--Hawking result. The reduction in the exponent from subtracting $ET+N\theta$ in Eq.~\eqref{eq:leading_exponent_P} more than compensates for this difference, leading to a final suppression exponent $\mathcal{P}(E,N)$ below the Hartle--Hawking result in both panels.

\begin{figure}[htbp]
  \centering
  \includegraphics[width=0.82\linewidth]{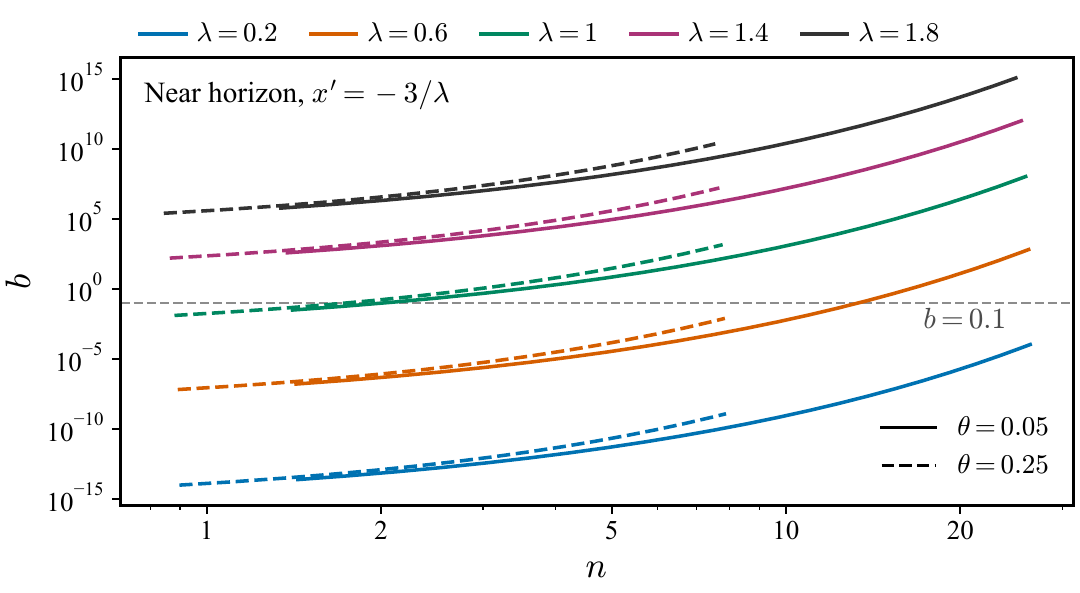}
  \caption{Core parameter $b$ of~\eqref{eq:b_near_horizon_small_theta} as a function of the normalized particle number $n$. Colors denote different values of $\lambda$. Solid and dashed curves correspond to $\theta=0.05$ and $\theta=0.25$, respectively. For each $\lambda$ we set $x'=-3/\lambda$ and vary $mT$ from $0.5$ (small $n$) to $0.1$ (large $n$). The horizontal dashed line marks the numerical small-core cutoff $b=0.1$ used in Figs.~\ref{fig:near_horizon_small_theta_exponent} and~\ref{fig:near_horizon_small_theta_mT_theta}.}
  \label{fig:b_lam_n}
\end{figure}

At high Hawking temperatures, the suppression exponent for thermal activation over the sphaleron barrier can be very small~\cite{Shkerin:2021zbf}. However, in our study, a large $\lambda$ will spoil the small-core approximation~\eqref{eq:small_core_condition}. This small-core parameter also constrains the maximum value of $n$ for fixed $\lambda$. We illustrate this behavior in Fig.~\ref{fig:b_lam_n}, where $b$ can exceed our cutoff of $0.1$ at large $\lambda$ or $n$. This explains why we choose a smaller benchmark value of $n$ for larger values of $\lambda$ in Fig.~\ref{fig:near_horizon_small_theta_exponent}.

At large $\lambda$, one can estimate the probability that fluctuations take the field past the barrier maximum $\varphi_{\rm max}$. The Gaussian estimate reads~\cite{Shkerin:2021zbf,Shkerin:2021rhy,Hu:2026udq}
\begin{align}
  \sigma \sim \exp\left( - \frac{\varphi_{\rm max}^2}{2 \delta \varphi_{\rm th}^2} \right) \ ,
\end{align}
where $\delta\varphi_{\rm th}^2$ is the variance entering the Gaussian estimate. For example, in the Unruh state, Ref.~\cite{Shkerin:2021rhy} estimates it as $\delta\varphi_{\rm th}^2(x)={\rm g}^2\lim_{t\to 0,x\to x'}[G_U(t,x;0,x')-G_F(t,x;0,x')]$, where $G_F$ is the false-vacuum Green function in flat spacetime. We leave the corresponding stochastic estimate for the injected $(E,N)$ particles to future work.

From Fig.~\ref{fig:b_lam_n}, we observe that the normalized injected particle number $n$ decreases as $\theta$ increases at fixed $mT$. The original expression of $n$ before integration over the frequency modes reads
\begin{align}
  \label{eq:n_expression_small_theta}
  n \simeq \int_{m}^{\infty} \frac{d\omega}{\omega} \frac{\mathcal{T}_\omega}{(T\omega+\theta)^2}+ \frac{1}{12} \ln (mT)  + (\theta,mT)\text{-independent\ terms} \ ,
\end{align}
where we have used Eqs.~\eqref{eq:N_near_horizon_small_theta} and~\eqref{eq:G_L1_expression}. Here $\mathcal{T}_\omega$ is the transmission coefficient given in Eq.~\eqref{eq:T_omega_expression}. From this expression, increasing $\theta$ decreases the integral and, consequently, the injected particle number $n$ at fixed $mT$. One could also expect this behavior from the occupation number expression in Eq.~\eqref{eq:n_I_def}. For fixed $\lambda$ and $\theta$, decreasing $mT$ increases the $\omega$ integral in Eq.~\eqref{eq:n_expression_small_theta}; as shown in Fig.~\ref{fig:b_lam_n}, the increase in the integral outweighs the decrease in the logarithmic term, so $n$ grows monotonically as $mT$ decreases.

\paragraph{Case with $\theta \gg 1$: } 

At fixed $T$, fewer particles are injected for $\theta\gg 1$ than for $\theta\ll 1$. To leading order at small separations, the additional left-moving Green function $\Delta G_{L;T,\theta}$~\eqref{eq:DeltaG_left_large_theta} is spacetime-independent. The left-moving contribution is dilute in this regime, so the Green function approaches its Unruh-state form as $\theta$ increases at fixed $T$. This behavior is expected from the left-moving occupation number expression in Eq.~\eqref{eq:n_I_def}.

We therefore choose the non-linear core solution of Eq.~\eqref{eq:liouville_solution} with the Unruh vacuum ansatz~\cite{Shkerin:2021zbf}:
\begin{align}
  \label{eq:near_horizon_large_theta}
  F_R = \frac{C}{\lambda}\left[e^{\lambda (x-x'-t)}-1\right] \ , \ F_L = C (x-x'+t) \ .
\end{align}
This denotes a right-moving thermal sector with temperature $\lambda/(2\pi)$, and a left-moving channel which is effectively empty due to the large $\theta$ suppression. We parametrize $C$ in terms of $b$ as
\begin{align}
  \label{eq:C_definition_near_large_theta}
  C^2 = \frac{\lambda^2}{\kappa\, b} \ .
\end{align}
As in the small-$\theta$ case, in the small-core limit $b\ll 1$, we can expand the non-linear core solution of Eq.~\eqref{eq:liouville_solution} as
\begin{align}
  \varphi_{\rm b, near}^{\theta\gg 1} \simeq \ln \frac{4 m^2 b }{\kappa} - 2 \ln \left[2 \sinh \frac{\lambda (x-x'-t)}{2} m (x-x'+t)  \right] - 2 \lambda x \ .
\end{align}

Matching this core solution to the tail solution~\eqref{eq:phi_b_tail} with Green function given in~\eqref{eq:Green_near_large_theta} determines the constant $b$:
\begin{align}
  \label{eq:b_near_large_theta}
  b_{\rm near}^{\theta\gg 1} = \frac{\kappa}{4 m^2} e^{8 \pi \mathcal{D}_{\rm near}^{\theta\gg 1}\left(T,\theta,\frac{q \lambda}{m}\right)} e^{-2 \lambda x'} \ ,
\end{align}
where $\mathcal{D}_{\rm near}^{\theta\gg 1}$ is given in Eq.~\eqref{eq:D_near_large_theta}. The evaluation of Eq.~\eqref{eq:B_def} for the core solution along the time contour $\mathcal{C}$ gives~\cite{Shkerin:2021zbf}
\begin{align}
  \label{eq:Btthe_near_large}
  \mathcal{B}(T,\theta) = \frac{4\pi}{{\rm g}^2} \left[\ln \frac{4\lambda^2}{\kappa b} -2\lambda x' - 4 \right] \ . 
\end{align}
Substituting the expression for $b_{\rm near}^{\theta\gg 1}$, we obtain
\begin{align}
  \label{eq:B_near_large_theta}
  \mathcal{B}(T,\theta) =\frac{16\pi}{{\rm g}^2} \left[ \ln \sqrt{\frac{\lambda m}{\kappa}} -2\pi \mathcal{D}_{\rm near}^{\theta\gg 1}\left(T,\theta,\frac{q \lambda}{m}\right) + \ln 2 -1 \right] \ .
\end{align}
Differentiating $\mathcal{B}(T,\theta)$ with respect to $T$ and $\theta$ gives the particle energy $E$~\eqref{eq:energy_near_small_theta} and particle number $N$~\eqref{eq:particle_number_near_small_theta}, respectively. Both $E$ and $N$ are exponentially suppressed in the limit $\theta \gg 1$. The final leading order suppression exponent $\mathcal{P}(E,N)$ is given by
\begin{align}
\label{eq:leading_exponent_near_large_theta}
  \mathcal{P}(E,N) & = \frac{16\pi}{{\rm g}^2} \left[ \ln \sqrt{\frac{\lambda m}{\kappa}} + \ln 2 - 1 - \frac{\lambda}{\pi m}\mathcal{H}\left(\frac{q\lambda}{m} \right) \right. \nonumber \\
  & \quad \left. - \frac{1}{4}\mathcal{H}^{(1)}\left(\frac{q\lambda}{m} \right)\left[ 1+ 2(1+\theta) e^{-\theta} \right] + e^{-\theta}(1+\theta) \ln m T - e^{-\theta} \right] \ , 
\end{align}
where the functions of $\mathcal{H}$ and $\mathcal{H}^{(1)}$ are defined in Eqs.~\eqref{eq:Hy_definition} and~\eqref{eq:Hy1_definition}, respectively.

\begin{figure}[htbp]
  \centering
    \makebox[\linewidth][c]{%
    \includegraphics[width=0.4925\linewidth]{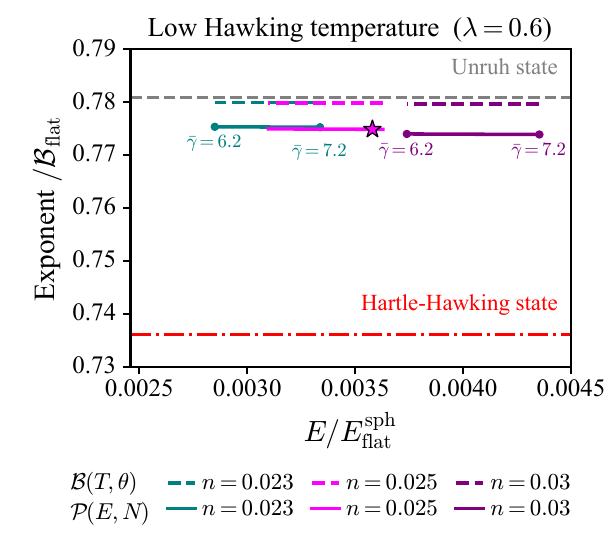}%
    \hspace{0.013\linewidth}%
    \includegraphics[width=0.4925\linewidth]{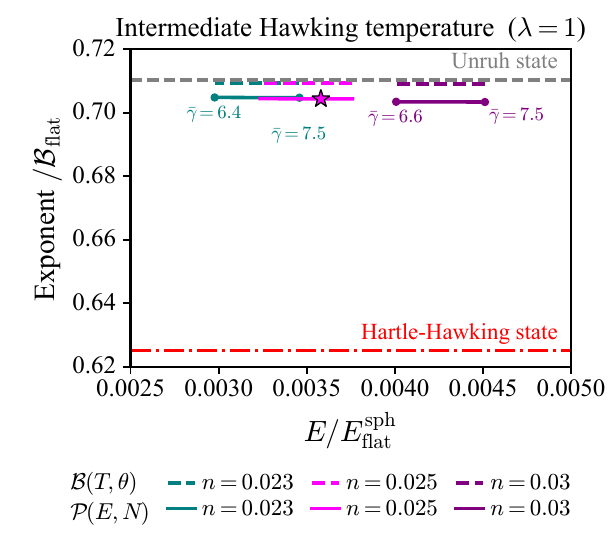}%
  }
  \caption{Leading-order vacuum decay results as a function of the injected energy $E$ in the near-horizon, large-$\theta$ regime. The stars mark the same $E$ and $N$ in both panels. We set $m=0.042$ and $q=0.038$ while keeping $\kappa/m^2$ and ${\rm g}$ at their values in the near-horizon small-$\theta$ case of Fig.~\ref{fig:near_horizon_small_theta_exponent}. We change $m$ and $q$ to better satisfy the parameter constraints in this case. With these choices, $\lambda_{HH,1}=1$ still holds (see footnote~\ref{foot:lambda_HH_1}). The nucleation site is again chosen as $x'=-3/\lambda$.}
\label{fig:near_horizon_large_theta_exponent}
\end{figure}

In this case, Fig.~\ref{fig:near_horizon_large_theta_exponent} shows the leading-order vacuum decay suppression exponent. We observe that both $\mathcal{B}(T,\theta)$ and $\mathcal{P}(E,N)$ are close to, but slightly below, the Unruh-state result in both panels. Within each panel, $\mathcal{P}(E,N)$ varies only slightly with the injected energy and particle number. This weak dependence is evident from Eq.~\eqref{eq:leading_exponent_near_large_theta}, where the terms associated with particle injection are all suppressed by factors of $e^{-\theta}$. Using Eqs.~\eqref{eq:N_n_relation} and~\eqref{eq:particle_number_near_small_theta}, we can further express the difference between the Unruh-state suppression exponent $\mathcal{B}_U$ and Eq.~\eqref{eq:leading_exponent_near_large_theta} as
\begin{align}
  \mathcal{B}_U-\mathcal{P}(E,N)
  = \frac{16\pi}{{\rm g}^2}
  \left[(1+\theta)n+e^{-\theta}\right] \ .
\end{align}
Since $n\propto e^{-\theta}$ at fixed $mT$, the relative reduction in the suppression exponent becomes exponentially small as $\theta$ increases.

\begin{figure}[!htb]
  \centering
    \includegraphics[width=\linewidth]{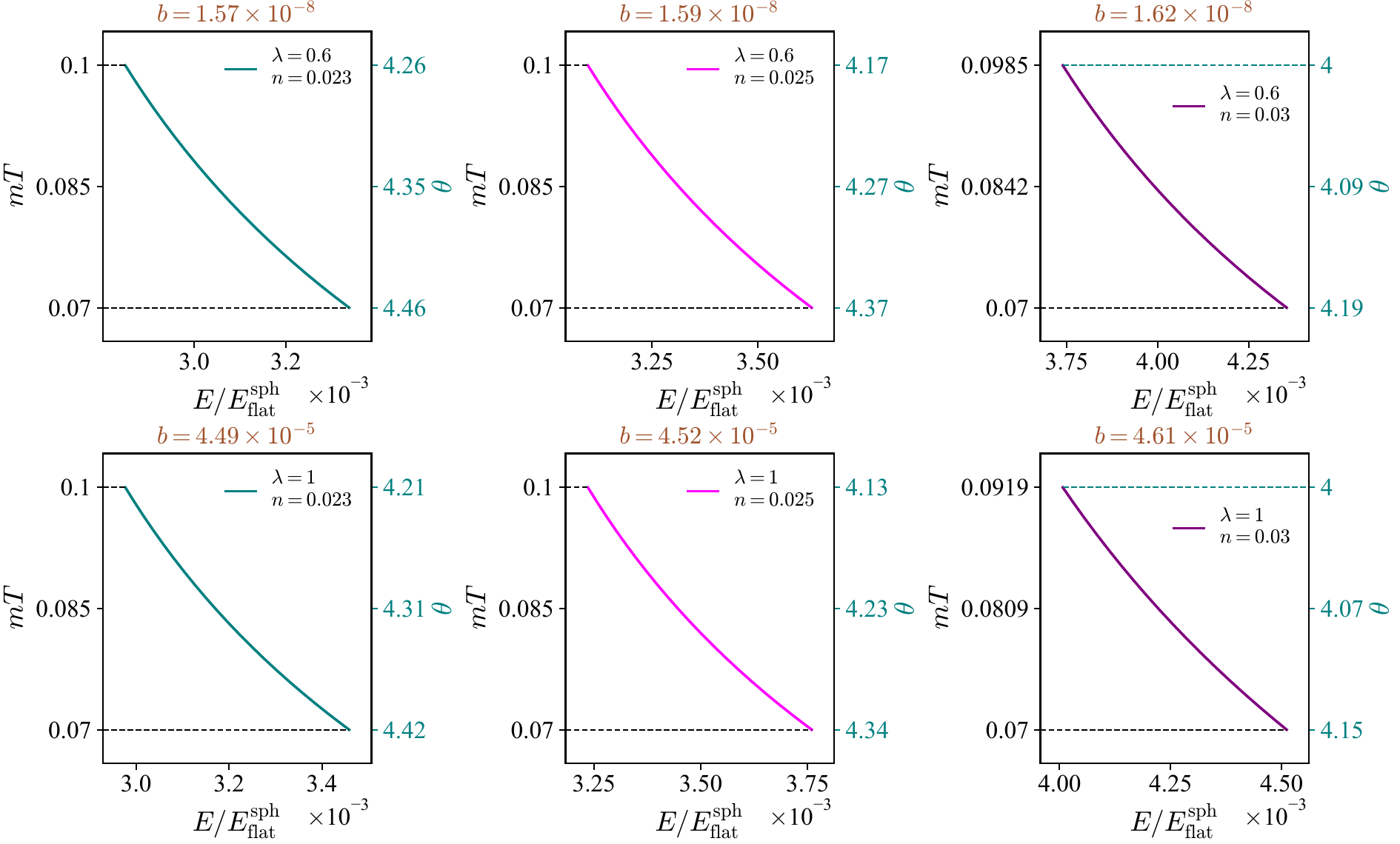}
  \caption{Values of $mT$, $\theta$, and small core parameter $b$ for different normalized particle numbers $n$ as a function of the normalized energy $E/E_{\rm flat}^{\rm sph}$ in the near-horizon, large-$\theta$ regime. For each $\lambda$, we set $x'=-3/\lambda$ and restrict the saddle-point parameters to $0.07\le mT\le0.1$ and $4\le\theta\le5$. For $n=0.03$, the upper endpoint of $mT$ is determined by $\theta=4$.}
\label{fig:near_horizon_large_theta_mT_theta}
\end{figure}

In this case, we take $\theta \in [4,5]$ and $mT \in [0.07,0.1]$ \footnote{This range of $mT$ is different from the small-$\theta$ regime, since decreasing $m$ shifts the range of $mT$ accordingly. Again, the lower bound on $mT$ ensures that $\lambda T \ge 1$ (see App.~\ref{sec:approximation_method})}. We impose a lower bound on $\theta$ to ensure the validity of the large-$\theta$ approximation. We choose the upper bound on $\theta$ to ensure that $N\gtrsim 10$, as estimated from Eq.~\eqref{eq:particle_number_near_small_theta} \footnote{The three fixed-$n$ curves in Fig.~\ref{fig:near_horizon_large_theta_exponent} correspond to approximately $116$, $126$, and $151$ injected particles. The lower bound on $mT$ constrains the allowed range of $E$ more strongly than the upper bound on $\theta$ (see Fig.~\ref{fig:near_horizon_large_theta_mT_theta}).}. In this situation, Fig.~\ref{fig:near_horizon_large_theta_mT_theta} shows $mT$, $\theta$, and the small core parameter $b$ as functions of the normalized energy $E/E_{\rm flat}^{\rm sph}$ for different normalized particle numbers $n$. The range of $mT$ and the lower bound on $\theta$ determine the allowed energies in Fig.~\ref{fig:near_horizon_large_theta_exponent}.

With the help of Eqs.~\eqref{eq:b_near_large_theta},~\eqref{eq:D_near_large_theta} and~\eqref{eq:particle_number_near_small_theta}, the explicit expression of the small core parameter can be written as 
\begin{align}
  \log b_{\rm near}^{\theta\gg 1} & = \log \frac{\kappa}{4 m^2} + \frac{4 \lambda}{\pi m}
\mathcal{H}\left(\frac{q\lambda}{m}\right)
+
\mathcal{H}^{(1)}\left(\frac{q\lambda}{m}\right) + 4 n - 2\lambda x' \ ,
\end{align}
which shows that $b_{\rm near}^{\theta\gg 1}$ depends on the model parameters and the normalized particle number $n$, but not explicitly on the injection energy $E$. This explains why in each panel of Fig.~\ref{fig:near_horizon_large_theta_mT_theta}, we mark a single value of $b_{\rm near}^{\theta\gg 1}$, while in the small-$\theta$ regime, $b$ varies with $E$ (see Fig.~\ref{fig:near_horizon_small_theta_mT_theta}). 

From Eq.~\eqref{eq:particle_number_near_small_theta}, we can express the normalized particle number $n$ as
\begin{align}
  \label{eq:n_large_theta_near_horizon}
  n =  \left[ \frac{1}{2} \mathcal{H}^{(1)}\left(\frac{q\lambda}{m}\right) -\ln (m T) \right] e^{-\theta} \ .
\end{align}
For the chosen model parameters, $\mathcal{H}^{(1)}$ is a constant (see Fig.~\ref{fig:H_comparison}). The maximum value of $n$ is thus determined by the minimum values of $\theta$ and $mT$. Since we constrain $\theta \ge 4$ and $mT \ge 0.07$, the maximum allowed value of $n$ is $0.036$ for $\lambda=0.6$, which is the upper bound for the benchmarks of $n$ in Fig.~\ref{fig:near_horizon_large_theta_exponent}. Again, this behavior differs from that in the small-$\theta$ regime, where the upper bound on $n$ is constrained by the small core parameter $b$, as shown in Fig.~\ref{fig:b_lam_n}. 

In this large $\theta$ regime, the average Lorentz factor defined in Eq.~\eqref{eq:gamma_bar} can be written explicitly as
\begin{align}
  \label{eq:gamma_bar_large_theta}
  \bar{\gamma} = \left( mT  \left[ \frac{1}{2} \mathcal{H}^{(1)}\left(\frac{q\lambda}{m}\right) -\ln (m T) \right]\right)^{-1} \ ,
\end{align}
where we have used Eqs.~\eqref{eq:energy_near_small_theta} and~\eqref{eq:particle_number_near_small_theta}. We see that $\bar{\gamma}$ decreases with $mT$ at fixed model parameters. At fixed $n$, $mT$ decreases with $E$, and $\bar{\gamma}$ thus increases. At the order retained, Eq.~\eqref{eq:gamma_bar_large_theta} has no explicit dependence on $n$. The curves in each panel of Fig.~\ref{fig:near_horizon_large_theta_exponent} therefore reach the same maximum $\bar{\gamma}$ at the common lower bound $mT=0.07$ shown in Fig.~\ref{fig:near_horizon_large_theta_mT_theta}.

\subsection{Tunneling at far infinity}

In this region, the nucleation site satisfies $x'\gg m^{-1}$. Specifically, we choose $x'=10/m$ in the following discussions. In contrast, we set $x'=-3/\lambda$ for the previously considered near-horizon case. We again separate our discussion into the small-$\theta$ and large-$\theta$ regimes.

\paragraph{Case with $\theta \ll 1$: }

We adopt the same ansatz for the nonlinear core as in Eq.~\eqref{eq:nonlinear_core_ansatz_horizon}. In the far infinity region, $\Omega(x)$ approaches unity, and the bounce depends on $x$ and $x'$ only through $x-x'$ at the order retained. We thus have
\begin{align}
  \varphi_{\rm b, far}^{\theta\ll 1} = \ln \frac{2\pi \lambda b}{\kappa T  \left(\cosh \left[ \frac{\lambda(x-x'-t)}{2} +  \frac{\pi(x-x'+t)}{T}\right] - \sqrt{1-b} \cosh \left[ \frac{\pi(x-x'+t)}{T}- \frac{\lambda(x-x'-t)}{2}\right] \right)^2} \ . 
\end{align}
Following the same small-core expansion procedure as in the near-horizon cases, we could expand $\varphi_{\rm b, far}^{\theta\ll 1}$ as
\begin{align}
  \varphi_{\rm b, far}^{\theta\ll 1} \simeq  -2 \ln\left[ 4 \sinh \frac{\lambda }{2}(x-x'-t) \sinh \frac{ \pi }{ T}(x-x'+t)\right] + \ln \frac{8 \lambda \pi b}{\kappa T}  \ .
\end{align}
We then match this core solution to the tail solution~\eqref{eq:phi_b_tail} with the Green function given in Eq.~\eqref{eq:G_right_far_infinity_theta_ll_1}, leading to the expression for $b_{\rm far}^{\theta\ll 1}$ as
\begin{align}
  \label{eq:b_far_infinity_small_theta}
  b_{\rm far}^{\theta\ll 1} = \frac{\kappa T}{8 \lambda \pi} e^{8 \pi \mathcal{D}_{\rm far}^{\theta\ll 1}\left(T,\theta,\frac{q \lambda}{m}\right)} \ , 
\end{align}
where $\mathcal{D}_{\rm far}^{\theta\ll 1}\left(T,\theta,\frac{q \lambda}{m}\right)$ denotes the spacetime-independent part of the Green function~\eqref{eq:G_right_far_infinity_theta_ll_1}. We use a tilde to distinguish the functions entering $\mathcal{D}_{\rm far}^{\theta\ll 1}$ from their near-horizon counterparts in Eq.~\eqref{eq:D_function_near_small_theta}. For small $\theta$, the logarithmic terms have the same form in both regions. The spacetime-independent terms differ because the local particle fluxes differ.

\begin{figure}[htbp]
  \centering
    \makebox[\linewidth][c]{%
    \includegraphics[width=0.4925\linewidth]{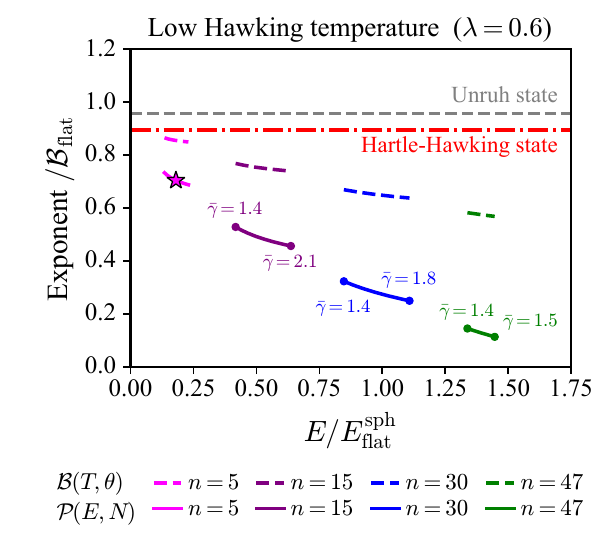}%
    \hspace{0.013\linewidth}%
    \includegraphics[width=0.4925\linewidth]{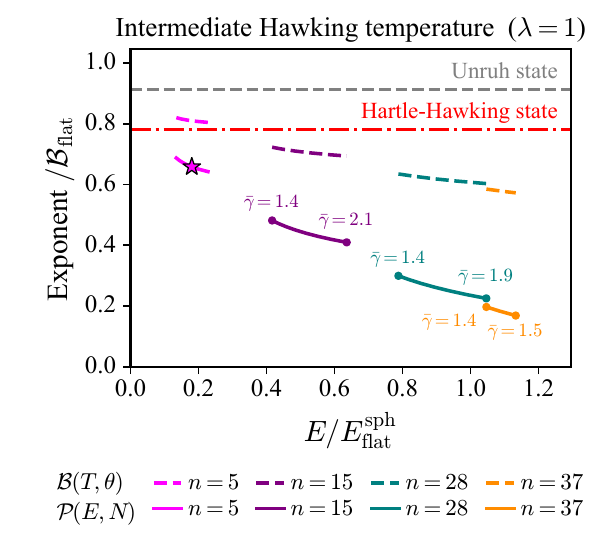}%
  }
  \caption{Leading-order vacuum decay results as a function of the injected energy $E$ in the far region for small $\theta$. The nucleation site is chosen to be $x' = 10/m$, and the other model parameters are the same as in Fig.~\ref{fig:near_horizon_small_theta_exponent}.}
\label{fig:far_infinity_small_theta_exponent}
\end{figure}

Substituting the core solution into the contour integral in Eq.~\eqref{eq:B_def} yields a result similar to that in Eq.~\eqref{eq:B_near_horizon_small_theta_intermediate}, except that one should remove the $-2\lambda x'$ term in the bracket~\cite{Shkerin:2021zbf}. Substituting the expression for $b_{\rm far}^{\theta\ll 1}$ gives
\begin{align}
  \mathcal{B}(T,\theta) = \frac{16\pi}{{\rm g}^2} \left[ \ln \sqrt{\frac{2\pi \lambda}{\kappa T}} -2\pi \mathcal{D}_{\rm far}^{\theta\ll 1}\left(T,\theta,\frac{q \lambda}{m}\right) + \ln 2 -1 \right] \ .
\end{align}
The Legendre transform then gives the leading suppression exponent
\begin{align}
  \mathcal{P}(E,N) = \frac{16\pi}{{\rm g}^2} \left[ \ln \sqrt{\frac{2\pi \lambda}{\kappa T}} -\frac{2}{m T}\widetilde{\mathcal{A}}\left(\frac{\theta}{m T},\frac{q\lambda}{m}\right) - \frac{\lambda}{\pi m }\widetilde{\mathcal{H}}\left(\frac{q\lambda}{m} \right)- \frac{\theta}{12}+  \ln 2 -\frac{1}{2} \right] \ ,
\end{align}
where $\widetilde{\mathcal{A}}$ and $\widetilde{\mathcal{H}}$ are functions defined in Eqs.~\eqref{eq:Atilde_definition} and~\eqref{eq:tildeH_definition}, respectively. We have used the expressions for injected particle energy $E$~\eqref{eq:E_far_theta_ll_1} and particle number $N$~\eqref{eq:N_far_theta_ll_1} to derive this result. This result has the same structure as its near-horizon counterpart in Eq.~\eqref{eq:P_near_horizon_small_theta}, with functions appropriate to the particle fluxes in the far-infinity region.

We present our results for this case in Fig.~\ref{fig:far_infinity_small_theta_exponent}. The suppression exponent $\mathcal{P}(E,N)$ reaches a minimum of about $10\%$ of the Minkowski vacuum suppression exponent for our chosen benchmarks. The smallest exponents in this figure occur at the largest injected multiplicities. The corresponding particles are mildly relativistic on average, with $\bar\gamma\simeq1.4$--$1.5$ on the lowest curve. The minimum suppression exponents in Figs.~\ref{fig:near_horizon_small_theta_exponent} (near horizon) and~\ref{fig:far_infinity_small_theta_exponent} (far region) correspond to different injection energies and particle numbers. To investigate how the nucleation site affects the vacuum decay probability, we compare the suppression exponents in the near-horizon and far regions for the same injection energy $E$ and particle number $N$, keeping all model parameters fixed. For example, for $\lambda=0.6$, $n=6$, and $E/E_{\rm flat}^{\rm sph}=0.25$, we obtain $\mathcal{P}/\mathcal{B}_{\rm flat}\simeq 0.56$ near the horizon and $0.66$ far from the black hole. Thus, for the same injection energy $E$ and particle number $N$ considered here, vacuum decay is less suppressed near the horizon than far from the black hole. 

\begin{figure}[htbp]
  \centering
  \includegraphics[width=0.82\linewidth]{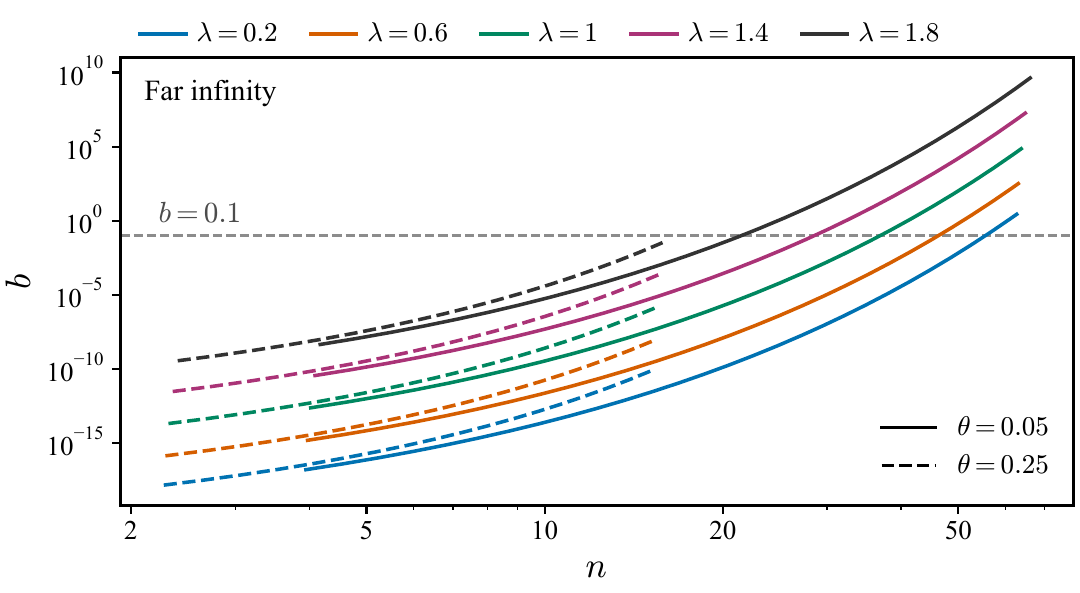}
  \caption{Core parameter $b$ from Eq.~\eqref{eq:b_far_infinity_small_theta} as a function of the normalized particle number $n$. Colors denote different values of $\lambda$. Solid and dashed curves correspond to $\theta=0.05$ and $\theta=0.25$, respectively.}
  \label{fig:b_lam_n_far_infinity}
\end{figure}

The smaller minimum exponent attainable in the far region is partly due to the larger range of injected particle numbers allowed by the small-core approximation. Comparing Figs.~\ref{fig:b_lam_n_far_infinity} and~\ref{fig:b_lam_n}, we see that the upper bound on $n$ is considerably higher in the far region. Two reasons lie behind this behavior: first, the expression for $\ln b_{\rm far}^{\theta\ll 1}$ contains no $-2\lambda x'$ term, allowing for a larger value of $n$ without violating the small-core condition; second, the functions $\widetilde{\mathcal{A}}$ and $\widetilde{\mathcal{H}}$ that enter these expressions differ from their near-horizon counterparts (for example, see $\widetilde{\mathcal{A}}$ in Fig.~\ref{fig:A_Atilde_derivative_z_y}).

We also note that this enhancement is specific to the two-dimensional setup considered here. In four dimensions, the outgoing Hawking flux from an isolated black hole decreases as $r^{-2}$ at large areal radius $r$~\cite{Candelas:1980zt,Mukaida:2017bgd}. This geometric dilution is absent in our two-dimensional model and is expected to weaken the contribution of Hawking radiation to nucleation far from the horizon~\cite{Gorbunov:2017fhq,Hu:2026udq}. However, our setup also contains particles incident from infinity. Their contribution depends on how the incoming state overlaps the nucleation region. At larger radii, fewer particles from the same uniform shell pass through a region of fixed size. We therefore expect these particles to enhance vacuum decay less strongly there. This could be tested by extending the four-dimensional calculation of Ref.~\cite{Gazizov:2026zaf} to include
particle injection.

\paragraph{Case with $\theta \gg 1$: }

For this situation, we adopt the same core solution ansatz~\eqref{eq:near_horizon_large_theta}. Using the parametrization in Eq.~\eqref{eq:C_definition_near_large_theta}, we expand the nonlinear core solution of Eq.~\eqref{eq:liouville_solution} for $b\ll 1$ as
\begin{align}
  \varphi_{\rm b, far}^{\theta\gg 1} = \ln \frac{4 m^2 b_{\rm far}^{\theta\gg 1} }{\kappa} - 2 \ln \left[2 \sinh \frac{\lambda (x-x'-t)}{2} m (x-x'+t)  \right] \ .
\end{align}
Matching this core solution to the tail solution~\eqref{eq:phi_b_tail} with the Green function given in Eq.~\eqref{eq:green_function_far_large_theta} yields
\begin{align}
  b_{\rm far}^{\theta\gg 1} = \frac{\kappa}{4 m^2} e^{8\pi \mathcal{D}_{\rm far}^{\theta\gg 1}\left(T,\theta,\frac{q \lambda}{m}\right)} \ , 
\end{align}
where the expression for $\mathcal{D}_{\rm far}^{\theta\gg 1}\left(T,\theta,\frac{q \lambda}{m}\right)$ is given in Eq.~\eqref{eq:D_far_large_theta}. The result for $\mathcal{B}(T,\theta)$ in this case is similar to that in Eq.~\eqref{eq:Btthe_near_large} except that the factor of $-2\lambda x'$ should be removed. Substituting the expression for the small-core parameter, we obtain
\begin{align}
  \mathcal{B}(T,\theta) = \frac{16\pi}{{\rm g}^2} \left[\ln \sqrt{\frac{\lambda m}{\kappa}} - 2\pi \mathcal{D}_{\rm far}^{\theta\gg 1}\left(T,\theta,\frac{q \lambda}{m}\right) + \ln 2 -1 \right] \ .
\end{align}
In the limit $\theta\to \infty$, this expression returns to the leading-order vacuum decay results of the Unruh state reported in Ref.~\cite{Shkerin:2021rhy}. After the Legendre transformation, our leading-order suppression exponent for the vacuum decay rate has the form
\begin{align}
  \mathcal{P}(E,N)
  & = \frac{16\pi}{{\rm g}^2} \left[ \ln \sqrt{\frac{\lambda m}{\kappa}} + \ln 2 - 1 - \frac{\lambda}{\pi m}\widetilde{\mathcal{H}}\left(\frac{q\lambda}{m} \right) \right.  \nonumber \\
  & \quad \left. - \frac{1}{4}\widetilde{\mathcal{H}}^{(1)}\left(\frac{q\lambda}{m} \right)\left( 1+ 2(1+\theta) e^{-\theta} \right) + e^{-\theta}(1+\theta) \ln m T - e^{-\theta} \right] \ ,
\end{align}
where the function $\widetilde{\mathcal{H}}^{(1)}$ is defined in Eq.~\eqref{eq:tidleH1_definition}. The expressions of energy $E$ and particle number $N$ are given in Eqs.~\eqref{eq:energy_far_large_theta} and~\eqref{eq:particle_number_far_large_theta_N}, respectively.

\begin{figure}[htbp]
  \centering
    \makebox[\linewidth][c]{%
    \includegraphics[width=0.4925\linewidth]{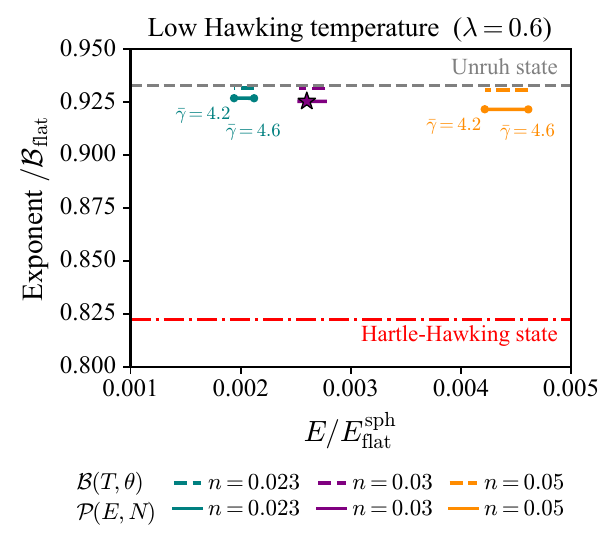}%
    \hspace{0.013\linewidth}%
    \includegraphics[width=0.4925\linewidth]{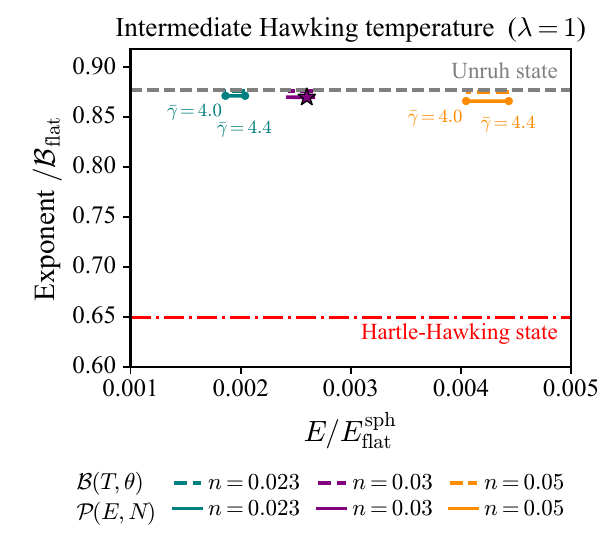}%
  }
  \caption{Leading-order vacuum decay results as a function of the injected energy $E$ in the far region for large $\theta$. We choose $x'=10/m$ and use the same model parameters as in the near-horizon, large-$\theta$ case of Fig.~\ref{fig:near_horizon_large_theta_exponent}. For both panels, we restrict the saddle-point parameters to $0.07\le mT\le 0.08$ and $4\le\theta\le 5$.} 
\label{fig:far_infinity_large_theta_exponent}
\end{figure}

For this scenario, we present the leading-order suppression exponent results in Fig.~\ref{fig:far_infinity_large_theta_exponent}. Since the number of injected particles is small in the limit of $\theta \gg 1$, the results are close to, but slightly below, the Unruh-state results. The largest benchmark value of $n$ in this case is higher than that in the near-horizon case shown in Fig.~\ref{fig:near_horizon_large_theta_exponent}. This behavior can be understood from the expression of $n$ with the help of Eq.~\eqref{eq:particle_number_far_large_theta_N}:
\begin{align}
  n = \left[\frac{1}{2} \widetilde{\mathcal{H}}^{(1)}\left(\frac{q\lambda}{m} \right) - \ln m T  \right] e^{-\theta} \ .
\end{align}
Comparing this expression with Eq.~\eqref{eq:n_large_theta_near_horizon}, we see that $\mathcal{H}^{(1)}$ is replaced by $\widetilde{\mathcal{H}}^{(1)}$. Under the same set of model parameters, $\widetilde{\mathcal{H}}^{(1)}$ is larger than $\mathcal{H}^{(1)}$ (see Fig.~\ref{fig:H_comparison}). Thus, for the same choices of $\theta_{\rm min}=4$ and $(mT)_{\rm min}=0.07$, the upper bound of $n$ is around $0.057$ for $\lambda = 0.6$, which is larger than the corresponding upper bound in the near-horizon case.

This change from $\mathcal{H}^{(1)}$ to $\widetilde{\mathcal{H}}^{(1)}$ can also explain why the average Lorentz factor decreases relative to the near-horizon case. In the far region, $\bar{\gamma}$ reads
\begin{align}
  \bar{\gamma} = \left( mT  \left[ \frac{1}{2} \widetilde{\mathcal{H}}^{(1)}\left(\frac{q\lambda}{m}\right) -\ln (m T) \right]\right)^{-1} \ .
\end{align}
At the same $mT$ and for the same model parameters, $\widetilde{\mathcal{H}}^{(1)}>\mathcal{H}^{(1)}$ implies a smaller $\bar{\gamma}$ in the far region than near the horizon, as seen by comparison with Eq.~\eqref{eq:gamma_bar_large_theta}.

\section{Summary and discussion}
\label{sec:summary}

In this work, we have computed the leading semiclassical suppression exponent for false vacuum decay induced by particle injection outside a two-dimensional dilaton black hole. The initial state includes outgoing Hawking radiation, and we sum over incoming states from spatial infinity with fixed total Killing energy $E$ and particle number $N$. We consider nucleation both near the horizon and far from the black hole.

For a large number of injected particles, we find that the suppression exponent lies below the Hartle--Hawking value in both nucleation regions. Specifically, among the benchmarks considered at low and intermediate Hawking temperatures, the minimum suppression exponent is about $50\%$ of the flat-spacetime vacuum exponent for nucleation near the horizon and about $10\%$ for nucleation far from the black hole. For fewer injected particles, the suppression exponent in both regions is close to, but slightly below, its Unruh-state value.

For a large number of injected particles, the small-core condition~\eqref{eq:small_core_condition} limits the range of particle numbers accessible to our analytic treatment. In a related two-dimensional scalar model with an exponential interaction in flat spacetime, classically allowed induced vacuum decay can occur for sufficiently large initial particle numbers and energies~\cite{Rubakov:1994hz}. It remains to be investigated whether such classically allowed transitions can also occur in our setup. Furthermore, our current analysis is restricted to intermediate and low Hawking temperatures, and it would be interesting to extend the study to high Hawking temperatures. These questions could be addressed in part by using the stochastic picture of thermal jumps to estimate the vacuum decay rates~\cite{Shkerin:2021rhy}, which we leave for future work.

Our current analysis is performed in a two-dimensional model, and it would be interesting to extend this study to four-dimensional black holes. In four dimensions, the dilution of the Hawking radiation flux with distance from the black hole would need to be accounted for. Also, for a spherical incoming shell of injected particles, the angular distribution and radial dependence of the particle flux would play a crucial role in determining the vacuum decay rate. Furthermore, for the phase transition to complete, true-vacuum bubbles must percolate, which depends on their number density and the expansion rate of the universe~\cite{Dai:2019eei}. Once a true-vacuum bubble nucleates, frictional dissipation during its subsequent expansion may also give rise to observable photon and neutrino signals~\cite{Sengupta:2025jah}.

It would then be important to investigate how particle injection would affect the stability of the Higgs vacuum~\cite{Isidori:2001bm,Elias-Miro:2011sqh,Buttazzo:2013uya,Bednyakov:2015sca,Rajantie:2016hkj,Andreassen:2017rzq,Steingasser:2023ugv,Hiller:2024zjp} in a more realistic four-dimensional setting. For a longer-lived source of incoming particles, it would also be important to relax the fixed-background approximation, since absorption and Hawking emission can change the black-hole mass over time~\cite{Kranas:2026kde}. We also assumed that particle injection occurs sufficiently late after gravitational collapse for the outgoing sector to be well approximated by the Unruh state~\cite{Gralla:2026yvj}. It would be interesting to investigate how earlier particle injection affects the vacuum decay probability. Another important question concerns the angular dependence of the nucleating configuration. Recent studies have shown that thermal vacuum decay near a four-dimensional black hole can proceed through configurations that are not spherically symmetric about the black hole center~\cite{Gorbunov:2026wrz}. It would be interesting to investigate how the angular distribution of injected particles affects the preferred nucleation site and the symmetry of the bounce.

\section*{Acknowledgments}

We thank Amartya Sengupta and Dejan Stojkovic for helpful comments on this work.
This work is supported by the National Key Research and Development Program of China (Grants No. 2021YFC2203004 and No. 2021YFA0718304), and the National Natural Science Foundation of China (Grants No. 12422502, No. 12547110, No. 12588101, No. 12235019, and No. 12447101).


\newpage
\appendix

\section{Dilaton black hole model}
\label{app:dilaton_bh}

The action for the dilaton field $\phi$ is given by~\cite{Callan:1992rs}
\begin{align}
  \label{eq:dilaton_action}
  S_{\rm dilaton} = \int \mathrm{d}t \mathrm{d}r \sqrt{-g} e^{-2\phi} \left( R + 4 (\nabla \phi)^2 + 4\lambda^2 \right) \ ,
\end{align}
where $R$ is the Ricci scalar, $\lambda$ is a constant and $g$ is the determinant of the metric. The equations of motion can be obtained by varying the action with respect to the dilaton field and the metric, and are given by
\begin{align}
  R  + 4\lambda^2  + 4   \nabla^2 \phi -  4(\nabla \phi)^2 & = 0 \ , \\
   R_{\mu\nu} + 2 \nabla_\mu \nabla_\nu \phi & = 0 \ . 
\end{align}

We adopt the metric ansatz as
\begin{align}
  ds^2 = -\Omega(r) \mathrm{d}t^2 + \frac{\mathrm{d}r^2}{\Omega(r)} \ .
\end{align}
Assuming that the dilaton field depends only on the radial coordinate, i.e., $\phi = \phi(r)$, the equations of motion reduce to a set of ordinary differential equations for $\Omega(r)$ and $\phi(r)$, with the solution
\begin{align}
  \Omega(r) = 1 - e^{-2 \lambda (r - r_h)} \ , \ \phi(r)=-\lambda r \ ,
\end{align}
where $r_h$ denotes the horizon radius and $\Omega(r_h)=0$. The Ricci scalar is given by
\begin{align}
  R = - \Omega''(r) = 2 \lambda M e^{-2 \lambda r} \ ,
\end{align}
where $M=2\lambda e^{2\lambda r_h}$ is the black hole mass. The Hawking temperature for this dilaton black hole is given in Eq.~\eqref{eq:Hawking-temperature}.

We then introduce the tortoise coordinate $x = \int dr/\Omega(r)$, which we evaluate by choosing the integration constant such that
\begin{align}
  \label{eq:tortoise}
  x = \frac{1}{2\lambda} \ln \left[ e^{2\lambda (r - r_h)} - 1 \right] \ .
\end{align}
As $r\to r_h$, we have $x\to-\infty$, so the horizon is located at $x\to-\infty$. On the other hand, $x \to \infty$ corresponds to spatial infinity. From Eq.~\eqref{eq:tortoise} we can solve for $r$ as
\begin{align}
  r(x) = r_h + \frac{1}{2\lambda} \ln \left( 1 + e^{2\lambda x} \right) \ .
\end{align}

We then use $\Omega(x)$ to denote the metric function in the tortoise coordinate
\begin{align}
  \label{eq:Omega_x}
  \Omega(x) = \Omega(r(x)) = \frac{1}{1+e^{-2\lambda x}} \ ,
\end{align}
which is the metric~\eqref{eq:conformal-metric} in the main text.

\section{Leading order suppression exponent and boundary conditions}

In this appendix, we first use the coherent state representation to derive the leading-order suppression exponent for the vacuum decay rate. We will then discuss the boundary conditions related to the saddle point approximation. 

\subsection{Coherent state representation}

We first present a brief review of the coherent state representation, where a similar discussion can be found in~\cite{Rubakov:1992ec,Shkerin:2021zbf}. 

The matter field operator is expanded as
\begin{align}
  \label{eq:field_operator_expansion}
  \hat{\varphi}(t,x) = {\rm g} \sum_{I=R,L} \int \frac{\mathrm{d}\omega}{\sqrt{4\pi \omega}} \left[ \hat{a}_{I,\omega} f_{I,\omega}(x) e^{-i\omega t} + \hat{a}_{I,\omega}^\dagger f_{I,\omega}^*(x) e^{i\omega t} \right] \ ,
\end{align}
where  ${\rm g}$ is the field coupling constant, and $f_{I,\omega}(x)$ with $I=R,L$ denotes the right- and left-moving mode functions given in Eqs.~\eqref{eq:fR_mode} and~\eqref{eq:fL_mode}. The $\hat{a}_{I,\omega}$ and $\hat{a}_{I,\omega}^\dagger$ are the annihilation and creation operators. The integration over $\omega$ is understood to run from $0$ to $\infty$ for the $R$ channel and from $m$ to $\infty$ for the $L$ channel.

The coherent state $|a\rangle$ is defined as the eigenstate of the annihilation operator, satisfying
\begin{align}
  \hat{a}_{I,\omega} |a\rangle = a_{I,\omega} |a\rangle \ ,
\end{align}
with $a_{I,\omega}$ being the eigenvalue of the annihilation operator. We choose the normalization of the coherent state as
\begin{align}
  |a\rangle = \exp\left[ -\frac{1}{2} \sum_{I=R,L} \int \mathrm{d}\omega |a_{I,\omega}|^2 \right] \exp\left[ \sum_{I=R,L} \int \mathrm{d}\omega a_{I,\omega} \hat{a}^\dagger_{I,\omega} \right] |0\rangle_B \ ,
\end{align}
where $|0\rangle_B$ denotes the Boulware vacuum, $\hat{a}_{I,\omega}|0\rangle_B = 0$. The first exponential factor in the above definition ensures proper normalization of the coherent state. The completeness relation reads
\begin{align}
  \label{eq:coherent_completeness}
  \int_{\mathbb{C}} \mathrm{d} \mu(a) |a\rangle \langle a| = \hat{\rm I} \ ,
\end{align}
where $d \mu(a)$ is the measure over complex variables $a_{I,\omega}$, which in the discrete mode illustration is given by
\begin{align}
  d\mu(a)\equiv \prod_j \frac{\mathrm{d} a_j \mathrm{d} a_j^*}{\pi} \ ,
\end{align}
where $j$ labels all modes corresponding to combinations of $I$ and $\omega$.

Two useful relations for coherent states are
\begin{align}
  \langle \varphi_i,t_i| \hat{a}_{I,\omega} | a \rangle & = \int \mathrm{d}x\ f_{I,\omega}^*(x)\frac{e^{i\omega t_i}}{\sqrt{4\pi }}  \left( \frac{\sqrt{\omega}}{{\rm g}} \varphi_i(x) +  \frac{{\rm g}}{\sqrt{\omega}}  \frac{\delta}{\delta \varphi_i(x)} \right) \langle \varphi_i,t_i| a \rangle \ , \\
  \langle \varphi_i, t_i| \hat{a}_{I,\omega}^\dagger |a\rangle & = \int \mathrm{d}x\ f_{I,\omega}(x)\frac{e^{-i\omega t_i}}{\sqrt{4\pi }}  \left( \frac{\sqrt{\omega}}{{\rm g}} \varphi_i(x) -  \frac{{\rm g}}{\sqrt{\omega}} \frac{\delta}{\delta \varphi_i(x)} \right) \langle \varphi_i, t_i| a\rangle \ ,
\end{align}
where $\langle \varphi_i,t_i| a \rangle$ is the wavefunction for the coherent state in the field basis at time $t_i$, which satisfies the relation
\begin{align}
   \left(\frac{\partial }{\partial a_{I,\omega}^*} + \frac{a_{I,\omega}}{2}\right) \langle \varphi_i, t_i| a\rangle  & = 0 \ .
\end{align}
Solving the above relations together with the coherent-state eigenvalue equation, we obtain
\begin{align}
  \label{eq:coherent_wave}
  \langle \varphi_i,t_i | a\rangle & = C_0 \exp\left( -\frac{1}{2{\rm g}^2} \int \mathrm{d}x \mathrm{d}y\ \varphi_i(x) A(x,y) \varphi_i(y) \right. \nonumber \\
 & \left. + \frac{1}{{\rm g}}  \int \mathrm{d}\omega \mathrm{d}x \sqrt{\frac{\omega}{\pi}}\sum_{I=R,L} a_{I,\omega} f_{I,\omega}(x)\varphi_i(x) e^{-i\omega t_i}  \right. \nonumber \\
 &\left. - \frac{1}{2} \int \mathrm{d}\omega \sum_{I=R,L} |a_{I,\omega}|^2 -\frac{1}{2} \int \mathrm{d}\omega  \sum_{I,J=R,L} B_{IJ} a_{I,\omega} a_{J,\omega}e^{-2i\omega t_i} \right) \ ,
\end{align}
where $C_0$ is a normalization constant, and the definitions for $A(x,y)$ and $B_{IJ}$ are 
\begin{align}
  A(x,y) & \equiv \sum_I \int \frac{\mathrm{d}\omega}{2\pi} \omega f_{I,\omega}(x) f_{I,\omega}^*(y) \ , \\
  2\pi B_{IJ} \delta(\omega - \omega^\prime) & \equiv \int \mathrm{d}x\ f_{I,\omega}(x) f_{J,\omega^\prime}(x)  \ .
  \label{eq:B_IJ_definition}
\end{align}


Before constructing the initial density matrix in the coherent-state representation, we first discuss the free Hamiltonians for the left- and right-moving modes appearing in~\eqref{eq:rho_in_G_single_mode}. According to the matter action~\eqref{eq:matter-action-rewritten}, we can define the free-field Hamiltonian around the false vacuum region as
\begin{align}
  H_0 = \frac{1}{{\rm g}^2} \int \mathrm{d}x\, \left[ \frac{1}{2} (\partial_t \varphi)^2 + \frac{1}{2} (\partial_x \varphi)^2 + \frac{1}{2} U_{\rm eff}(x) \varphi^2 \right] \ .
\end{align}
Substituting the field operator~\eqref{eq:field_operator_expansion} into the above expression and subtracting the constant vacuum energy, we obtain
\begin{align}
  \label{eq:H0_decomposition}
  H_0 & = \int_{0}^{\infty} \mathrm{d}\omega\, \omega\, \hat{a}^\dagger_{R,\omega} \hat{a}_{R,\omega} + \int_{m}^{\infty} \mathrm{d}\omega\, \omega\, \hat{a}^\dagger_{L,\omega} \hat{a}_{L,\omega} \ , \nonumber \\
  & \equiv \hat{H}_{R} + \hat{H}_{L} \ , 
\end{align}
where, in the second line, we define the right and left free Hamiltonians, $\hat{H}_R$ and $\hat{H}_L$. In deriving $H_0$, we have used the relations in Eqs.~\eqref{eq:schrodinger_like},~\eqref{eq:B_IJ_definition} and the following orthonormality conditions for the mode functions
\begin{align}
  \int_{-\infty}^{\infty} f_{I,\omega}(x) f_{J,\omega^\prime}^*(x) \mathrm{d}x = 2\pi \delta(\omega - \omega^\prime) \delta_{IJ}  \ .
\end{align}
The number operator for the left-moving modes $\hat{N}_L$ is thus defined as
\begin{align}
  \label{eq:N_L_definition}
  \hat{N}_L = \int_{m}^{\infty} \mathrm{d}\omega\, \hat{a}^\dagger_{L,\omega} \hat{a}_{L,\omega} \ .
\end{align}

The multimode generalization of the Gaussian part of the initial density matrix~\eqref{eq:rho_in_G_single_mode} can thus be written as
\begin{align}
  \label{eq:rho_in_G}
  \hat{\rho}_{\rm in}^G = \exp\left[-\int_{0}^{\infty} \mathrm{d}\omega\, \beta_H \omega\, \hat{a}^\dagger_{R,\omega} \hat{a}_{R,\omega} - \int_{m}^{\infty} \mathrm{d}\omega\, (T \omega + \theta) \hat{a}^\dagger_{L,\omega} \hat{a}_{L,\omega} \right] \ .
\end{align}
The coherent-state matrix element of the initial density matrix~\eqref{eq:rho_in_single_mode} can be written as
\begin{align}
  \label{eq:multi_mode_R_zeta_matrix_element}
  \langle a | \hat{\rho}_{{\rm in}} |a^\prime\rangle & = \int \frac{\mathrm{d}T}{2\pi i} \int \frac{\mathrm{d}\theta}{2\pi i} e^{T E + \theta N} \langle a | \hat{\rho}_{\rm in}^G |a^\prime\rangle \nonumber \\
  & = \int \frac{\mathrm{d}T}{2\pi i} \int \frac{\mathrm{d}\theta}{2\pi i} e^{T E + \theta N} \exp\left[ \sum_{I=R,L} \int \mathrm{d}\omega\ \left( -\frac{1}{2} |a_{I,\omega}|^2 -\frac{1}{2} |a^\prime_{I,\omega}|^2 + \zeta_I(\omega) a^*_{I,\omega} a^\prime_{I,\omega} \right) \right] \ ,
\end{align}
where we have defined
\begin{align}
  \label{eq:zeta_definitions}
  \zeta_R(\omega)  = e^{-\beta_H \omega} \ , \
  \zeta_L(\omega)  = e^{-T \omega - \theta} \ .
\end{align}

\subsection{Leading order suppression exponent}
\label{sec:leading_exponent}

We now analyze the leading-order exponent contribution to the vacuum decay~\eqref{eq:cross_section}. Using the completeness relation of coherent states~\eqref{eq:coherent_completeness}, we can write the initial density-matrix element as
\begin{align}
  \langle \varphi_{+i},t_i | \hat{\rho}_{\rm in}  |\varphi_{-i},t_i \rangle & = \int \mathrm{d}\mu(a) \mathrm{d}\mu(a^\prime) \langle\varphi_{+i},t_i |a\rangle \langle a | \hat{\rho}_{\rm in} | a'\rangle \langle a'|\varphi_{-i},t_i\rangle \ .
\end{align}
Substituting the coherent-state wavefunctions~\eqref{eq:coherent_wave} and the matrix element~\eqref{eq:multi_mode_R_zeta_matrix_element}, we obtain
\begin{align}
  \langle \varphi_{+i},t_i | \hat{\rho}_{\rm in}  |\varphi_{-i},t_i \rangle & = \int \mathrm{d}\mu(a) \mathrm{d}\mu(a^\prime) \int \frac{\mathrm{d}T}{2\pi i} \frac{\mathrm{d}\theta}{2\pi i } e^{T E + \theta N}  \exp\left( \mathcal{W}_i \right) \ ,
\end{align}
where the expression for the exponent $\mathcal{W}_i$ is
\begin{align}
  \label{eq:W_i_exponent}
  \mathcal{W}_i & = -\frac{1}{2{\rm g}^2} \int \mathrm{d}x \mathrm{d}y\ \left[\varphi_{+i}(x) A(x,y) \varphi_{+i}(y) + \varphi_{-i}(x) A(x,y) \varphi_{-i}(y) \right] \nonumber \\
 &  + \frac{1}{{\rm g}}  \sum_{I=R,L}\int \mathrm{d}\omega  \sqrt{\frac{\omega}{\pi}} \left[ a_{I,\omega}e^{-i\omega t_{+i}} \int \mathrm{d}x\ f_{I,\omega}(x)\varphi_{+i}(x)  + \bar{a}^\prime_{I,\omega}e^{i\omega t_{-i}} \int \mathrm{d}x\ f^*_{I,\omega}(x)\varphi_{-i}(x)  \right]\nonumber \\
 & -\frac{1}{2} \int \mathrm{d}\omega  \sum_{I,J=R,L}\left[ B_{IJ} a_{I,\omega} a_{J,\omega}e^{-2i\omega t_{+i}} + B^*_{IJ} \bar{a}^\prime_{I,\omega} \bar{a}^\prime_{J,\omega}e^{2i\omega t_{-i}} \right] \nonumber \\
 & - \sum_{I=R,L}  \int \mathrm{d}\omega \left[ \bar{a}_{I,\omega} a_{I,\omega} + \bar{a}^\prime_{I,\omega} a^\prime_{I,\omega} - \zeta_I(\omega)\bar{a}_{I,\omega} a^\prime_{I,\omega} \right] \ ,
\end{align}
where we have introduced $\bar{a}_{I,\omega} \ {\rm for} \ a^*_{I,\omega}$. In this way, the $a$ and $\bar{a}$ can be regarded as independent variables in the path integral. In the following analysis, the superscript $*$ still denotes the usual complex conjugate.

Next, we consider the $\langle \varphi_{-i},t_i |\hat{\mathscr{S}}^\dagger \hat{Q}_{\rm true} \hat{\mathscr{S}}|\varphi_{+i},t_i \rangle$ part of~\eqref{eq:cross_section}, which can be written as
\begin{align}
  \langle \varphi_{-i},t_i |\hat{\mathscr{S}}^\dagger \hat{Q}_{\rm true} \hat{\mathscr{S}} | \varphi_{+i},t_i \rangle & = \int \mathcal{D}[\varphi_{+f}]\mathcal{D}[\varphi_{-f}] \int \mathcal{D}[\varphi_\mathcal{C}] e^{iS[\varphi_+]-iS[\varphi_-]} \langle \varphi_{-f},t_f | \hat{Q}_{\rm true} | \varphi_{+f},t_f \rangle \nonumber \\
  & =  \int \mathcal{D}[\varphi_{+f}]\mathcal{D}[\varphi_{-f}] \int \mathcal{D}[\varphi_\mathcal{C}] e^{iS[\varphi_\mathcal{C}]} \langle \varphi_{-f},t_f | \hat{Q}_{\rm true} | \varphi_{+f},t_f \rangle \ ,
\end{align}
where $S[\varphi_\mathcal{C}]$ denotes the matter field action~\eqref{eq:matter-action-rewritten} along the real time contour $\mathcal{C}$, which runs as in Fig.~\ref{fig:contour}.

We take the final-state projector $\hat{Q}_{\rm true}$ to be diagonal in the field basis at $t_f$. We thus identify the final field configurations on the two branches, $\varphi_{+f}=\varphi_{-f}=\varphi_f$, and restrict $\varphi_f$ to the true vacuum region along the positive runaway direction. This restriction selects the decay channel and must be retained when constructing the saddle-point solution. The right panel of Fig.~\ref{fig:contour} illustrates this situation with a specific example. Varying the exponent with respect to $\varphi_f(x)$ then gives $\dot\varphi_+(t_f,x)=\dot\varphi_-(t_f,x)$. Combining these results, we can write the inclusive decay probability as
\begin{align}
  \label{eq:sigma_EN_measure}
  \sigma(E,N) & = \int \mathcal{D}[\varphi_{+i}]\mathcal{D}[\varphi_{-i}] \mathcal{D}[\varphi_\mathcal{C}] \int_{\rm runaway}\mathcal D[\varphi_f]\ \mathrm{d}\mu(a) \mathrm{d}\mu(a^\prime)\nonumber \\
  & \quad \times \int \frac{\mathrm{d}T}{2\pi i} \int \frac{\mathrm{d}\theta}{2\pi i} \exp\left[-\mathcal I[\Psi,T,\theta;E,N]\right] \ ,
\end{align}
where $\mathcal I$ is the exponent defined in Eq.~\eqref{eq:leading_order_exponent_I}.

\subsection{Saddle-point analysis and boundary conditions}
\label{sec:boundary}

As mentioned in the main text~\eqref{eq:saddle_point_condition}, the variation of the suppression exponent $\mathcal{I}$ with respect to the initial fields $\varphi_{\pm i}$, the coherent state variables $a_{I,\omega}$, $a_{I,\omega}'$, $\bar{a}_{I,\omega}$, and $\bar{a}_{I,\omega}'$, and the auxiliary variables $T$ and $\theta$ gives the boundary conditions for the bounce modes at the initial time~\eqref{eq:boundary_conditions_explicit}.

We first illustrate the derivation of these relations with a specific example. 
\begin{align}
  \label{eq:variation_of_P}
  \frac{\delta \mathcal{I}}{\delta \varphi_{+i}} =  \frac{i}{{\rm g}^2} \dot{\varphi}_{+i}(x) + \frac{1}{{\rm g}^2} \int \mathrm{d}y A(x,y) \varphi_{+i}(y) - \frac{1}{{\rm g}} \sum_{I= R,L} \int \mathrm{d}\omega \sqrt{\frac{\omega}{\pi}} a_{I,\omega}  f_{I,\omega}(x) e^{-i\omega t_i} \ ,
\end{align}
where $\varphi_{+i}$ denotes the initial field configuration on the upper branch at $t_i$, and we have used Eqs.~\eqref{eq:leading_order_exponent_I},~\eqref{eq:W_i_exponent} and the variation of action 
\begin{align}
  \delta S = {\rm bulk\ EOMs}\ + \frac{1}{{\rm g}^2} \left[\int \mathrm{d}x\ \dot{\varphi} \delta \varphi \right]_{t_i}^{t_f} \ .
\end{align}
We then set the right-hand side of Eq.~\eqref{eq:variation_of_P} to zero and substitute in the classical linear field solution~\eqref{eq:linear_region_field_configuration}, which yields
\begin{align}
  \label{eq:F_plus_initial_relation}
  F_{+, I, \omega} = a_{I,\omega} \ .
\end{align}

Following the same strategy, the variation of $\mathcal{I}$ with respect to $\varphi_{-i}$ gives
\begin{align}
  \label{eq:G_minus_initial_relation}
  G_{-, I, \omega} = \bar{a}^\prime_{I,\omega} \ .
\end{align}
Performing the variation of $\mathcal{I}$ with respect to $a_{I,\omega}$, $\bar{a}_{I,\omega}'$, $\bar{a}_{I,\omega}$, and $a_{I,\omega}'$ gives the following relations in order
\begin{align}
  G_{+, I, \omega} & = \bar{a}_{I,\omega} \ , \\
    F_{-, I, \omega} & = a^\prime_{I,\omega} \ , \\
  a_{I,\omega} & = \zeta_I(\omega) a^\prime_{I,\omega} \ , \\
  \bar{a}^\prime_{I,\omega} & = \zeta_I(\omega) \bar{a}_{I,\omega} \ ,
\end{align}
where $\zeta_I(\omega)$ is defined in Eq.~\eqref{eq:zeta_definitions}. Combining the above relations, we find that
\begin{align}
  F_{+,I,\omega} = \zeta_I(\omega) F_{-,I,\omega} \ , \ G_{-,I,\omega} = \zeta_I(\omega) G_{+,I,\omega} \ ,
\end{align}
which, in explicit form, matches Eq.~\eqref{eq:boundary_conditions_explicit}. 

The variation with respect to $T$ has the form
\begin{align}
  \frac{\partial \mathcal{I}}{\partial T} & = -E + \int \mathrm{d}\omega\ \omega \frac{n_L(\omega)}{1+n_L(\omega)} \bar{a}_{L,\omega} a^\prime_{L,\omega} \nonumber \\
   & = - E + \int \mathrm{d}\omega\ \omega  F_{+,L,\omega}  G_{+,L,\omega} \ , 
\end{align}
where $n_L(\omega)$ is given in Eq.~\eqref{eq:n_I_def}.
Similarly, the variation with respect to $\theta$ gives
\begin{align}
  \label{eq:partial_P_theta}
  \frac{\partial \mathcal{I}}{\partial \theta} & = -N + \int \mathrm{d}\omega\ \frac{n_L(\omega)}{1+n_L(\omega)}  \bar{a}_{L,\omega} a^\prime_{L,\omega} \nonumber \\ 
  & =  - N + \int \mathrm{d}\omega\ F_{+,L,\omega}  G_{+,L,\omega}  \ .
\end{align}
Setting them to zero gives the expressions for $E$ and $N$ in Eqs.~\eqref{eq:E_N_relations} and~\eqref{eq:N_relation}. In the above derivation, the second quantity on the right-hand side of the equality represents the variation of $\mathcal{B}(T,\theta)$~\eqref{eq:B_def} with respect to $T$ and $\theta$, respectively. Therefore, the above saddle point conditions consistently and rigorously lead to the Legendre transformation connecting $\mathcal{P}(E,N)$ and $\mathcal{B}(T,\theta)$, as specified in Eq.~\eqref{eq:legendre_relation}.

With these relations, the complicated expression of $\mathcal{W}_i$~\eqref{eq:W_i_exponent} can be simplified significantly:
\begin{align}
  \label{eq:W_i_simplified}
  \mathcal{W}_i = \frac{i}{2 {\rm g}^2} \int \mathrm{d}x\ \left[ \varphi_{+i}(x) \dot{\varphi}_{+i}(x) - \varphi_{-i}(x) \dot{\varphi}_{-i}(x) \right] \ .
\end{align}

We can organize the action along the time contour $\mathcal{C}$ as~\cite{Shkerin:2021zbf}
\begin{align}
  S_{\mathcal{C}}[\varphi_b] =\frac{1}{{\rm g}^2} \int \mathrm{d}x\, \int_{\mathcal{C}} \mathrm{d}t\, \Omega(x) \left( \frac{1}{2} \varphi_b V_{\rm int}'(\varphi_b) - V_{\rm int}(\varphi_b) \right) + \frac{1}{2{\rm g}^2}\left[ Q_-(t_{-i}) - Q_+(t_{+i}) \right] \ ,
\end{align}
where
\begin{align}
  Q_\pm(t) = \int \mathrm{d}x\ \varphi_\pm(t,x) \dot{\varphi}_\pm (t,x) \ .
\end{align}
We then observe that $\mathcal{W}_i$ exactly cancels the boundary terms in $iS_{\mathcal{C}}[\varphi_b]$, leading to the final result presented in Eq.~\eqref{eq:B_def}.

\section{Results of the Green function, injected particle energy and particle number}
\label{sec:green_function}

In this appendix, we summarize the results of the Green function, injected left-moving particle energy, and particle number. These results are of crucial importance for obtaining the leading-order suppression exponent $\mathcal{P}(E,N)$ presented in the main text. We note that these results rely on certain approximations, and the expressions for the Green function are valid only for closely separated spacetime points. We postpone the systematic discussion of the approximation methods and the detailed derivation of these results to App.~\ref{sec:approximation_method}.

Our goal is to obtain analytic expressions for $\Delta G_{L; T,\theta}$. As discussed in App.~\ref{sec:approximation_method}, we expand the integrals for $mT\ll 1$ in the two regimes $\theta \ll 1$ or $\theta \gg 1$. Therefore, we will present the final results for different regions under different limits of $\theta$ case by case. 

\subsection{Analytic results in the near-horizon region}

For the convenience of later analysis, we first review the Unruh Green function reported in~\cite{Shkerin:2021rhy}. In the near-horizon region, it is given by
\begin{align}
  \label{eq:Unruh_Green_close_left}
\left.G_U^{\mathrm{close}}\right|_{\mathrm{near}}
&= -\frac{1}{4\pi}
\ln\left[
2\sinh\left(\frac{\lambda}{2}(x-x'-t)\right)
m(x-x'+t)+i\epsilon
\right]
-\frac{\lambda(x+x')}{4\pi}
\nonumber\\
&\quad
+\frac{\lambda}{2\pi^2m}
\mathcal{H}\left(\frac{q\lambda}{m}\right)
+\frac{1}{8\pi}
\mathcal{H}^{(1)}\left(\frac{q\lambda}{m}\right) \ , 
\end{align}
where
\begin{align}
  \label{eq:Hy_definition}
\mathcal{H}(y)
&= -\frac{1}{y^2}
-\frac{(1+y^2)^2\operatorname{arctg}y}
{y^3(y^2-1)}
+\frac{\pi y}{y^2-1},
\\
\mathcal{H}^{(1)}(y)
&= \frac{1}{y^2}
-\frac{(1+y^2)^2\ln[1+y^2]}{y^4}
+2(\ln 2-\gamma_E) \ .
\label{eq:Hy1_definition}
\end{align}

Now we present our results for the additional left-moving contribution to the Green function $\Delta G_{L; T,\theta}$ in the near-horizon region. The results below are valid in the regime of small $\theta$ and $m T$, and under the condition of close separation between the spacetime points as specified in Eq.~\eqref{eq:close_separation_condition}.

\paragraph{Case with $\theta \ll 1$: }

\begin{align}
  \label{eq:DeltaG_left_explicit}
  \Delta G_{L; T,\theta}\big|_{\rm near}^{\theta\ll 1} & = \frac{1}{2\pi m T} \mathcal{A}\left(\frac{\theta}{m T}, \frac{q \lambda}{m} \right) + \frac{1}{2\pi}\left(-\frac{1}{2} + \frac{\theta}{12} \right) \left[-\ln (m T) + \frac{1}{2} \mathcal{H}^{(1)}\left( \frac{q \lambda}{m}\right) \right] \nonumber  \\
  &\quad -\frac{1}{4\pi}\ln \frac{2\sinh\left(\pi (x-x'+t)/T\right)}{(x-x'+t)/T} -\frac{1}{2\pi}\theta \zeta'(-1) \nonumber \\
  &\quad + \mathcal{O}\left[ mT, \frac{(x-x'+t)^2}{T^2}(\theta+\theta\ln|\theta|+m T),\theta^2\right] \ ,
\end{align}
 where the third line represents the higher-order corrections that are neglected in our approximation. Even though we assume $\theta \ll 1$, as the leading suppression exponent~\eqref{eq:leading_exponent_P} contains the $N \theta$ term, it is necessary to keep the linear $\theta$-dependent terms in the Green function. The function $\mathcal{A}(z,y)$ is defined as 
\begin{align}
  \label{eq:A_function}
  \mathcal{A}(z,y) &= \frac{2}{y^2} + \frac{P(z,y)}{2y^2}\ln (1+y^2) + \frac{Q(z,y)}{y} \arctan(y) \nonumber \\
  & \quad + \frac{R(z,y)}{2} \ln[2(1+z)] + [S(z,y)-R(z,y) z] J(z) \ ,
\end{align}
where
\begin{align}
  P(z,y) & =-\frac{4z(1+y^2)^2}{(y^2-1)^2+4y^2z^2} \\
  Q(z,y) & =\frac{2(1+y^2)^2(y^2-1)}{y^2(y^2-1)^2+4y^4 z^2} \\
  R(z,y) & =\frac{16z(1-z^2)}{(y^2-1)^2+4y^2z^2} \\
  S(z,y) & =2-\frac{2}{y^2}-Q(z,y) \ , 
\end{align}
and
\begin{align}
  \label{eq:J_function}
  J(z)= \begin{cases}
    \frac{\arccos(z)}{2\sqrt{1-z^2}}, & 0\le z<1 \\
    \frac{1}{2}, & z =1 \\
    \frac{\ln(z+\sqrt{z^2-1})}{2\sqrt{z^2-1}}, & z>1
  \end{cases} \ \ .
\end{align}
In the limit $z \to 0$, $\mathcal{A}(z,y)$ reduces to
\begin{align}
  \mathcal{A}(0,y) = -2 \mathcal{H}(y) + \frac{2\pi}{y+1} \ .
\end{align}
Figure~\ref{fig:A_Atilde_derivative_z_y} shows $\mathcal{A}(z,y)$ and its derivative with respect to $z$ for selected values of $y$.

According to Eq.~\eqref{eq:Green_function_decomposition}, the final Green function is obtained by adding the Unruh Green function and $\Delta G_{L; T,\theta}$, leading to
\begin{align}
 \label{eq:green_function_left_small_theta}
  G(t,x;0,x')\big|_{\rm near}^{\theta\ll 1} & \simeq -\frac{1}{4\pi}\ln\left[ 4 \sinh\left( \frac{\pi}{T}(x-x'+t)\right) \sinh\left( \frac{\lambda}{2}(x-x'-t)\right) +i \epsilon \right] \nonumber\\
  & \quad -\frac{\lambda(x+x')}{4\pi} + \mathcal{D}_{\rm near}^{\theta\ll 1}\left(T,\theta,\frac{q \lambda}{m}\right)  \ ,
\end{align}
where the spacetime-independent contribution is captured by the function $\mathcal{D}_{\rm near}^{\theta\ll 1}$:
\begin{align}
  \label{eq:D_function_near_small_theta}
  \mathcal{D}_{\rm near}^{\theta\ll 1}\left(T,\theta,\frac{q \lambda}{m}\right) &= \frac{\lambda}{2\pi^2m}
\mathcal{H}\left(\frac{q\lambda}{m}\right) +\frac{1}{2\pi m T} \mathcal{A}\left(\frac{\theta}{m T}, \frac{q \lambda}{m} \right) \nonumber \\
&  + \frac{\theta}{48 \pi}  \mathcal{H}^{(1)}\left(\frac{q \lambda}{m}\right) -\frac{\theta}{24 \pi}\ln (m T)  - \frac{1}{2\pi} \theta \zeta'(-1)  \ .
\end{align}
One can explicitly verify that~\eqref{eq:green_function_left_small_theta} reduces to the black hole in a thermal environment in the limit $\theta \to 0$ and $T \to 2\pi/\lambda'$~\cite{Hu:2026udq}. The Hartle-Hawking state result~\cite{Shkerin:2021rhy} can be recovered in this limit as well under the special case of $\lambda' = \lambda$. We have omitted the higher-order corrections, as indicated in the third line of Eq.~\eqref{eq:DeltaG_left_explicit}.

The final results for injected particle energy $E$ and particle number $N$ read 
\begin{align}
  \label{eq:E_near_horizon_small_theta}
  E& = \frac{16\pi m}{{\rm g}^2} \left[ -\frac{1}{2mT} + \frac{1}{m^2 T^2} \left( z\frac{\partial \mathcal{A}\left(z,\frac{q\lambda}{m}\right)}{\partial z}\bigg\vert_{z=\frac{\theta}{m T}}  + \mathcal{A}\left(\frac{\theta}{m T}, \frac{q \lambda}{m} \right) \right) + \frac{\theta}{12m T} \right] \ , \\
  N & = \frac{16\pi}{{\rm g}^2} \left[  -\frac{1}{ m^2 T^2} \frac{\partial \mathcal{A}\left(z,\frac{q\lambda}{m}\right)}{\partial z}\bigg\vert_{z=\frac{\theta}{m T}} -  \frac{1}{24} \mathcal{H}^{(1)}\left(\frac{q\lambda}{m} \right)  + \zeta'(-1) + \frac{1}{12} \ln (mT) \right] \ .
  \label{eq:N_near_horizon_small_theta}
\end{align}
These expressions can be obtained from the relations~\eqref{eq:legendre_relation}, with $\mathcal{B}(T,\theta)$ given in Eq.~\eqref{eq:B_near_horizon_result_small_theta}.

\paragraph{Case with $\theta \gg 1$: }

\begin{align}
  \label{eq:DeltaG_left_large_theta}
  \Delta G_{L; T,\theta}\big|_{\rm near}^{\theta\gg 1} = \frac{e^{-\theta}}{4\pi} \left[ -2\ln(mT)+ \mathcal{H}^{(1)}\left(\frac{q\lambda}{m}\right) \right] + \mathcal{O}\left[ mT, \left(\frac{x-x'+t}{T}\right)^2, e^{-2\theta} \right] \ .
\end{align}
In our approximation, the leading-order result of $\Delta G_{L; T,\theta}$ is independent of the spacetime coordinates. Therefore, only the spacetime-independent part of the original Unruh Green function~\eqref{eq:Unruh_Green_close_left} is modified. In the limit of $\theta\to \infty$, $\Delta G_{L; T,\theta}$ vanishes exponentially. The Green function thus reads
\begin{align}
  \label{eq:Green_near_large_theta}
  G(t,x;0,x')\big|_{\rm near}^{\theta\gg 1} &\simeq  -\frac{1}{4\pi}
\ln\left[
2\sinh\left(\frac{\lambda}{2}(x-x'-t)\right)
m(x-x'+t)+i\epsilon
\right]
-\frac{\lambda(x+x')}{4\pi}
\nonumber\\
&\quad
+\mathcal{D}_{\rm near}^{\theta\gg 1}\left(T,\theta,\frac{q \lambda}{m}\right)  \ .
\end{align}
where
\begin{align}
  \label{eq:D_near_large_theta}
   \mathcal{D}_{\rm near}^{\theta\gg 1}\left(T,\theta,\frac{q \lambda}{m}\right) = \frac{\lambda}{2\pi^2m}
\mathcal{H}\left(\frac{q\lambda}{m}\right)
+\frac{1}{8\pi}
\mathcal{H}^{(1)}\left(\frac{q\lambda}{m}\right)\left(1 + 2 e^{-\theta} \right) - \frac{e^{-\theta}}{2\pi}  \ln[m T] \ .
\end{align}

The expressions for the particle energy $E$ and particle number $N$ in this case read
\begin{align}
  \label{eq:energy_near_small_theta}
  E & = \frac{16\pi m}{{\rm g}^2} \frac{e^{-\theta}}{m T} \ , \\
  N & = \frac{16\pi}{{\rm g}^2} \left[ \frac{1}{2} \mathcal{H}^{(1)}\left(\frac{q\lambda}{m}\right) -\ln (m T) \right] e^{-\theta} \ .
  \label{eq:particle_number_near_small_theta}
\end{align}

\subsection{Analytic results in the far region}

We limit our discussion to the case where $x+x' \gg m^{-1}$, so that $\Delta G_{L; T,\theta}$ can be approximated by its far-region expression~\eqref{eq:DeltaG_far_region}. Under the same limit, the Unruh Green function reads~\cite{Shkerin:2021rhy}
\begin{align}
 \left. G_U^{\mathrm{close}}\right|_{\mathrm{far}} & = -\frac{1}{4\pi} \ln \left[2\sinh \left(\frac{\lambda}{2} (x-x'-t)\right)m (x-x'+t)  + i\epsilon \right] \nonumber \\
  &\quad + \frac{\lambda}{2\pi^2 m} \widetilde{\mathcal{H}}\left(\frac{q\lambda}{m} \right) + \frac{1}{8\pi} \widetilde{\mathcal{H}}^{(1)}\left(\frac{q\lambda}{m} \right) \ , 
\end{align}
where
\begin{align}
  \label{eq:tildeH_definition}
  \widetilde{\mathcal{H}}(y) &= -\frac{1}{y^2} + \frac{(1+y^2) \arctan y}{y^3} \ , \\
  \widetilde{\mathcal{H}}^{(1)}(y) & = \frac{1}{y^2} + \frac{(y^4-1)\ln (1+y^2)}{y^4} + 2 (\ln 2 -\gamma_E) \ .
  \label{eq:tidleH1_definition}
\end{align}

\paragraph{Case with $\theta \ll 1$: }

\begin{figure}[!htb]
  \centering
    \includegraphics[width=0.49\linewidth]{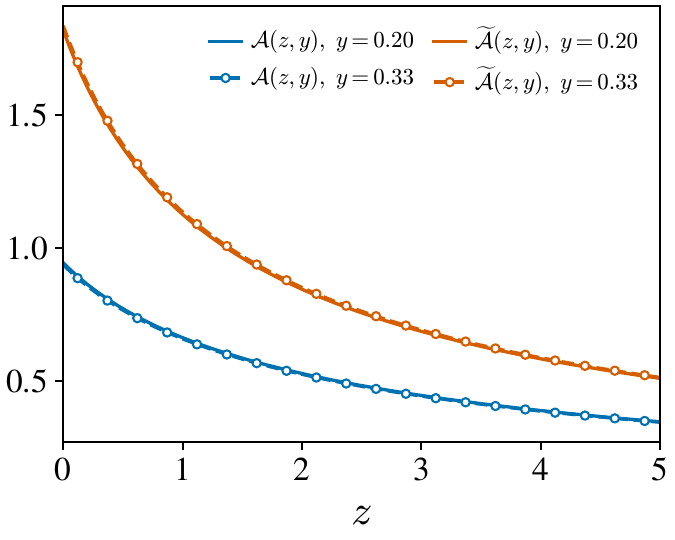}
    \includegraphics[width=0.49\linewidth]{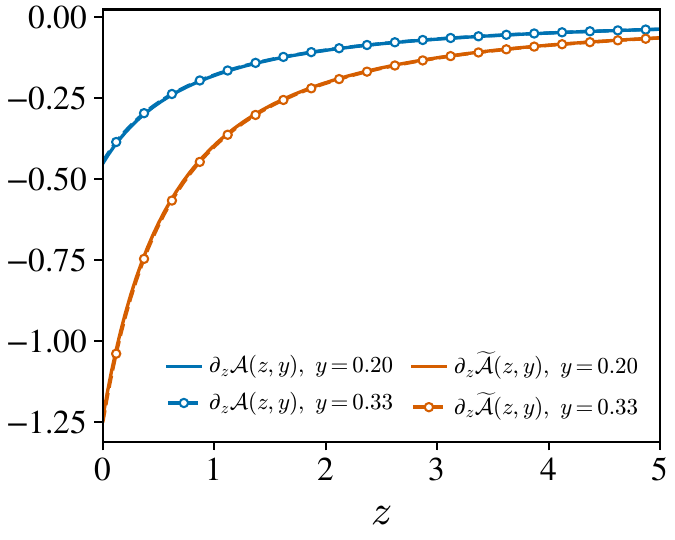}
  \caption{Left: $\mathcal{A}(z,y)$ and $\widetilde{\mathcal{A}}(z,y)$ as functions of the variable $z$ for given values of $y$. Right: Typical dependence of the derivative $\partial \mathcal{A}(z,y)/\partial z$ and $\partial \widetilde{\mathcal{A}}(z,y)/\partial z$ on the variable $z$ for given values of $y$. For the parameters $m=0.06$ and $q=0.02$ chosen for the small-$\theta$ regime in the main text, $y=0.2$ and $y=0.33$ correspond to $\lambda = 0.6$ and $\lambda = 1$, respectively.}
  \label{fig:A_Atilde_derivative_z_y}
\end{figure}

\begin{align}
  \label{eq:DeltaG_far_theta_small}
  \Delta G_{L; T,\theta}\big|_{\rm far}^{\theta\ll 1}& = -\frac{1}{4\pi} \ln \frac{2T\sinh \left[\pi (x-x'+t)/T\right]}{ x-x'+t} + \frac{1}{2\pi m T} \widetilde{\mathcal{A}}\left(\frac{\theta}{m T},\frac{q\lambda}{m}\right) \nonumber \\
  &\quad  + \frac{1}{2\pi} \left(-\frac{1}{2} + \frac{\theta}{12} \right) \left[- \ln (m T)+ \frac{1}{2}\widetilde{\mathcal{H}}^{(1)}\left(\frac{q\lambda}{m} \right)\right]  - \frac{1}{2\pi} \theta \zeta'(-1) \nonumber \\
  &\quad + \mathcal{O}\left[ mT, \frac{(x-x'+t)^2}{T^2}(\theta+\theta\ln|\theta|+m T),\theta^2 \right] \ ,
\end{align}
where the function $\widetilde{\mathcal{A}}$ is defined as 
\begin{align}
  \label{eq:Atilde_definition}
  \widetilde{\mathcal{A}}(z,y) &= \frac{2}{y^2} + \frac{\widetilde{P}(z,y)}{2 y^2}\ln(1+y^2) + \frac{\widetilde{Q}(z,y)}{y} \arctan(y) \nonumber \\
  & \quad + \frac{\widetilde{R}(z,y)}{2} \ln(2(1+z))+ (\widetilde{S}(z,y)-z \widetilde{R}(z,y))J(z) \ , 
\end{align}
where the function $J(z)$ is defined in Eq.~\eqref{eq:J_function} and the coefficient functions are given by
\begin{align}
  \widetilde{P}(z,y) & = \frac{4z (y^4-1)}{(y^2-1)^2 + 4 y^2 z^2} \ , \\
  \widetilde{Q}(z,y) & = - \frac{2(y^2-1)^2 (1+y^2)}{y^2 [(y^2-1)^2 + 4 y^2 z^2]} \ , \\
  \widetilde{R}(z,y) & = - \frac{8z(y^2-1+2z^2)}{(y^2-1)^2 + 4 y^2 z^2} \ , \\
  \widetilde{S}(z,y) & = 2 -\frac{2}{y^2} -\widetilde{Q}(z,y) \ .
\end{align}
When $z$ approaches zero, $\widetilde{\mathcal{A}}$ simplifies to
\begin{align}
  \widetilde{\mathcal{A}}(0,y) = -2 \widetilde{\mathcal{H}}(y) + \pi \ .
\end{align}
Figure~\ref{fig:A_Atilde_derivative_z_y} shows how $\widetilde{\mathcal{A}}(z,y)$ and its derivative vary with $z$ for fixed $y$. We see that $\widetilde{\mathcal{A}}(z,y)$ behaves differently from its near-horizon counterpart $\mathcal{A}(z,y)$.

Summing this contribution with the Unruh vacuum Green function yields:
\begin{align}
  \label{eq:G_right_far_infinity_theta_ll_1}
  G(t,x;0,x')\big|_{\rm far}^{\theta\ll 1}  & \simeq -\frac{1}{4\pi} \ln \left[4\sinh \left(\frac{\lambda}{2} (x-x'-t)\right) \sinh \left(\frac{\pi}{T}(x-x'+t)\right) + i\epsilon \right] \nonumber \\
  & \quad + \mathcal{D}_{\rm far}^{\theta\ll 1}\left(T,\theta,\frac{q \lambda}{m}\right) \ ,
\end{align}
where
\begin{align}
  \mathcal{D}_{\rm far}^{\theta\ll 1}\left(T,\theta,\frac{q \lambda}{m}\right) & = \frac{\lambda}{2\pi^2 m} \widetilde{\mathcal{H}}\left(\frac{q\lambda}{m} \right)+ \frac{1}{2\pi m T}\widetilde{\mathcal{A}}\left(\frac{\theta}{m T},\frac{q\lambda}{m}\right) + \frac{\theta}{48\pi} \widetilde{\mathcal{H}}^{(1)}\left(\frac{q\lambda}{m} \right) \nonumber \\
  &\quad    - \frac{\theta}{24\pi} \ln (mT) - \frac{1}{2\pi} \theta \zeta'(-1) \ .
\end{align}

The results for the particle energy $E$ and particle number $N$ in this case read
\begin{align}
  \label{eq:E_far_theta_ll_1}
  E& = \frac{16\pi m}{{\rm g}^2} \left[ -\frac{1}{2mT} + \frac{1}{m^2 T^2} \left( z\frac{\partial \widetilde{\mathcal{A}}\left(z,\frac{q\lambda}{m}\right)}{\partial z}\bigg\vert_{z=\frac{\theta}{m T}} + \widetilde{\mathcal{A}}\left(\frac{\theta}{m T},\frac{q\lambda}{m}\right) \right) + \frac{\theta}{12m T} \right] \ , \\
  N & = \frac{16\pi}{{\rm g}^2} \left[  -\frac{1}{ m^2 T^2} \frac{\partial \widetilde{\mathcal{A}}\left(z,\frac{q\lambda}{m}\right)}{\partial z}\bigg\vert_{z=\frac{\theta}{m T}} -  \frac{1}{24} \widetilde{\mathcal{H}}^{(1)}\left(\frac{q\lambda}{m} \right)  + \zeta'(-1) + \frac{1}{12} \ln (mT) \right] \ .
  \label{eq:N_far_theta_ll_1}
\end{align}

\paragraph{Case with $\theta \gg 1$: }
 
\begin{align}
  \label{eq:DeltaG_left_far_large_theta}
  \Delta G_{L; T,\theta}\big|_{\rm far}^{\theta\gg 1} = \frac{e^{-\theta}}{4\pi} \left[- 2\ln (mT) + \widetilde{\mathcal{H}}^{(1)}\left(\frac{q\lambda}{m} \right) \right]+ \mathcal{O}\left[ mT, \left(\frac{x-x'+t}{T}\right)^2, e^{-2\theta} \right] \ .
\end{align}
This result is analogous to the near-horizon result for large $\theta$ given in Eq.~\eqref{eq:DeltaG_left_large_theta}. Combining it with the Unruh result, the final Green function reads
\begin{align}
  \label{eq:green_function_far_large_theta}
  G(t,x;0,x')\big|_{\rm far}^{\theta\gg 1} & =  -\frac{1}{4\pi} \ln \left[2\sinh \left(\frac{\lambda}{2} (x-x'-t)\right)m (x-x'+t)  + i\epsilon \right] + \mathcal{D}_{\rm far}^{\theta\gg 1}\left(T,\theta,\frac{q \lambda}{m}\right) \ ,
\end{align}
where
\begin{align}
  \label{eq:D_far_large_theta}
  \mathcal{D}_{\rm far}^{\theta\gg 1}\left(T,\theta,\frac{q \lambda}{m}\right) = \frac{\lambda}{2\pi^2 m} \widetilde{\mathcal{H}}\left(\frac{q\lambda}{m} \right) + \frac{1}{8\pi}\widetilde{\mathcal{H}}^{(1)}\left(\frac{q\lambda}{m} \right)(1+ 2 e^{-\theta}) - \frac{e^{-\theta}}{2\pi} \ln m T \ .
\end{align}

\begin{figure}[!htb]
  \centering
    \includegraphics[width=0.6\linewidth]{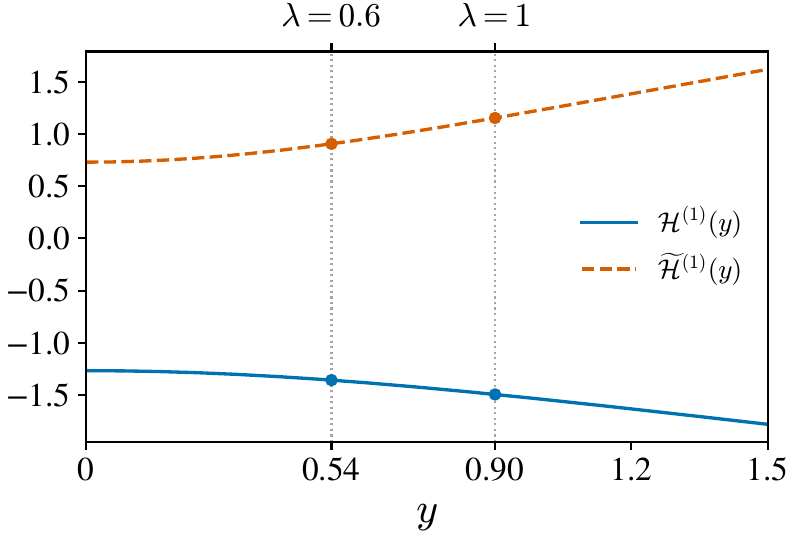}
  \caption{The functions $\mathcal{H}^{(1)}(y)$ and $\widetilde{\mathcal{H}}^{(1)}(y)$ as functions of the variable $y$. For $m=0.042$ and $q=0.038$ chosen for the large-$\theta$ analysis in the main text, $\lambda=0.6$ and $\lambda=1$ correspond to $y\simeq 0.54$ and $y\simeq 0.90$, respectively.}
  \label{fig:H_comparison}
\end{figure}

The results for the particle energy $E$ and particle number $N$ are given by
\begin{align}
  \label{eq:energy_far_large_theta}
  E &  = \frac{16\pi m}{{\rm g}^2} \frac{e^{-\theta}}{ m T } \ ,\\
  N & =  \frac{16\pi}{{\rm g}^2} \left[\frac{1}{2} \widetilde{\mathcal{H}}^{(1)}\left(\frac{q\lambda}{m} \right) - \ln m T  \right] e^{-\theta} \ .
\label{eq:particle_number_far_large_theta_N}
\end{align}
Recalling the near horizon particle number expression in the large $\theta$ regime~\eqref{eq:particle_number_near_small_theta}, we see that they depend on functions $\mathcal{H}^{(1)}$ and $\widetilde{\mathcal{H}}^{(1)}$. To understand how the particle number differs between the near-horizon and far regions in the large $\theta$ limit, it is interesting to compare the behavior of these two functions, which is illustrated in Fig.~\ref{fig:H_comparison}.

\section{The approximation method and the derivation of the Green function
}
\label{sec:approximation_method}

The approximations used in this work can be divided into three categories: (i) approximations used in the dilaton black hole model itself~\cite{Shkerin:2021rhy}, which correspond to the parameter constraints in Eq.~\eqref{eq:parameter-restrictions-dilaton}; (ii) approximations related to the analytic derivation of the Green function; (iii) approximations used in the matching procedure between the core and tail bounce solutions, such as the scale hierarchy introduced at the end of Sec.~\ref{sec:dilaton_bh_review} and the expansion in the small core parameter $b$ discussed in Sec.~\ref{sec:vacuum_decay_results}. In this appendix, we discuss the second in detail: the approximations related to the analytic derivation of the Green function presented in App.~\ref{sec:green_function}.

For nonzero $\theta$, we evaluate the frequency integral in Eq.~\eqref{eq:Delta_G_L_expression} directly over the physical range $\omega\in[m,\infty)$. We first consider the regime $mT\ll1$ at fixed $q\lambda/m$, keeping this ratio in the expansion coefficients. Since $q\lambda T=(q\lambda/m)mT$, we hold $q\lambda/m$ fixed when expanding in $mT$. Moreover, the occupation number in Eq.~\eqref{eq:n_I_def} suppresses frequencies with $\omega T\gg 1$. As a minimal consistency check for the low-frequency approximation~\eqref{eq:parameter-restrictions-dilaton}, we require $1/\lambda \lesssim T$. We thus work in the regime
\begin{align}
  \frac{m}{\lambda}\le mT\ll1 \ .
\end{align}
For the spacetime-dependent part we set $t'=0$ and take the following close-separation limit:
\begin{align}
  |x-x'|,\ |t| \ll T .
  \label{eq:close_separation_condition}
\end{align}
We also require $|t|<|x+x'|$ when using the asymptotic Unruh Green functions of Ref.~\cite{Shkerin:2021rhy}.

We then treat the small- and large-$\theta$ limits separately. For $\theta\ll1$, we isolate the term proportional to $1/(\omega T+\theta)$ and retain its full dependence on $\theta/(mT)$. For $\theta\gg1$, we expand the occupation number in powers of $e^{-\theta}$ and keep the leading term $e^{-\theta-\omega T}$. The detailed derivations are given below.

As we discussed in Eq.~\eqref{eq:Ueff-Omega-approx}, the conformal factor $\Omega(x)$ can be approximated differently for $x \ll - \lambda^{-1}$ and $x \gg \lambda^{-1}$, where we name the former case the near-horizon region and the latter case the far region. Although the mode functions in Eqs.~\eqref{eq:fR_mode} and~\eqref{eq:fL_mode} are defined at $x\to \pm \infty$, their asymptotic forms provide good approximations \cite{Shkerin:2021rhy} for $x \ll - \lambda^{-1}$ (near horizon region) and $x \gg \lambda^{-1}$ (far region), respectively. 

\subsection{Derivation in the near-horizon region}

We substitute the left-moving mode function~\eqref{eq:fL_mode} into~\eqref{eq:Delta_G_L_expression}, which allows us to express the latter as
\begin{align}
  \label{eq:Delta_G_L_near_horizon}
  \Delta G_{L;T,\theta}(t,x;0,x^\prime) = \int_{m}^{\infty} \frac{\mathrm{d}\omega}{2\pi \omega} \frac{1}{e^{T\omega + \theta}-1} \mathcal{T}_\omega \cos\left[\omega(x-x^\prime + t)\right] \ ,
\end{align}
where the transmission coefficient $\mathcal{T}_\omega$ is defined as
\begin{align}
  \label{eq:T_omega_expression}
  \mathcal{T}_\omega = |\widetilde{\beta}_\omega|^2  = \frac{4k\omega}{(\omega+k)^2 + q^2 \lambda^2} \ ,
\end{align}
where $\widetilde{\beta}_\omega$ is the transmission amplitude for modes propagating from spatial infinity toward the near-horizon region. We have set the nucleation core time $t'=0$ throughout this analysis.

\paragraph{Case with $\theta \ll 1$: } 

We first perform the following decomposition
\begin{align}
\label{eq:cosine_decomposition_near_horizon}
  \frac{\cos\left[\omega(x-x^\prime + t)\right]}{e^{\omega T + \theta} - 1}= \frac{1}{ \omega T + \theta} + \left( \frac{1}{e^\theta-1} - \frac{1}{\theta}\right) e^{-\omega T} + R \ , 
\end{align}
where the remainder term $R$ can be organized as
\begin{align}
  \label{eq:R_expression}
  R = \frac{\cos\left[\omega(x-x^\prime + t)\right]-1}{e^{\omega T + \theta} - 1} + [h(\omega T+\theta)-h(\theta)] + h(\theta) \left(1 - e^{-\omega T} \right) \ ,
\end{align}
where
\begin{align}
  h(x) = \frac{1}{e^x - 1} - \frac{1}{x} \ ,
\end{align}
which has the limit of $h(x\to 0) = -1/2$. For $\omega T\geq0$, $\theta\geq0$, Eq.~\eqref{eq:R_expression} has the following bound
\begin{align}
  \label{eq:R_upper_bound}
   |R|\leq \left[\frac{(x-x'+t)^2}{2T^2}+\frac{7}{12}\right] \omega T \ .
\end{align}

Using Eq.~\eqref{eq:cosine_decomposition_near_horizon}, we decompose $\Delta G_{L;T,\theta}$ as follows.
\begin{align}
  \label{eq:Delta_G_L_decomposition}
   \Delta G_{L;T,\theta} &= \frac{1}{2\pi}\int_{m}^{\infty} \frac{\mathrm{d}\omega}{ \omega} \mathcal{T}_\omega \left( \frac{1}{T\omega + \theta} + \left( \frac{1}{e^\theta-1} - \frac{1}{\theta}\right) e^{-T \omega} + R \right) \nonumber \\
   & \equiv G_{L;1} + G_{L;2} + G_{L;3} \ ,
\end{align}
where $G_{L;1}$, $G_{L;2}$, and $G_{L;3}$ correspond to the contributions from the first term, the second term, and the remainder in the decomposition, respectively. We will analyze each of these terms separately in the following.

The first term $G_{L;1}$ can be integrated as
\begin{align}
  \label{eq:G_L1_expression}
  G_{L;1} = \frac{1}{2\pi m T}\mathcal{A}\left(\frac{\theta}{m T}, \frac{q \lambda}{m} \right) \ ,
\end{align}
where the function $\mathcal{A}$ is given in Eq.~\eqref{eq:A_function}.

For the second term $G_{L;2}$, we first factor out the $\theta$-dependent prefactor, and then decompose the remaining integral as:
\begin{align}
  \label{eq:G_L2_integral_decomposition}
  \int_{m}^{\infty}\frac{\mathrm{d}\omega}{ \omega} \mathcal{T}_\omega  e^{-T \omega} = \int_{m}^{\infty}\frac{\mathrm{d}\omega}{ \omega}  e^{-T \omega} + \int_{m}^{\infty}\frac{\mathrm{d}\omega}{ \omega} \left(\mathcal{T}_\omega - 1\right)  e^{-T \omega} \ ,
\end{align}
where the first integral can be evaluated in the expansion for small $mT$ as follows:
\begin{align}
  \label{eq:G_L2_integral_first_part}
  \int_{m}^{\infty}\frac{\mathrm{d}\omega}{ \omega}  e^{-T \omega} = -\gamma_E - \ln (m T)  + \mathcal{O}(mT) \ ,
\end{align}
where $\gamma_E$ is the Euler-Mascheroni constant. The $\mathcal{O}(mT)$ term represents the subleading correction of order linear in $mT$. The second integral in~\eqref{eq:G_L2_integral_decomposition} can be evaluated as
\begin{align}
  \label{eq:G_L2_integral_second_part}
   \int_{m}^{\infty}\frac{\mathrm{d}\omega}{ \omega} \left(\mathcal{T}_\omega - 1\right)  e^{-T \omega} & =  \frac{1}{2}\mathcal{H}^{(1)}\left(\frac{q \lambda}{m}\right)+\gamma_E + \mathcal{O}\left(mT \right) \ ,
\end{align}
where the function $\mathcal{H}^{(1)}$ was defined in Eq.~\eqref{eq:Hy1_definition} and the subleading $\mathcal{O}(mT)$ term is valid under fixed $q\lambda/m$. In the small $\theta$ limit, the $G_{L;2}$ can be approximated as
\begin{align}
  \label{eq:G_L2_small_theta}
  G_{L;2} & = \frac{1}{2\pi}\left( -\frac{1}{2} + \frac{\theta}{12} \right) \left[ -\ln m T  + \frac{1}{2}\mathcal{H}^{(1)}\left(\frac{q \lambda}{m}\right)\right]  +\mathcal{O}\left[mT, \theta^2 \right] \ .
\end{align}
The subleading corrections of order $mT$ and $\theta^2$ are neglected in this approximation. 

For the third term $G_{L;3}$, we first show that the absolute value of the difference of the following two integrals is bounded by a quantity of order $\mathcal{O}(mT)$ under the fixed $q\lambda/m$ and close spacetime separation, i.e.,
\begin{align}
  \label{eq:G_L3_integral_upper_bound}
  \bigg\vert \int_{m}^{\infty} \frac{\mathrm{d}\omega}{\omega}\mathcal{T}_\omega R - \int_{0}^{\infty} \frac{\mathrm{d}\omega}{\omega}R \bigg\vert \le \left(\frac{7}{12} + \frac{1}{2}\frac{(x-x'+t)^2}{T^2}\right) \left(2+ \frac{q^2 \lambda^2}{m^2}\right) m T \ .
\end{align}
This can be shown by first rewriting the difference of the integrals as follows:
\begin{align}
  \int_{m}^{\infty} \frac{\mathrm{d}\omega}{\omega}\mathcal{T}_\omega R - \int_{0}^{\infty} \frac{\mathrm{d}\omega}{\omega}R = -\int_{0}^{m} \frac{\mathrm{d}\omega}{\omega} R + \int_{m}^{\infty} \frac{\mathrm{d}\omega}{\omega} (\mathcal{T}_\omega - 1) R \ .
\end{align}
Using the bound in Eq.~\eqref{eq:R_upper_bound}, one can show that both integrals are of order $\mathcal{O}(mT)$ for fixed $q\lambda/m$, with the explicit upper bound given in~\eqref{eq:G_L3_integral_upper_bound}.

We are thus left to evaluate
\begin{align}
  G_{L;3} & \simeq \frac{1}{2\pi}\int_{0}^{\infty} \frac{\mathrm{d}\omega}{\omega} R \ . 
\end{align}
Substituting $R$ from Eq.~\eqref{eq:R_expression}, we can further split the above integral into spacetime-dependent and independent parts
\begin{align}
  \label{eq:G_L3_split_integral}
  G_{L;3} = \int_{0}^{\infty} \frac{\mathrm{d}\omega}{2\pi\omega}\frac{\cos\left[\omega(x-x^\prime + t)\right]-1}{e^{\omega T + \theta} - 1} + \int_{0}^{\infty} \frac{\mathrm{d}\omega}{2\pi\omega} \left([h(\omega T+\theta)-h(\theta)] + h(\theta) \left(1 - e^{-\omega T} \right) \right) \ .
\end{align}
Expanding the second integral for small $\theta$, we obtain
\begin{align}
  -\frac{\ln 2\pi}{4\pi} - \frac{\theta}{2\pi} \zeta'(-1) + \mathcal{O}(\theta^2) \ ,
\end{align}
where $\zeta'(-1)$ denotes the derivative of the Riemann zeta function evaluated at $-1$. The first integral of Eq.~\eqref{eq:G_L3_split_integral} can be evaluated under close spacetime separation and small $\theta$ expansion, yielding
\begin{align}
  - \frac{1}{4\pi} \ln \frac{T \sinh \left[\pi(x-x'+t)/T\right]}{\pi(x-x'+t)} + \mathcal{O}\left[ \frac{(x-x'+t)^2}{T^2}(\theta+\theta\ln|\theta|+m T), \theta^2 \right] \ .
\end{align}

Summing together the spacetime-dependent and spacetime-independent results, the final expression for $G_{L;3}$ reads
\begin{align}
  \label{eq:G_L3_approximate}
G_{L;3}
& =  -\frac{1}{4\pi} \ln \frac{2T\sinh (\pi (x-x'+t)/T)}{ x-x'+t}   - \frac{\theta}{2\pi} \zeta'(-1)\nonumber \\
&\quad  + \mathcal{O}\left[ mT, \frac{(x-x'+t)^2}{T^2}(\theta+\theta\ln|\theta|+m T),\theta^2\right] \ .
\end{align}
Finally, adding up the three contributions $G_{L;1}$, $G_{L;2}$, and $G_{L;3}$ gives the near-horizon result of $\Delta G_{L;T,\theta}$ quoted in Eq.~\eqref{eq:DeltaG_left_explicit}.

\paragraph{Case with $\theta \gg 1$: } 

We first decompose
\begin{align}
  \label{eq:theta_large_decomposition}
  \frac{1}{e^{T\omega + \theta}-1} = \sum_{l = 1}^{\infty} e^{-l\theta} e^{-l T \omega} \ .
\end{align}
We can then write Eq.~\eqref{eq:Delta_G_L_near_horizon} as
\begin{align}
\label{eq:Delta_G_L_near_horizon_theta_large}
  \Delta G_{L;T,\theta} = \frac{1}{4\pi} \sum_{l = 1}^{\infty} e^{-l\theta} \int_{m}^{\infty} \frac{\mathrm{d}\omega}{\omega} \mathcal{T}_\omega \left( e^{-[l T-i(x-x'+t)] \omega} + e^{-[l T+i(x-x'+t)] \omega} \right) \ .
\end{align}
For $\theta \gg 1$, we keep only the $l=1$ term, with subleading contributions from $l \ge 2$ exponentially suppressed by factors of $e^{-l\theta}$. Up to the overall $\theta$-dependent prefactor, the two integrals in Eq.~\eqref{eq:Delta_G_L_near_horizon_theta_large} with $l=1$ have the same form as the integral in $G_{L;2}$ with $T\to T\pm i(x-x'+t)$. Using the small-$mT$ expansion of the frequency integral in Eqs.~\eqref{eq:G_L2_integral_first_part} and~\eqref{eq:G_L2_integral_second_part}, with $T$ replaced by $T\pm i(x-x'+t)$, we obtain
\begin{align}
  \Delta G_{L;T,\theta} & \simeq \frac{e^{-\theta}}{4\pi} \left[ -\ln\ m^2\left(T^2+(x-x'+t)^2\right) + \mathcal{H}^{(1)}\left(\frac{q \lambda}{m}\right) \right]  \ .
\end{align}
Under the close spacetime separation condition $|x-x'|,|t|\ll T$, we then neglect the spacetime-dependent terms of $(x-x'+t)^2/T^2$ in the above expressions of the logarithms, leading to  Eq.~\eqref{eq:DeltaG_left_large_theta}.

\subsection{Derivation in the far region}

Substituting the far-region mode functions~\eqref{eq:fL_mode} into the additional left-moving Green function~\eqref{eq:Delta_G_L_expression}, we obtain
\begin{align}
  \Delta G_{L; T,\theta}(t,x;0,x') & =  \int_{m}^{\infty} \frac{\mathrm{d}\omega}{2\pi k } n_L \left[ \cos\left(k (x-x^\prime)+\omega t\right) + 2 {\rm Re}\left(r_\omega e^{i k (x+x^\prime)}\right) \cos\omega t \right. \nonumber \\
  & \quad \left. + (1- \mathcal{T}_\omega) \cos\left(k (x-x^\prime)-\omega t\right) \right] \ ,
\end{align}
where $r_\omega=-\gamma_\omega\beta_\omega^*/\gamma_\omega^*$ is the reflection amplitude for incidence from spatial infinity. In the far-infinity limit, $x+x'\gg m^{-1}$, the second term in the integrand oscillates rapidly, so its contribution vanishes after integration over $\omega$. We are thus left with
\begin{align}
  \label{eq:DeltaG_far_region}
  \Delta G_{L; T,\theta}(t,x;0,x') = \int_{m}^{\infty} \frac{\mathrm{d}\omega}{2\pi k } n_L \left[ \cos\left(k (x-x^\prime)+\omega t\right)  + (1- \mathcal{T}_\omega) \cos\left(k (x-x^\prime)-\omega t\right) \right] \ .
\end{align}
The first term in the integrand represents the incident left-moving modes, while the second term accounts for the contribution from modes reflected by the potential barrier, with the factor $(1- \mathcal{T}_\omega)$ indicating the reflection probability.

\paragraph{Case with $\theta \ll 1$: } 

We first decompose the cosine functions as
\begin{align}
  \label{eq:cosine_decomposition}
  & \cos[k(x-x')+\omega t]+ (1-\mathcal{T}_\omega) \cos[k(x-x')-\omega t] \nonumber \\
   & = (2-\mathcal{T}_\omega) \cos[\omega (x-x'+t)] \nonumber \\
  & + [\cos(k(x-x')+\omega t)-\cos(\omega (x-x'+t))] \nonumber \\
  & + (1-\mathcal{T}_\omega) [\cos(k(x-x')-\omega t)-\cos(\omega (x-x'+t))] \ .
\end{align}
In the close spacetime separation limit $|x-x'|,|t|\ll T$ and a small $mT$ expansion, one can show that the contribution of the above third and fourth lines to the integral~\eqref{eq:DeltaG_far_region} is of order 
\begin{align}
  \mathcal{O}\left[mT \frac{(x-x')^2+t^2}{T^2} \right] \ .
\end{align}
We thus only retain the contribution from the second line in~\eqref{eq:cosine_decomposition} in the subsequent analysis. Therefore, we have
\begin{align}
  \label{eq:DeltaG_far_theta_small_initial}
  \Delta G_{L;T,\theta} \simeq \int_{m}^{\infty} \frac{\mathrm{d}\omega}{2\pi k } \frac{(2-\mathcal{T}_\omega) \cos[\omega (x-x'+t)]}{e^{T\omega+\theta}-1}  \ .
\end{align}
This expression is analogous to the near-horizon result in Eq.~\eqref{eq:Delta_G_L_near_horizon}, and to make the best use of our derivation in that context, we define a new quantity 
\begin{align}
  \label{eq:W_omega_definition}
  \mathcal{W}_\omega = \frac{\omega}{k} (2-\mathcal{T}_\omega) \ .
\end{align}

We then apply the same decomposition strategy as in Eq.~\eqref{eq:cosine_decomposition_near_horizon} and decompose the integral as
\begin{align}
  \Delta G_{L;T,\theta} &= \frac{1}{2\pi}\int_{m}^{\infty} \frac{\mathrm{d}\omega}{ \omega} \mathcal{W}_\omega \left( \frac{1}{T\omega + \theta} + \left( \frac{1}{e^\theta-1} - \frac{1}{\theta}\right) e^{-T \omega} + R \right) \nonumber \\
   & \equiv \widetilde{G}_{L;1} + \widetilde{G}_{L;2} + \widetilde{G}_{L;3} \ ,
\end{align}
where $\widetilde{G}_{L;1}$, $\widetilde{G}_{L;2}$, and $\widetilde{G}_{L;3}$ correspond to the contributions from the first, second, and remainder terms in the decomposition, respectively. The reminder term $R$ is defined in~\eqref{eq:R_expression}.

Evaluating $\widetilde{G}_{L;1}$ in closed form gives
\begin{align}
  \widetilde{G}_{L;1} &= \frac{1}{2\pi mT} \widetilde{\mathcal{A}}\left(\frac{\theta}{m T}, \frac{q \lambda}{m} \right) \ ,
\end{align}
where the function $\widetilde{\mathcal{A}}$ is defined in Eq.~\eqref{eq:Atilde_definition}.

For the second term $\widetilde{G}_{L;2}$, the computation strategy is similar to that of $G_{L;2}$ in the near-horizon case. After factoring out the $\theta$-dependent prefactor, we split the integral into the following two parts
\begin{align}
  \int_{m}^{\infty}\frac{\mathrm{d}\omega}{ \omega} \mathcal{W}_\omega  e^{-T \omega} = \int_{m}^{\infty}\frac{\mathrm{d}\omega}{ \omega}  e^{-T \omega} + \int_{m}^{\infty}\frac{\mathrm{d}\omega}{ \omega} \left(\mathcal{W}_\omega - 1\right)  e^{-T \omega} \ . 
\end{align}
The first integral on the right-hand side has the result given in Eq.~\eqref{eq:G_L2_integral_first_part}. Expanding the second integral for small $mT$ at fixed $q\lambda/m$, we obtain
\begin{align}
  \int_{m}^{\infty}\frac{\mathrm{d}\omega}{ \omega} \left(\mathcal{W}_\omega - 1\right)  e^{-T \omega} = \frac{1}{2}\widetilde{\mathcal{H}}^{(1)}\left(\frac{q\lambda}{m} \right) + \gamma_E  + \mathcal{O}\left[mT \right] \ .
\end{align}

In summary, we have the following expression for $\widetilde{G}_{L;2}$ in the small $mT$ and small $\theta$ expansion:
\begin{align}
  \label{eq:G_L2_small_mT_theta}
  \widetilde{G}_{L;2} = \frac{1}{2\pi}\left( -\frac{1}{2} + \frac{\theta}{12} \right) \left[ -\ln m T  + \frac{1}{2}\widetilde{\mathcal{H}}^{(1)}\left(\frac{q \lambda}{m}\right)\right]  +\mathcal{O}\left[mT, \theta^2\right] \ .
\end{align}

We evaluate $\widetilde{G}_{L;3}$ in the same way as $G_{L;3}$ in the near-horizon region. Under fixed model parameter $q\lambda/m$ and in the small $mT$ and small $\theta$ expansion, we can approximate $\widetilde{G}_{L;3}$ by the following expression
\begin{align}
  \widetilde{G}_{L;3} \simeq \frac{1}{2\pi}\int_{0}^{\infty} \frac{\mathrm{d}\omega}{\omega} R \ ,
\end{align}
where the error is of the same order as in Eq.~\eqref{eq:G_L3_integral_upper_bound}. The numerical coefficient can change when $\mathcal{T}_\omega$ is replaced by $\mathcal{W}_\omega$. The remaining steps give the same leading terms as for $G_{L;3}$ in Eq.~\eqref{eq:G_L3_approximate}. Summing all three terms yields the result in Eq.~\eqref{eq:DeltaG_far_theta_small}.

\paragraph{Case with $\theta \gg 1$: }

For this scenario, we adopt the decomposition given in Eq.~\eqref{eq:theta_large_decomposition} and keep only the leading term $l=1$. Under the small $mT$ expansion and close spacetime separation limit, we start our computation from Eq.~\eqref{eq:DeltaG_far_theta_small_initial}, which then reads
\begin{align}
  \Delta G_{L;T,\theta} = \frac{1}{4\pi}  e^{-\theta} \int_{m}^{\infty} \frac{\mathrm{d}\omega}{\omega} \mathcal{W}_\omega \left( e^{-[ T-i(x-x'+t)] \omega} + e^{-[ T+i(x-x'+t)] \omega} \right)  \ ,
\end{align}
where $\mathcal{W}_\omega$ is defined in Eq.~\eqref{eq:W_omega_definition}. Applying the same small-$mT$ expansion as for the integral in $\widetilde{G}_{L;2}$, with $T$ replaced by $T\pm i(x-x'+t)$, we obtain
\begin{align}
  \Delta G_{L;T,\theta} \simeq \frac{e^{-\theta}}{4\pi} \left[ -\ln\ m^2\left(T^2+(x-x'+t)^2\right) + \widetilde{\mathcal{H}}^{(1)}\left(\frac{q \lambda}{m}\right) \right]  \ .
\end{align}
Under the close-separation condition, we again neglect the spacetime-dependent terms in $(x-x'+t)^2/T^2$ in the logarithms, leading to Eq.~\eqref{eq:DeltaG_left_far_large_theta}.

\printbibliography
\end{document}